\documentclass[11pt]{iopart}
\usepackage{comment}
\usepackage{enumerate}
\usepackage{amssymb}
\expandafter\let\csname equation*\endcsname\relax
\expandafter\let\csname endequation*\endcsname\relax
\usepackage{amsmath}
\usepackage{braket}
\usepackage{dsfont}
\usepackage{graphicx}
\usepackage[usenames,dvipsnames]{color}
\usepackage{tensor}
\usepackage{empheq}
\usepackage{capt-of}
\usepackage[normalem]{ulem} %

\usepackage{cancel}

\usepackage{tcolorbox}
\tcbuselibrary{skins,breakable}

\newtcolorbox{eqbox}[1][]{
  colback=gray!8,
  colframe=gray!50,
  boxrule=0.4pt,
  arc=1pt,
  width=\linewidth,
  left=4pt,right=4pt,top=4pt,bottom=4pt,
  breakable,
  #1
}

\usepackage[colorlinks,bookmarks=false,citecolor=NavyBlue,linkcolor=OliveGreen,urlcolor=blue]{hyperref}
\newcommand{\be}{\begin{equation}}
\newcommand{\ee}{\end{equation}}
\newcommand{\ba}{\begin{aligned}}
\newcommand{\ea}{\end{aligned}}
\newcommand{\bw}{\begin{widetext}}
\newcommand{\ew}{\end{widetext}}

\renewcommand{\vec}[1]{\boldsymbol{#1}}
\newcommand{\bea}{\begin{eqnarray}}
\newcommand{\eea}{\end{eqnarray}}

\tcbuselibrary{theorems}

\renewcommand{\boxed}[1]{%
  \tcboxmath[
    colback=blue!8,
    colframe=blue!50,
    boxrule=0.4pt,
    arc=1pt,
    left=4pt,
    right=4pt,
    top=4pt,
    bottom=4pt
  ]{#1}%
}

\def\doi{http://dx.doi.org/}

\begin{document}
\title{Hydrodynamic quantum information spreading in 
quadratic open systems: A review}
\author{Vincenzo Alba}
\address{Dipartimento di Fisica dell'Universit\`a di Pisa and INFN, Sezione di Pisa, I-56127 Pisa, Italy}

\begin{abstract}
We review recent progress on the spreading of quantum information in quadratic fermionic and bosonic systems subject to Markovian dissipation, focusing on the weakly-dissipative hydrodynamic limit. After introducing the logarithmic negativity as a measure of entanglement in mixed Gaussian states and the Lindblad dynamics of quadratic systems, we show that the dynamics of entanglement entropies, mutual information and negativity is described by a quasiparticle picture in which dissipation modifies the correlations of the quasiparticles but not their kinematics. In free models, the full correlation matrix of the entangled multiplets, including the off-diagonal correlations that determine the negativity, is transported ballistically. Dissipation turns the entangled pairs into mixed states: the negativity shows a damped ``rise and fall'', and its relation with the R\'enyi-$1/2$ mutual information breaks down. The same framework describes localized losses, which generate entanglement across the impurity. We conclude with an overview of integrable Lindbladians beyond the quadratic case and of possible routes towards interacting systems.
\end{abstract}

\maketitle

\section{Introduction}
\label{sec:intro}

Entanglement is the defining feature that distinguishes quantum systems from classical ones: entangled states display correlations between their parts that cannot be produced by classical means. More precisely, the parts $A_1,\dots,A_n$ of a quantum system are entangled if their joint state $\rho_{A_1,\dots,A_n}$ cannot be prepared from states of the individual parts using only Local Operations and Classical Communication (LOCC)~\cite{plenio2005introduction}. States that can be prepared in this way are called separable, and can be written as convex combinations of product states,
\begin{equation}
\rho_{A_1,\ldots,A_n} = \sum_j p_j\,\rho_{A_1}^j \otimes \ldots \otimes \rho_{A_n}^j.
\end{equation}
On the one hand, non-classical correlations are a resource for tasks that would otherwise be impossible, such as quantum teleportation, superdense coding, and algorithmic speedups~\cite{nielsen2010quantum}. On the other hand, they make the classical simulation of quantum many-body systems hard. Quantifying the ``amount of entanglement'' of a quantum state is therefore essential. For a bipartite system $A\cup B$ in a pure state, quantum correlations are unambiguously measured by the von Neumann entropy
\begin{equation}
S(\rho_A) := -\mathrm{Tr}[\rho_A \log \rho_A],
\end{equation}
where $\rho_A$ is the reduced density matrix of subsystem $A$. The von Neumann entropy gives the optimal rate at which many copies of a state can be converted into Bell pairs, and vice versa, using LOCC~\cite{bennett1996concentrating}. Closely related quantities are the R\'enyi entropies
\begin{equation}
S^{(n)}(\rho_A) := \frac{1}{1-n} \log\left(\mathrm{Tr}[\rho_A^n]\right),
\end{equation}
which are usually easier both to compute and to measure~\cite{islam2015measuring,kaufman2016quantum,brydges2019probing,elben2020mixed,neven2021symmetry,vitale2022symmetry,elben2022randomized}. For mixed states the situation is less clear-cut, and different entanglement measures are appropriate for different quantum tasks. In particular, when the global state is mixed, neither the von Neumann nor the R\'enyi entropies quantify the entanglement between subsystems, because they are contaminated by classical correlations and thermal fluctuations~\cite{amico2008entanglement,calabrese2009entanglement,eisert2010colloquium,laflorencie2016quantum}. A computable entanglement measure for mixed states is the logarithmic negativity~\cite{vidal2002computable,plenio2005logarithmic,calabrese2012entanglement}.

Here we review a hydrodynamic framework for out-of-equilibrium quadratic systems subject to dissipation described by the Lindblad equation. The typical scenario is a quantum quench~\cite{calabrese2016introduction}: the system is prepared in some initial state and then evolves under a time-independent Hamiltonian of which the initial state is not an eigenstate. In addition, the system interacts with an environment, which makes the dynamics dissipative.
\begin{figure}[t]
\begin{center}
\includegraphics[width=.9\textwidth]{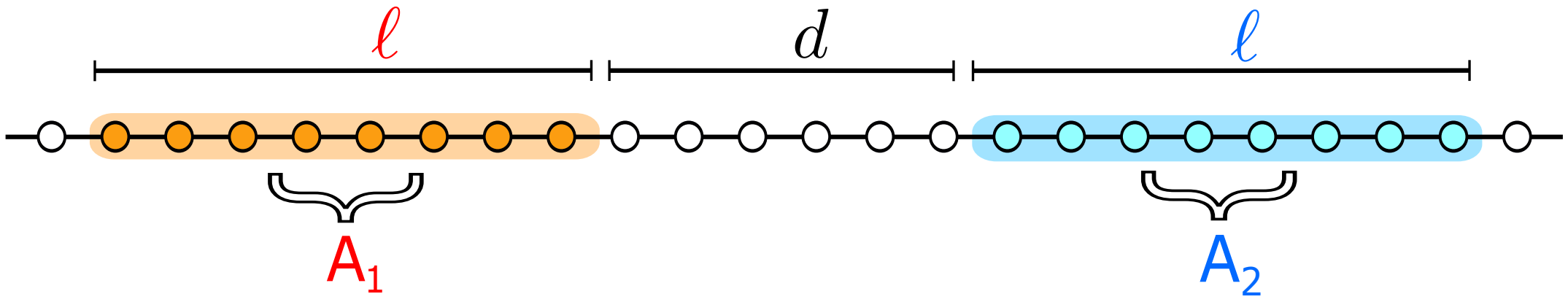}
\caption{ Setup used in this work. We consider the entanglement between two 
 non-complementary regions $A_1$ and $A_2$ of equal length $\ell$ at distance 
 $d$. The system is subject to dissipation described by the Lindblad equation.
}
\label{fig0:cartoon0}
\end{center}
\end{figure}
We focus on one-dimensional integrable systems, whose dynamics is constrained by an extensive number of local conserved quantities. These conservation laws ensure the existence of stable particle-like excitations, which are at the heart of hydrodynamic approaches~\cite{alba2021generalized}. In particular, we consider quadratic (free) bosonic and fermionic chains, whose Hamiltonians decompose into decoupled bosonic or fermionic modes. Well-known examples are the harmonic chain (bosonic) and, via the Jordan--Wigner transformation, the transverse-field Ising, XX, and XY chains (fermionic). The coupling to the environment is modeled by a Lindblad equation; to keep the dynamics quadratic, we restrict ourselves to Lindblad operators that are linear in the fermion or boson operators.

The main focus of this review is a general method to compute the leading behavior of entanglement-related quantities in the hydrodynamic limit of large length scales $\ell$ and long times $t$, with their ratio fixed. As we will see, a nontrivial scaling limit requires the dissipation rate to scale as $\gamma\sim 1/\ell$; we refer to this regime as the weakly-dissipative hydrodynamic limit. The framework generalizes to dissipative quadratic systems the quasiparticle picture~\cite{calabrese2005evolution,fagotti2008evolution,alba2017entanglement,calabrese2018entanglement}, which is the standard approach to entanglement dynamics in integrable systems.

The intuition behind the quasiparticle picture is as follows. In the absence of dissipation, the excess energy injected by the quench produces pairs (or, more generally, multiplets) of stable particle-like excitations, which propagate ballistically through the system with opposite velocities. The quasiparticles carry a thermodynamic entropy, determined by the statistical ensemble that describes the post-quench steady state; for quadratic systems, this ensemble is fully characterized by the diagonal two-point correlation functions. A pair contributes to the entanglement between two subsystems when its members are shared between them, and this contribution relies on the off-diagonal correlations between the quasiparticles. When the quench produces only entangled pairs, the contribution of a pair to the entanglement entropy equals its thermodynamic entropy. This correspondence between entanglement and thermodynamics breaks down for entangled multiplets: entanglement still spreads through the ballistic propagation of quasiparticles, but the contribution of a multiplet depends on the detailed structure of the off-diagonal correlations within it, and the quasiparticle picture has to be generalized accordingly. We should mention that for \textit{interacting} integrable systems the quasiparticle picture assumes that the quench produces only entangled pairs. This is justified for the so-called integrable initial states, but it is not expected to hold in general.

Crucially, the quasiparticle picture and its generalization to multiplets remain valid in open quadratic systems, once the ``dressing'' of the excitations by the environment is taken into account. For the von Neumann and R\'enyi entropies, the dissipative quasiparticle picture follows from the unitary one simply by dressing the diagonal correlations of the quasiparticles that form the pairs. This is not the case for the logarithmic negativity, which depends on the off-diagonal correlations, in contrast with the unitary case~\cite{alba2019quantum}. This observation is the central idea behind the results discussed in Section~\ref{sec:transport}.

The review is organized as follows. In Section~\ref{sec:negativity} we introduce the tools to quantify entanglement in mixed states, namely the bosonic and the fermionic negativity, and review how to compute them in Gaussian states. Section~\ref{sec:qp-unitary} reviews the quasiparticle picture for unitary dynamics. In Section~\ref{sec:lindblad-equation} we present the Lindblad equation for quadratic systems and show how to obtain the dynamics of the correlation functions. Section~\ref{sec:models} introduces the models that we consider (the Kitaev chain, the tight-binding chain, and the harmonic chain) together with the corresponding quench protocols. Before turning to many-body systems, in Section~\ref{sec:two-qubit} we discuss the minimal case of two fermionic sites, comparing several entanglement-related quantities. In Section~\ref{sec:ped} we give a pedagogical \emph{ab initio} derivation of the quasiparticle picture for the tight-binding chain with gain and loss, based on the stationary phase approximation. Section~\ref{sec:transport} presents the general framework in the weakly-dissipative hydrodynamic limit: we show how diagonal and off-diagonal correlations are transported by the ballistically propagating quasiparticles, and how dissipation modifies the entanglement content of each pair. This yields exact results for the entropies and for the logarithmic negativity in fermionic and bosonic systems with homogeneous dissipation. In Section~\ref{sec:loc} we apply the same framework to localized dissipation~\cite{caceffo2025}. Section~\ref{sec:integrable-lindblad} reviews known integrable Lindblad systems beyond the quadratic case, as a guide to future extensions. We conclude in Section~\ref{sec:conclusions}.

\section{Quantum information witnesses for mixed-state systems}
\label{sec:negativity}

\subsection{Entanglement measures for pure states}
\label{sec:pure}

For a closed quantum system in a pure state, the entanglement between a subsystem $W$ and its complement is uniquely quantified by the von Neumann entropy of the reduced density matrix $\rho_W$,
\begin{equation}
\label{eq:vn-def}
S_W := -\mathrm{Tr}\left(\rho_W \ln \rho_W\right).
\end{equation}
More generally, the R\'enyi entropies provide a family of entanglement measures defined as
\begin{equation}
\label{eq:renyi-def}
S_W^{(n)} := \frac{1}{1-n} \ln\left(\mathrm{Tr}\,\rho_W^n\right),
\end{equation}
for $n$ a positive real number. The von Neumann entropy is recovered in the limit $n\to 1$.

For a bipartition of the whole system into $W$ and its complement, the mutual information
\begin{equation}
I_{W:\bar W}^{(n)} = S_W^{(n)} + S_{\bar W}^{(n)} - S_{W\cup \bar W}^{(n)}
\end{equation}
measures the total (quantum and classical) correlations between the two parts. 
When the global state is pure, the mutual information equals twice the entanglement entropy, i.e. $I_{W:\bar W}^{(n)} = 2 S_W^{(n)}$.

In this review, we are interested in the entanglement between two non-complementary regions $A_1$ and $A_2$ (see Fig.~\ref{fig0:cartoon0}). For a pure global state, the reduced density matrix of $A=A_1\cup A_2$ is generally mixed, so neither the von Neumann entropy $S_A$ nor the R\'enyi entropies $S_A^{(n)}$ directly quantify the entanglement between $A_1$ and $A_2$; instead, they measure the entanglement between $A$ and its complement. The mutual information
\begin{equation}
I_{A_1:A_2}^{(n)} = S_{A_1}^{(n)} + S_{A_2}^{(n)} - S_{A_1\cup A_2}^{(n)}
\end{equation}
captures the total correlations between the two intervals, but it is not a proper entanglement measure: it includes classical correlations and, more importantly, for mixed global states (as encountered in open quantum systems) it fails to distinguish quantum from classical contributions.

Thus, for open systems, where the full density matrix is mixed, the von Neumann and R\'enyi entropies are not suitable to quantify the entanglement between $A_1$ and $A_2$. A computable entanglement monotone for mixed states is the logarithmic 
negativity~\cite{lee2000partial,vidal2002computable,eisert2006entanglement,plenio2005logarithmic,calabrese2012entanglement}, 
which we introduce in the following subsections.

\subsection{Bosonic versus fermionic negativity}
\label{sec:neg1}

To define the \textit{standard} logarithmic negativity, one introduces the partially transposed density matrix $\rho_A^{T_2}$, where the partial transposition is taken with respect to one of the intervals, say $A_2$. For two bases $\{e_i^{(1)}\}$ and $\{e_j^{(2)}\}$ of $A_1$ and $A_2$, respectively, the matrix elements of $\rho_A^{T_2}$ are defined as
\begin{equation}
\langle e_i^{(1)}, e_j^{(2)} | \rho_A^{T_2} | e_k^{(1)}, e_l^{(2)} \rangle
=
\langle e_i^{(1)}, e_l^{(2)} | \rho_A | e_k^{(1)}, e_j^{(2)} \rangle.
\end{equation}
The partial transpose need not be positive semidefinite, and its negative eigenvalues signal entanglement between the two intervals. The logarithmic negativity is defined as

\begin{equation}
\label{eq:neg-def}
\boxed{
\mathcal{E} := \ln \left( \mathrm{Tr} |\rho_A^{T_2}| \right)},
\end{equation}
where $|\rho_A^{T_2}| = \sqrt{(\rho_A^{T_2})^\dagger \rho_A^{T_2}}$.

For Gaussian free-boson systems, the partial transpose of a Gaussian state remains Gaussian, and the negativity can be computed efficiently from the two-point correlation functions~\cite{audenaert2002entanglement}. This is because, for bosons, the partial transposition corresponds to a simple sign reversal of the momenta in the covariance matrix, which preserves the Gaussian structure.

For free-fermion models, however, the situation is more subtle. The partial transpose of a fermionic Gaussian density matrix is not Gaussian. Indeed, it has been shown~\cite{eisler2015on} that $\rho_A^{T_2}$ can be decomposed as the sum of two Gaussian operators,
\begin{equation}
\label{eq:opm}
\rho_A^{T_2} = \frac{e^{-i\pi/4} O_+ + e^{i\pi/4} O_-}{\sqrt{2}},
\end{equation}
where $O_\pm$ are Gaussian operators whose spectra are determined by the fermionic two-point function. The presence of two distinct Gaussian terms, however, means that the full operator $\rho_A^{T_2}$ is not Gaussian, and its spectrum—and hence the negativity as defined in \eqref{eq:neg-def}—cannot be obtained directly from the two-point correlations.

Despite this difficulty, there is a natural way to define a computable entanglement measure for fermions, which also clarifies the origin of the decomposition~\eqref{eq:opm}. The standard partial transpose requires a tensor-product basis, which for fermions is provided by the Jordan--Wigner transformation. It is therefore a transposition in the spin language, which ignores the fermionic nature of the degrees of freedom. In particular, it does not respect the fermion-parity superselection rule, and for non-adjacent intervals the result depends on the Jordan--Wigner string connecting them. A better starting point is the observation that, for bosons, partial transposition is equivalent to partial time reversal (see Section~\ref{sec:boso-neg}). This suggests defining the fermionic partial transpose as a partial time-reversal transformation that acts directly on the fermionic operators~\cite{shapourian2017partial}.

To make this explicit, let us denote by $w^{(1)}$ and $w^{(2)}$ the Majorana operators of $A_1$ and $A_2$ (see Eq.~\eqref{eq:majo-def} below), respectively, and expand the reduced density matrix in products of Majorana operators,
\begin{equation}
\label{eq:rho-majo-exp}
\rho_A=\sum_{\kappa,\tau}\rho_{\kappa,\tau}\,(w^{(1)})^{\kappa}(w^{(2)})^{\tau}.
\end{equation}
Here $\kappa$ and $\tau$ are binary strings, $(w^{(\alpha)})^{\kappa}$ is the ordered product of the Majorana operators of $A_\alpha$ selected by $\kappa$, and $|\kappa|$ is their number. Since $\rho_A$ commutes with the fermion parity, only terms with $|\kappa|+|\tau|$ even appear. Up to a unitary transformation, which does not affect the spectrum, the standard partial transpose acts on each term as~\cite{eisler2015on}
\begin{equation}
\label{eq:pt-majo}
\rho_A^{T_2}=\sum_{\kappa,\tau}(-1)^{|\tau|(|\tau|-1)/2}\,\rho_{\kappa,\tau}\,(w^{(1)})^{\kappa}(w^{(2)})^{\tau},
\end{equation}
i.e., terms with $|\tau|=2,3 \bmod 4$ change sign. The fermionic partial transpose, or partial time-reversal, is instead defined as~\cite{shapourian2017partial}
\begin{equation}
\label{eq:ptr-majo}
\rho_A^{R_2}=\sum_{\kappa,\tau}i^{|\tau|}\,\rho_{\kappa,\tau}\,(w^{(1)})^{\kappa}(w^{(2)})^{\tau},
\end{equation}
which amounts to the replacement $w^{(2)}\to i\,w^{(2)}$ in each monomial. To compute the adjoint of $\rho_A^{R_2}$, note that the Hermitian conjugate of a monomial of degree $n=|\kappa|+|\tau|$ is the same product in reverse order, i.e., $[(w^{(1)})^{\kappa}(w^{(2)})^{\tau}]^\dagger=(-1)^{n(n-1)/2}(w^{(1)})^{\kappa}(w^{(2)})^{\tau}$. Hermiticity of $\rho_A$ thus implies $\rho^*_{\kappa,\tau}(-1)^{n(n-1)/2}=\rho_{\kappa,\tau}$, and therefore $(\rho_A^{R_2})^\dagger=\sum_{\kappa,\tau}(-i)^{|\tau|}\rho_{\kappa,\tau}(w^{(1)})^{\kappa}(w^{(2)})^{\tau}$: taking the adjoint only changes $i^{|\tau|}$ into $(-i)^{|\tau|}$. The elementary identity $[e^{-i\pi/4}i^{m}+e^{i\pi/4}(-i)^{m}]/\sqrt2=(-1)^{m(m-1)/2}$ shows that Eq.~\eqref{eq:pt-majo} is precisely the decomposition~\eqref{eq:opm}, with
\begin{equation}
O_+=\rho_A^{R_2},\qquad O_-=(\rho_A^{R_2})^\dagger.
\end{equation}
The standard partial transpose is thus a superposition of the partial time-reversal and of its adjoint, and the fermionic negativity is obtained by keeping only one of the two terms.

The partial time-reversal has several properties that make it the natural fermionic counterpart of the partial transpose~\cite{shapourian2017partial,shapourian2019entanglement}. First, when applied to a Gaussian state it yields a Gaussian operator, whose covariance matrix is obtained from that of $\rho_A$ by $\Gamma^{12}\to i\Gamma^{12}$, $\Gamma^{21}\to i\Gamma^{21}$, and $\Gamma^{22}\to-\Gamma^{22}$ (see Eq.~\eqref{eq:gammapm} below). Second, $\rho_A^{R_2}$ is not Hermitian, and the relevant quantity is its trace norm $\|\rho_A^{R_2}\|_1=\mathrm{Tr}\sqrt{\rho_A^{R_2}(\rho_A^{R_2})^\dagger}$. Third, the resulting negativity vanishes for states that are separable in the fermionic sense, i.e., mixtures of products of parity-even states of $A_1$ and $A_2$, and it does not increase under local operations that preserve the local fermion parity, assisted by classical communication~\cite{shapourian2019entanglement}. Finally, for pure states it coincides with the standard negativity, i.e., with the R\'enyi-$1/2$ entropy of $A_1$. The two measures generically differ for mixed states, as we illustrate in Section~\ref{sec:two-qubit}.

The so-called {\it fermionic negativity}~\cite{shapourian2017many,shapourian2017partial,shapourian2019finite,eisert2018entanglement,shapourian2019entanglement} is therefore defined as
\begin{equation}
\label{eq:e-f}
\boxed{
\mathcal{E} := \ln \|\rho_A^{R_2}\|_1=\ln \mathrm{Tr} \sqrt{O_+ O_-}}.
\end{equation}
The product $O_+ O_-$ is itself a Gaussian operator because $O_\pm$ are Gaussian. This implies that the fermionic negativity can be computed effectively from the fermionic two-point functions, circumventing the non-Gaussianity of the partial transpose. With a slight abuse of notation, we denote both the standard and the fermionic negativity by $\mathcal E$: for fermionic chains $\mathcal E$ always denotes the fermionic negativity, except in Section~\ref{sec:two-qubit}, where the standard one is denoted $\mathcal E_{\mathrm{std}}$. In the following sections, we review in detail the computation of the bosonic and fermionic negativity in Gaussian states, and discuss their physical interpretation in the context of hydrodynamic quantum information spreading.

\subsection{Negativity in free-fermion models}
\label{sec:ferm-neg}

We now specialize to free-fermion models. Let us consider generic lattice systems described by quadratic Hamiltonians in terms of standard Dirac fermion operators $c_j, c_j^\dagger$, satisfying $\{c_j^\dagger, c_{j'}\} = \delta_{j,j'}$, with $j,j'\in[1,L]$ labeling the lattice sites. It is convenient to introduce two species of Majorana fermion operators,
\begin{equation}
\label{eq:majo-def}
w_{1,j} = c_j^\dagger + c_j, \qquad w_{2,j} = i(c_j - c_j^\dagger),
\end{equation}
which satisfy the anticommutation relations
\begin{equation}
\label{eq:majo-comm}
\{w_{s,j}, w_{s',j'}\} = 2\delta_{s,s'}\delta_{j,j'}.
\end{equation}

For a Gaussian fermionic state, all information is encoded in the Majorana covariance matrix $\Gamma$, defined as
\begin{equation}
\label{eq:gamma-def}
\Gamma_{j,j'} =
\begin{pmatrix}
\langle w_{1,j} w_{1,j'}\rangle - \delta_{j,j'} & \langle w_{1,j} w_{2,j'}\rangle \\
\langle w_{2,j} w_{1,j'}\rangle & \langle w_{2,j} w_{2,j'}\rangle - \delta_{j,j'}
\end{pmatrix},
\end{equation}
where the expectation value is taken with respect to the Gaussian state $\rho$, i.e. $\langle w_{s,j} w_{s',j'}\rangle = \mathrm{Tr}(\rho\, w_{s,j} w_{s',j'})$. For later convenience, we arrange the Majorana operators into a vector
\begin{equation}
\label{eq:r-ferm}
\hat r = (w_{1,1}, w_{2,1}, w_{1,2}, w_{2,2}, \dots, w_{1,L}, w_{2,L})^T.
\end{equation}
This ordering allows us to use a unified formalism for both fermionic and bosonic Lindblad equations (see Section~\ref{sec:lindblad-equation}).

To compute the fermionic negativity, we restrict the covariance matrix to the subsystem $A = A_1 \cup A_2$ (see Fig.~\ref{fig0:cartoon0}). We denote by $\Gamma^{\alpha\beta}$, with $\alpha,\beta\in\{1,2\}$, the blocks of $\Gamma$ corresponding to $j\in A_\alpha$ and $j'\in A_\beta$. For two intervals of equal length $\ell$, each $\Gamma^{\alpha\beta}$ is a $2\ell \times 2\ell$ matrix. We then define the matrices
\begin{equation}
\label{eq:gammapm}
\Gamma^\pm =
\begin{pmatrix}
\Gamma^{11} & \pm i \Gamma^{12} \\
\pm i \Gamma^{21} & -\Gamma^{22}
\end{pmatrix}.
\end{equation}
The matrices $\Gamma^\pm$ are precisely the covariance matrices of the Gaussian operators $O_\pm$ appearing in the decomposition of the partially transposed density matrix \eqref{eq:opm}.

The matrix $\Gamma^\times$ associated with the (normalized) product $O_+ O_-$ is obtained as~\cite{eisler2015on}
\begin{equation}
\label{eq:gammaT}
\Gamma^\times = \frac{1}{2}\left[\mathds{1}_{4\ell} - (\mathds{1}_{4\ell} + \Gamma^+ \Gamma^-)^{-1}(\Gamma^+ + \Gamma^-)\right].
\end{equation}
The fermionic negativity is then computed from the spectrum of $\Gamma^\times$. Let $\nu_j$ denote the eigenvalues of $\Gamma^\times$, which lie in $[0,1]$ and come in pairs $\nu_j$, $1-\nu_j$. The fermionic negativity is given by~\cite{eisert2018entanglement,shapourian2019entanglement}
\begin{equation}
\label{eq:neg-majo}
\mathcal{E} = \frac{1}{2}\sum_{j=1}^{4\ell} \ln\left[\nu_j^{1/2} + \left(1-\nu_j\right)^{1/2}\right] - \frac{1}{2}S_A^{(2)},
\end{equation}
where $S_A^{(n)}$ are the R\'enyi entropies of the reduced density matrix of $A$. The latter are computed from the eigenvalues $\mu_j$ of $\Gamma$ restricted to $A$ via
\begin{equation}
\label{eq:renyi-ferm}
S_A^{(n)} = \frac{1}{2}\frac{1}{1-n}\sum_{j=1}^{4\ell} \ln\left[\left(\frac{1+\mu_j}{2}\right)^n + \left
(\frac{1-\mu_j}{2}\right)^n\right].
\end{equation}
The factor $1/2$ in \eqref{eq:renyi-ferm} accounts for the pairing of the eigenvalues of $\Gamma$ as $\pm\mu_j$, each giving the same contribution. The second term in \eqref{eq:neg-majo} arises from the normalization $\mathrm{Tr}(O_+ O_-)$ (see, e.g., Ref.~\cite{eisert2018entanglement}).

Equations~\eqref{eq:gammaT} and~\eqref{eq:neg-majo} follow from a few elementary properties of fermionic Gaussian operators. A Gaussian operator can be written as $O\propto\exp(\frac{1}{4}w^TWw)$, with $w$ the vector of Majorana operators and $W$ a complex antisymmetric matrix, and its covariance matrix is $\Gamma=-\tanh(W/2)$, i.e., $e^{W}=(\mathds{1}-\Gamma)(\mathds{1}+\Gamma)^{-1}$. The quadratic forms $q(W)=\frac{1}{4}w^TWw$ satisfy $[q(W_1),q(W_2)]=q([W_1,W_2])$, i.e., they provide a representation of the Lie algebra of antisymmetric matrices. By the Baker--Campbell--Hausdorff formula, which expresses the logarithm of a product of exponentials through nested commutators, this implies that the product of two Gaussian operators is Gaussian, $e^{q(W_1)}e^{q(W_2)}=e^{q(W_\times)}$, with $e^{W_\times}=e^{W_1}e^{W_2}$. Writing $e^{W_i}=(\mathds{1}-\Gamma_i)(\mathds{1}+\Gamma_i)^{-1}$ and using
\begin{equation}
(\mathds{1}+\Gamma_1)\left(\mathds{1}\pm e^{W_1}e^{W_2}\right)(\mathds{1}+\Gamma_2)=(\mathds{1}+\Gamma_1)(\mathds{1}+\Gamma_2)\pm(\mathds{1}-\Gamma_1)(\mathds{1}-\Gamma_2),
\end{equation}
the covariance matrix $\Gamma_\times=(\mathds{1}-e^{W_\times})(\mathds{1}+e^{W_\times})^{-1}$ of the product is found to be
\begin{equation}
\label{eq:gamma-prod}
\Gamma_\times=(\mathds{1}+\Gamma_1)^{-1}(\Gamma_1+\Gamma_2)(\mathds{1}+\Gamma_1\Gamma_2)^{-1}(\mathds{1}+\Gamma_1).
\end{equation}
This matrix is similar to $(\mathds{1}+\Gamma_1\Gamma_2)^{-1}(\Gamma_1+\Gamma_2)$, and therefore has the same eigenvalues, which come in pairs $\pm\mu^\times_j$. For $\Gamma_1=\Gamma^+$ and $\Gamma_2=\Gamma^-$, Eq.~\eqref{eq:gammaT} is simply a convenient rescaling of this matrix, whose eigenvalues $\nu_j=(1\mp\mu^\times_j)/2$ are the occupations of the normal modes of the normalized product $\rho_\times=O_+O_-/\mathrm{Tr}(O_+O_-)$. Note that $O_+O_-=\rho_A^{R_2}(\rho_A^{R_2})^\dagger$ is positive semidefinite, so that $\rho_\times$ is a genuine Gaussian density matrix. It follows that
\begin{equation}
\mathrm{Tr}\sqrt{O_+O_-}=\sqrt{\mathrm{Tr}(O_+O_-)}\;\mathrm{Tr}\sqrt{\rho_\times}
=\sqrt{\mathrm{Tr}(O_+O_-)}\;\prod_{j=1}^{2\ell}\left[\nu_j^{1/2}+(1-\nu_j)^{1/2}\right],
\end{equation}
where the product runs over one eigenvalue of each pair. Finally, the Majorana monomials in Eq.~\eqref{eq:rho-majo-exp} are orthogonal with respect to the Hilbert--Schmidt scalar product, and the partial time-reversal multiplies their coefficients by phases. Hence $\mathrm{Tr}(O_+O_-)=\mathrm{Tr}[\rho_A^{R_2}(\rho_A^{R_2})^\dagger]=\mathrm{Tr}\rho_A^2=e^{-S^{(2)}_A}$, and taking the logarithm gives Eq.~\eqref{eq:neg-majo}.

The computation simplifies considerably when the Gaussian state has a well-defined fermion number. This occurs, for instance, in out-of-equilibrium dynamics starting from initial states with fixed particle number, evolving under Hamiltonians that conserve the total fermion number $\hat N = \sum_j c_j^\dagger c_j$. In this case, the anomalous correlators $\langle c_j c_l\rangle$ and $\langle c_j^\dagger c_l^\dagger\rangle$ vanish, and one can work directly with the Dirac correlation matrix
\begin{equation}
\label{eq:corr-dirac}
C_{jl} = \langle c_j^\dagger c_l\rangle.
\end{equation}
Defining the matrix $G_{jl} = 2C_{jl} - \delta_{jl}$, and its restriction to the subsystem $A$ as
\begin{equation}
\label{eq:gij}
G =
\begin{pmatrix}
G^{11} & G^{12} \\
G^{21} & G^{22}
\end{pmatrix},
\end{equation}
with $G^{\alpha\beta}$ the $\ell\times \ell$ blocks for $j\in A_\alpha$, $l\in A_\beta$, we construct the analogues of $\Gamma^\pm$:
\begin{equation}
\label{eq:gpm}
G^\pm =
\begin{pmatrix}
G^{11} & \pm i G^{12} \\
\pm i G^{21} & -G^{22}
\end{pmatrix}.
\end{equation}
The analogous matrix in the Dirac basis is then
\begin{equation}
\label{eq:gammaT-dirac}
G^\times = \frac{1}{2}\left[\mathds{1}_{2\ell} - (\mathds{1}_{2\ell} + G^+ G^-)^{-1}(G^+ + G^-)\right].
\end{equation}
Each eigenvalue $\xi_j$ of $G^\times$ yields the pair $\nu=\xi_j,\,1-\xi_j$ of eigenvalues of $\Gamma^\times$. Consequently, the negativity becomes~\cite{shapourian2019finite}
\begin{equation}
\label{eq:neg-comput}
\boxed{
\mathcal{E} = \sum_{j=1}^{2\ell} \ln\left[\xi_j^{1/2} + (1-\xi_j)^{1/2}\right] - \frac{1}{2}S_A^{(2)}},
\end{equation}
with
\begin{equation}
\label{eq:renyi-dirac}
S_A^{(n)} = \frac{1}{1-n}\sum_{j=1}^{2\ell} \ln\left[\left(\frac{1+\lambda_j}{2}\right)^n + \left(\frac{1-\lambda_j}{2}\right)^n\right],
\end{equation}
where $\lambda_j$ are the eigenvalues of $G$ restricted to $A$.

The logarithmic negativity has been extensively employed to characterize entanglement in a variety of settings, including harmonic oscillators~\cite{audenaert2002entanglement,ferraro2008thermal,anders2008entanglement,marcovitch2009critical,eisler2014entanglement,sherman2016nonzero,denobili2016entanglement}, spin models~\cite{alba2013entanglement,chung2014entanglement,calabrese2013entanglementnegativity,wu2020entanglement,lu2020entanglement,wichterich2009scaling,wichterich2010universality,bayat2012entanglement,ruggiero2016entanglement,turkeshi2020entanglement,mbeng2017negativity,wald2020entanglement,shapourian2017partial}, and conformal field theory~\cite{calabrese2012entanglement,calabrese2013entanglementnegativity,calabrese2014finite,wen2015entanglement,ruggiero2016negativity,cornfeld2019measuring,kudler2020correlation}. Its out-of-equilibrium dynamics after quantum quenches has also received considerable attention~\cite{coser2014entanglement,alba2019quantum,feldman2019dynamics,kudler2020correlation,kudler2021the,gruber2020time,elben2020mixed,murciano2021quench,parez2022dynamics}. In particular, Ref.~\cite{alba2019quantum} showed that in the hydrodynamic limit $\ell,t,d\to\infty$ with the ratios $\ell/t$ and $d/t$ fixed, the negativity (both standard and fermionic) satisfies
\begin{equation}
\label{eq:e-mi}
\mathcal{E} = \frac{1}{2} I_{A_1:A_2}^{(1/2)},
\end{equation}
where $I_{A_1:A_2}^{(1/2)}$ is the R\'enyi mutual information with R\'enyi index $1/2$. This result, verified for free-boson and free-fermion systems, and recently extended to generic local quantum circuits~\cite{bertini2022entanglement}, is intriguing because the mutual information is generally not a direct measure of entanglement but rather an upper bound~\cite{wolf2008area}. In the presence of dissipation, as we will discuss, this relation is modified.

\subsection{Logarithmic negativity in free-boson models}
\label{sec:boso-neg}

We now turn to quadratic bosonic chains. Let us consider a system of $L$ bosonic modes described by creation and annihilation operators $b_j, b_j^\dagger$ satisfying $[b_j, b_{j'}^\dagger] = \delta_{j,j'}$. It is convenient to introduce the quadrature operators
\begin{equation}
\hat x_j = \frac{1}{\sqrt{2}}(b_j^\dagger + b_j), \qquad
\hat p_j = -\frac{i}{\sqrt{2}}(b_j - b_j^\dagger),
\end{equation}
which satisfy the canonical commutation relations $[\hat x_j, \hat p_{j'}] = i\delta_{j,j'}$. As for the fermionic case, we arrange the quadrature operators into a vector
\begin{equation}
\label{eq:r-vect}
\hat r := (\hat x_1, \hat p_1, \hat x_2, \hat p_2, \dots, \hat x_L, \hat p_L)^T.
\end{equation}
The canonical commutation relations can then be succinctly written as
\begin{equation}
\label{eq:comm}
[\hat r_m, \hat r_n] = i \Omega_{m,n}, \qquad
\Omega = \bigoplus_{j=1}^L \begin{pmatrix} 0 & 1 \\ -1 & 0 \end{pmatrix},
\end{equation}
where $\Omega$ is the symplectic matrix with a two-by-two block structure: $\lfloor \Omega_{ij} \rceil = i\sigma_y \delta_{ij}$. Here and in the following, $\lfloor M_{ij}\rceil$ denotes the $2\times2$ block of a matrix $M$ associated with the sites $i$ and $j$.

For a Gaussian bosonic state, the second moments are encoded in the covariance matrix $\Gamma$, defined as
\begin{equation}
\label{eq:gamma-bos}
\Gamma_{j,j'} = \langle \{\hat r_j, \hat r_{j'}\} \rangle,
\end{equation}
with the anticommutator $\{\hat r_j, \hat r_{j'}\} = \hat r_j \hat r_{j'} + \hat r_{j'} \hat r_j$. Unlike the fermionic case, the covariance matrix of a bosonic Gaussian state must satisfy the positivity (or uncertainty) condition $\Gamma + i\Omega \ge 0$, which ensures the physicality of the state.

A key simplification for bosonic systems is that the partial transpose of a Gaussian state remains Gaussian. Indeed, for bosons, partial transposition with respect to a subsystem $A_2$ corresponds simply to reversing the sign of the momenta $\hat p_j$ for all $j \in A_2$~\cite{audenaert2002entanglement}. In terms of the covariance matrix, this operation is realized as
\begin{equation}
\label{eq:gamma-T2}
\Gamma^{T_2} = J_{A_2} \Gamma_{A_1\cup A_2} J_{A_2},
\end{equation}
where $\Gamma_{A_1\cup A_2}$ is the covariance matrix restricted to $A = A_1\cup A_2$, and $J_{A_2}$ is the block-diagonal matrix
\begin{equation}
J_{A_2} =
\begin{cases}
\lfloor J_{A_2} \rceil = \sigma_z \delta_{ij}, & j \in A_2, \\
\lfloor J_{A_2} \rceil = \mathds{1}_2 \delta_{ij}, & j \notin A_2,
\end{cases}
\end{equation}
with $\sigma_z = \mathrm{diag}(1,-1)$. Physically, this operation corresponds to time reversal on the selected subsystem.

This is easily understood in terms of the Wigner function of the density matrix. Setting $\hbar=1$, the Wigner function is defined as
\begin{equation}
W_\rho(q,p)
=
\frac{1}{(2\pi)^N}
\int \mathrm{d}^N y\,
e^{-i p\cdot y}
\left\langle q+\frac{y}{2}
\middle| \rho \middle|
q-\frac{y}{2}\right\rangle,
\end{equation}
and its inverse is
\begin{equation}
\langle x|\rho|x'\rangle
=
\int \mathrm{d}^N p\,
e^{i p\cdot(x-x')}
W_\rho\!\left(\frac{x+x'}{2},p\right),
\end{equation}
where $q,p,x,x',y$ are $N$-component vectors. The Wigner function therefore determines all the matrix elements of $\rho$: its position argument is the midpoint $(x+x')/2$, while the momentum is Fourier-conjugate to the difference $x-x'$. Partial transposition with respect to $A_2$ exchanges $x_{A_2}$ and $x'_{A_2}$, which leaves the midpoint unchanged and reverses the sign of the difference. It is thus equivalent to $p_{A_2}\to-p_{A_2}$.

The logarithmic negativity is then obtained from the spectrum of the partially transposed covariance matrix $\Gamma^{T_2}$. Let $\{\mu_j\}$ be the eigenvalues of $i\Omega \Gamma^{T_2}$, whose absolute values are the symplectic eigenvalues of $\Gamma^{T_2}$. For a physical state, these eigenvalues come in pairs $\pm \mu_j$. The logarithmic negativity is given by~\cite{audenaert2002entanglement}
\begin{equation}
\label{eq:neg-bos-q}
\mathcal{E} = -\frac{1}{2} \sum_j \ln\left[\min(1, |\mu_j|)\right]
= -\sum_j \ln\left[\min(1, \mu_j)\right],
\end{equation}
where in the second equality we used that the eigenvalues are organized in pairs. Equivalently, only the symplectic eigenvalues $\mu_j < 1$ contribute, and the negativity can be written as
\begin{equation}
\mathcal{E} = \sum_{j: \mu_j < 1} \ln\left(\frac{1}{\mu_j}\right).
\end{equation}
The presence of eigenvalues $\mu_j < 1$ signals that the partial transpose has negative eigenvalues, which is the hallmark of entanglement between the two subsystems.

In contrast with the fermionic case, the bosonic partial transpose preserves Gaussianity, so that the negativity follows directly from the covariance matrix via \eqref{eq:neg-bos-q}.
The bosonic negativity formula \eqref{eq:neg-bos-q} has been widely used to study entanglement in harmonic lattices~\cite{audenaert2002entanglement,ferraro2008thermal,anders2008entanglement,marcovitch2009critical,eisler2014entanglement,sherman2016nonzero,denobili2016entanglement}, as well as in the context of out-of-equilibrium dynamics after quantum quenches~\cite{alba2019quantum,coser2014entanglement}. 

\section{Quasiparticle picture for unitary dynamics}
\label{sec:qp-unitary}

\begin{figure}[t] \begin{center}
\includegraphics[width=.75\textwidth]{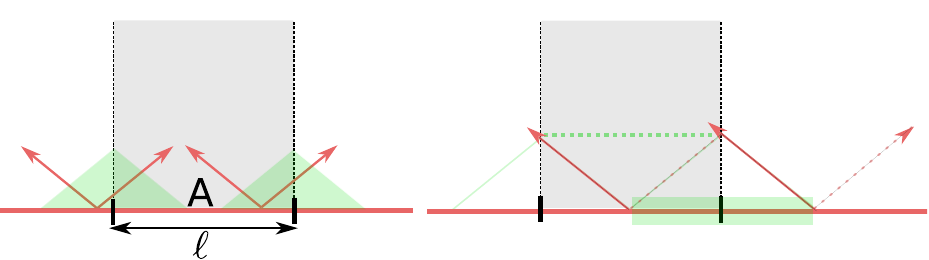}
\caption{ Quasiparticle picture for quantum quenches in closed systems. After the quench, pairs of entangled quasiparticles are produced everywhere in the system, and the two members of each pair travel with opposite velocities. The von Neumann entropy is proportional to the number of pairs shared between subsystem $A$ and the rest. At short times, $2|v|t<\ell$ (left panel), the shared pairs are those produced near the edges of $A$, in shaded regions of total length $4|v|t$. At long times, $2|v|t>\ell$ (right panel), they are produced in regions of total length $2\ell$ (only the region to the right of $A$ is shown), and the entropy exhibits a volume-law scaling.
}
\label{fig1:quasi}
\end{center}  
\end{figure}

In this section we review the quasiparticle picture for entanglement spreading after a homogeneous quantum quench in an integrable system~\cite{calabrese2005evolution,fagotti2008evolution,alba2017entanglement,alba2018entanglement,calabrese2018entanglement}. We follow the presentation of Refs.~\cite{calabrese2005evolution,calabrese2007quantum,fagotti2008evolution,alba2017entanglement,alba2021generalized}, and we aim at making explicit which physical ingredients enter the final formula and why. For broader reviews of the out-of-equilibrium dynamics of isolated quantum many-body systems we refer to Refs.~\cite{polkovnikov2011colloquium,eisert2015quantum,gogolin2016equilibration,calabrese2016introduction}.

\subsection{Setup and the generalized Gibbs ensemble}
\label{sec:qp-setup}

We consider a one-dimensional integrable system prepared in a homogeneous initial state \(|\Psi_0\rangle\), which is not an eigenstate of the post-quench Hamiltonian \(H\). After the quench, the system evolves unitarily as
\[
|\Psi(t)\rangle = e^{-iHt}|\Psi_0\rangle .
\]
The state of the full system remains pure at all times, but local observables relax to stationary values. In generic systems these are described by a Gibbs ensemble, i.e., the system thermalizes. Integrable systems, instead, possess an extensive number of local and quasilocal conserved quantities \(\hat Q_j\), which constrain the dynamics and prevent thermalization. Their stationary local properties are captured by the Generalized Gibbs Ensemble (GGE)~\cite{rigol2007relaxation}
\begin{equation}
\label{eq:gge}
\rho_{\rm GGE}=\frac{1}{Z}\exp\Big(-\sum_j\beta_j\hat Q_j\Big),
\end{equation}
where the Lagrange multipliers \(\beta_j\) are fixed by the expectation values of the charges in the initial state, \(\mathrm{Tr}(\rho_{\rm GGE}\hat Q_j)=\langle\Psi_0|\hat Q_j|\Psi_0\rangle\). More precisely, at long times the reduced density matrix of any finite subsystem converges to that of the GGE~\cite{fagotti2013reduced}. The GGE was proposed in Ref.~\cite{rigol2007relaxation}, and its validity is well established for free-fermion and free-boson models, in which the conserved charges are the occupations of the normal modes or linear combinations of them~\cite{cassidy2011generalized,calabrese2011quantum,fagotti2013reduced,essler2016quench,vidmar2016generalized}. In interacting integrable models the situation turned out to be subtler. A GGE built from the local charges alone fails to describe the steady state after quenches in the XXZ chain~\cite{wouters2014quenching,pozsgay2014correlations}, as shown by the quench action approach~\cite{caux2013time,caux2016quench}. Agreement is restored once the quasilocal conserved charges are included~\cite{ilievski2015quasilocal,ilievski2015complete}, which leads to the notion of a complete GGE. Signatures of the absence of thermalization and of the GGE have also been observed in experiments with ultracold atomic gases~\cite{kinoshita2006quantum,langen2015experimental}. We refer to Refs.~\cite{essler2016quench,vidmar2016generalized,caux2016quench} for reviews.

In the thermodynamic limit, the GGE is equivalently characterized by a set of root densities \(\{\rho_n(\lambda)\}\), where \(n\) labels the quasiparticle species (for instance, bound states of elementary quasiparticles in interacting systems) and \(\lambda\) is the rapidity. In non-interacting systems there is a single species, \(n=1\), and \(\lambda=k\) is the quasimomentum.

The quasiparticle picture assumes that, after the quench, the entanglement between a subsystem \(A\) and its complement \(\bar A\) is carried by entangled pairs (or, more generally, multiplets~\cite{bertini2018entanglement,bastianello2018spreading}) of quasiparticles that propagate ballistically. In the simplest and most common situation, the quasiparticles are produced in pairs with opposite momenta \(k\) and \(-k\), and move with group velocities \(v(k)=\epsilon'(k)=-v(-k)\). In interacting integrable systems, the quasiparticles are the excitations over the GGE, and their velocities are ``dressed'' by the interactions~\cite{bonnes2014light,castroalvaredo2016emergent,bertini2016transport}.

\subsection{Thermodynamic data: root densities}
\label{sec:qp-root}

The first ingredient is the root density \(\rho_n(\lambda)\), i.e., the density of quasiparticles of species \(n\) with rapidity \(\lambda\), per unit rapidity and per unit length. Its meaning is simplest in free models. There, the eigenstates of the post-quench Hamiltonian are Fock states of the normal modes \(\eta_k\), the mode occupations \(\hat n_k=\eta_k^\dagger\eta_k\) are conserved, and the GGE is fully specified by their expectation values in the initial state. In the thermodynamic limit the allowed quasimomenta \(k=2\pi I/L\), with \(I\) integer, become dense with density \(1/(2\pi)\), and
\begin{equation}
\label{eq:rho-free}
\rho(k)=\frac{1}{2\pi}\langle\Psi_0|\hat n_k|\Psi_0\rangle,\qquad \rho_t(k)=\frac{1}{2\pi}.
\end{equation}
For instance, for the magnetic field quench in the Ising chain discussed in Section~\ref{sec:quench}, \(2\pi\rho(k)=(1-\cos\Delta_k)/2\). Stationary expectation values of local observables are expressed as integrals over \(\rho(k)\); for a conserved charge \(\hat Q=\sum_k q(k)\hat n_k\), the density is simply \(\langle q\rangle=\int dk\,q(k)\rho(k)\).

In interacting Bethe-ansatz solvable models, the eigenstates are labeled by sets of rapidities that satisfy the Bethe equations. In the thermodynamic limit, the rapidities organize into strings, i.e., bound states of elementary quasiparticles, which define the species \(n\). Each species is described by the density \(\rho_n(\lambda)\) of occupied rapidities and by the density \(\rho_{h,n}(\lambda)\) of unoccupied ones (``holes''). They are related by the Bethe--Takahashi equations~\cite{takahashi1999}
\begin{equation}
\label{eq:bt}
\rho_{t,n}(\lambda)\equiv\rho_n(\lambda)+\rho_{h,n}(\lambda)=a_n(\lambda)-\sum_m\int d\mu\, T_{n,m}(\lambda-\mu)\rho_m(\mu),
\end{equation}
where \(a_n(\lambda)\) is the derivative of the bare momentum of a bound state, divided by \(2\pi\), and \(T_{n,m}\) is the scattering kernel. The effect of the interactions is that the density of available states \(\rho_{t,n}\) is not a constant, as in Eq.~\eqref{eq:rho-free}, but depends on the occupations of all species. A macrostate is thus fully specified by the filling functions \(\vartheta_n(\lambda)=\rho_n(\lambda)/\rho_{t,n}(\lambda)\), or, equivalently, by the ratios
\[
\eta_n(\lambda) = \frac{\rho_{h,n}(\lambda)}{\rho_n(\lambda)}=\frac{1}{\vartheta_n(\lambda)} - 1.
\]
Expectation values of local conserved charges read \(\langle q\rangle = \sum_n \int d\lambda\, q_n(\lambda)\rho_n(\lambda)\), with \(q_n(\lambda)\) the bare charge eigenvalue of a quasiparticle. After a quench, the root densities of the GGE are fixed by the initial state. They can be obtained with the quench action approach~\cite{caux2013time,caux2016quench} or, for generic low-entangled initial states, via the string--charge duality~\cite{ilievski2016string}.

\subsection{Entanglement content of a quasiparticle pair}
\label{sec:qp-content}

The second ingredient is the entanglement \(s_n(\lambda)\) carried by a pair of quasiparticles. In free models it can be computed directly. Many quenches in free systems, such as the magnetic field quench in the Ising chain (Section~\ref{sec:quench}), produce initial states of the form
\begin{equation}
\label{eq:pair-state}
|\Psi_0\rangle\propto\prod_{k>0}\left(1+\mathcal K(k)\,\eta_k^\dagger\eta_{-k}^\dagger\right)|0\rangle,
\end{equation}
where \(|0\rangle\) is the vacuum of the post-quench modes. (For the Ising chain, \(|\mathcal K(k)|=\tan(\Delta_k/2)\), consistent with \(2\pi\rho(k)=\sin^2(\Delta_k/2)\).) Each factor is a pure state of the two modes \(k\) and \(-k\), and correlations exist only within each pair, with \(\langle\hat n_k\rangle=\langle\hat n_{-k}\rangle=n_k=|\mathcal K(k)|^2/(1+|\mathcal K(k)|^2)\). Consider a pair whose members lie on opposite sides of the boundary of \(A\). Tracing out the member outside leaves the other one in a mixed state with eigenvalues \(n_k\) and \(1-n_k\), so the pair contributes \(-n_k\ln n_k-(1-n_k)\ln(1-n_k)\) to the entanglement entropy. With \(2\pi\rho(k)=n_k\) (cf. Eq.~\eqref{eq:rho-free}), this is precisely \(2\pi\) times the Yang--Yang entropy density of the GGE~\cite{yang1969thermodynamics,takahashi1999},
\begin{equation}
s_{\rm YY}[\rho(k)] =
\frac{1}{2\pi}\log\frac{1}{2\pi}
- \rho(k)\log\rho(k)
- \left(\frac{1}{2\pi}-\rho(k)\right)
\log\left(\frac{1}{2\pi}-\rho(k)\right),
\label{eq:sYY-free}
\end{equation}
where \(1/(2\pi)\) is the total density of available states; the factor \(2\pi\) is absorbed in the integration measure in Eq.~\eqref{eq:S-free} below. For pair-structured quenches in free models, the entanglement content of a pair therefore coincides with its contribution to the thermodynamic entropy of the GGE. For free bosons the same argument holds, with the initial state of squeezed form and the bosonic entropy \((n_k+1)\ln(n_k+1)-n_k\ln n_k\). The same argument also gives the R\'enyi entropies, by replacing the von Neumann entropy of each mode with its R\'enyi counterpart \(\ln[n_k^\alpha+(1-n_k)^\alpha]/(1-\alpha)\).

In interacting integrable models such a direct computation is not available. The entanglement content is then fixed by requiring that, at long times, the entanglement entropy of a large interval \(A\) of length \(\ell\) saturates to the thermodynamic entropy of the GGE, which is extensive in \(\ell\)~\cite{alba2017entanglement,alba2021generalized}. This gives
\[
s_n(\lambda) = s_{\rm YY}[\rho_n(\lambda)] ,
\]
with the Yang--Yang entropy density
\begin{equation}
s_{\rm YY}[\rho_n(\lambda)] =
\rho_{t,n}(\lambda)\ln\rho_{t,n}(\lambda)
- \rho_n(\lambda)\ln\rho_n(\lambda)
- (\rho_{t,n}(\lambda)-\rho_n(\lambda))
\ln(\rho_{t,n}(\lambda)-\rho_n(\lambda)).
\label{eq:sYY-int}
\end{equation}
Equation~\eqref{eq:sYY-int} has a simple combinatorial meaning. In a rapidity window \(d\lambda\) there are \(L\rho_{t,n}d\lambda\) available states and \(L\rho_n d\lambda\) quasiparticles, which obey an exclusion principle. The number of ways of placing the quasiparticles is the binomial coefficient of these two numbers, and its logarithm, by Stirling's formula, is \(L\,s_{\rm YY}[\rho_n(\lambda)]\,d\lambda\). In the quasiparticle picture, \(s_{\rm YY}[\rho_n(\lambda)]\) is interpreted as the entanglement carried by the pairs with rapidity \(\lambda\). This identification relies on the pair structure of the initial state, which is guaranteed for the so-called integrable initial states~\cite{piroli2017what}. Note also that it holds for the von Neumann entropy only. In interacting models the R\'enyi entropies of the stationary state are not obtained by the analogous replacement in Eq.~\eqref{eq:sYY-int}~\cite{alba2017quench}, and their growth is not captured by the quasiparticle picture in its simplest form~\cite{alba2019towards,bertini2022growth}.

\subsection{Kinematic factor: counting shared pairs}
\label{sec:qp-kinematics}

The third ingredient is the kinematic factor that counts how many entangled pairs are shared 
between the subsystem \(A\) and its complement as a function of time. 
Consider an interval \(A=[0,\ell]\) embedded in an infinite chain. A pair of quasiparticles with velocities  
\(\pm v(k)\) is created at some position \(x\) at time \(t=0\); at time \(t\), the two members are at \(x+v(k)t\) 
and \(x-v(k)t\). The pair contributes to the entanglement between \(A\) and \(\bar A\) only if one member is inside \(A\) and the other is outside. The measure of initial positions \(x\) satisfying this condition is
\[
2\min(2|v(k)|t,\ell).
\]
This gives the characteristic linear growth followed by saturation, as illustrated in Fig.~\ref{fig1:quasi}. For \(2|v(k)|t<\ell\) only the pairs produced within a distance \(|v(k)|t\) of either edge of \(A\) are shared (the shaded light cones in Fig.~\ref{fig1:quasi} (left), of total length \(4|v(k)|t\)), and their number grows linearly in time. For \(2|v(k)|t>\ell\) one member of every shared pair is in \(A\) and the other one is outside, and the measure saturates to \(2\ell\) (see Fig.~\ref{fig1:quasi} (right)). In the formulas below the integral runs over the full Brillouin zone, so that each pair is counted twice (once at \(k\) and once at \(-k\)); this compensates the factor \(2\), and the kinematic factor becomes \(\min(2|v(k)|t,\ell)\).

Two consequences of this counting are worth noting. First, at short times, \(2v_{\max}t<\ell\) with \(v_{\max}=\max_k|v(k)|\), every species contributes the term proportional to \(t\), and the entropy grows linearly with a rate set by the velocity-weighted entanglement content, \(2\int dk\,|v(k)|\,s_{\rm YY}[\rho(k)]\). Second, saturation is reached only asymptotically: at time \(t\) the quasiparticles with \(|v(k)|<\ell/(2t)\) have not yet saturated, so the approach to the stationary value is controlled by the slow quasiparticles. The counting also assumes that the two members of a pair are created at the same point. This is true up to the initial correlation length, which gives only subleading corrections in the hydrodynamic limit. Finally, the same reasoning applies to other geometries: for two disjoint intervals, the number of pairs shared between them is the function \(\Theta(k,t)\) of Eq.~\eqref{eq:theta-def}, which gives the ``rise and fall'' of the mutual information and of the negativity~\cite{alba2019quantum}.

\subsection{Final formula for non-interacting systems}
\label{sec:qp-free}

Putting the ingredients together, the entanglement entropy of an interval of length \(\ell\) after a homogeneous quench in a non-interacting integrable system is
\begin{equation}
S_\ell(t) = \int dk\, s_{\rm YY}[\rho(k)] \min(2|v(k)|t,\ell).
\label{eq:S-free}
\end{equation}
Equivalently, one may write
\begin{equation}
	\boxed{
S_\ell(t) =
2t\int_{2|v(k)|t<\ell} dk\, |v(k)|\, s_{\rm YY}[\rho(k)]
+
\ell\int_{2|v(k)|t>\ell} dk\, s_{\rm YY}[\rho(k)]}.
\label{eq:S-free-two}
\end{equation}
Here \(v(k)=\epsilon'(k)\) is the group velocity of the free quasiparticles, which is obtained from the single-particle 
dispersion $\epsilon(k)$ of the model, \(\rho(k)\) is the root density of the GGE describing local steady-state properties. Finally, 
\(s_{\rm YY}[\rho(k)]\) is the Yang--Yang entropy density, Eq.~\eqref{eq:sYY-free}. 
For free fermions, Eq.~\eqref{eq:S-free} has been proven exactly by solving the 
dynamics and taking the hydrodynamic limit \(t,\ell\to\infty\) with \(\ell/t\) fixed~\cite{fagotti2008evolution} (see also 
Section~\ref{sec:ped}). 

\subsection{Interacting integrable systems}
\label{sec:qp-interacting}

For interacting integrable systems, in principle 
the same logic applies, but the quasiparticles are labeled by a species index \(n\) and a rapidity \(\lambda\). The formula~\eqref{eq:S-free-two} 
generalizes to
\begin{equation}
S_\ell(t) = \sum_n \int d\lambda\, s_{\rm YY}[\rho_n(\lambda)]
\min(2|v_n(\lambda)|t,\ell). 
\label{eq:S-int}
\end{equation}
Although Eq.~\eqref{eq:S-int} is formally identical to~\eqref{eq:S-free}, there are substantial differences. First, the sum in~\eqref{eq:S-int} runs over the different families of quasiparticles, and $\rho_n(\lambda)$ are the root densities of the GGE, which for generic quenches from low-entangled initial states can be obtained via the string-charge duality~\cite{ilievski2016string}. The Yang--Yang entropy density is given by Eq.~\eqref{eq:sYY-int}. In contrast with free models, it depends on both $\rho_n(\lambda)$ and $\rho_{t,n}(\lambda)$, which have to be treated as independent, although they must satisfy nontrivial constraints in order to describe a legitimate thermodynamic macrostate~\cite{takahashi1999}. Second, $v_n(\lambda)$ in~\eqref{eq:S-int} is the \emph{dressed} velocity of the quasiparticles. Unlike in free models, it depends on the macrostate, which is not surprising since the quasiparticles scatter with each other. The dressed velocities are obtained by solving the integral equation~\cite{bonnes2014light,castroalvaredo2016emergent,bertini2016transport,doyon2020lecture}
\[
v_n(\lambda)\rho_{t,n}(\lambda) =
\frac{1}{2\pi}\partial_\lambda \epsilon_n(\lambda)
-
\sum_m \int d\mu\, T_{n,m}(\lambda-\mu) v_m(\mu)\rho_m(\mu),
\]
where \(T_{n,m}\) is the scattering kernel and \(\epsilon_n(\lambda)\) is the energy of the bound state.
Equation~\eqref{eq:S-int} is a conjecture, which has been verified numerically for several quenches in the XXZ Heisenberg chain~\cite{alba2017entanglement,alba2018entanglement} and in nested spin chains~\cite{modak2019correlation}, and analytically for some solvable quenches in the Rule~54 automaton~\cite{klobas2021entanglement}. The conjecture, however, relies on the pair structure of the initial state, and it does not hold for initial states that are not integrable~\cite{sabadini2026going}.

\subsection{Validity and extensions}
\label{sec:qp-validity}

The quasiparticle formulas~\eqref{eq:S-free}--\eqref{eq:S-int} hold in the hydrodynamic (space-time scaling) limit
\[
t,\ell\to\infty, \qquad \ell/t \text{ fixed},
\]
in which the entanglement entropy is extensive in \(\ell\). They predict a linear growth at short times, \(S_\ell(t)\propto t\), followed by a saturation to a volume law, \(S_\ell(t)\propto \ell\). The saturation value is the thermodynamic entropy of the GGE,
\[
S_\ell(\infty) = \ell \sum_n \int d\lambda\, s_{\rm YY}[\rho_n(\lambda)] .
\]
The corrections are subleading in this limit. They include contributions of order one from the boundaries of \(A\), from the finite correlation length of the initial state, which smears the position at which the members of a pair are created, and from the approach to the asymptotic regime; in free models, they can be studied systematically with the stationary phase approximation (see Section~\ref{sec:ped}). In a finite system of length \(L\), the members of a pair eventually meet again, and the entanglement entropy exhibits revivals at times of the order of \(L/(2v_{\max})\). Their presence or absence has been proposed as a probe of the integrability of the dynamics~\cite{modak2020entanglement}. Finally, as discussed in Section~\ref{sec:qp-interacting}, the picture requires the pair structure of the initial state.

It is also worth stressing what the quasiparticle picture does \emph{not} imply. A linear growth followed by saturation is generic, and it is observed also in chaotic systems, where it is described by the membrane picture of random unitary circuits~\cite{nahum2017quantum} and is found exactly in chaotic dual-unitary circuits~\cite{bertini2019entanglement}. In these systems, however, there are no stable quasiparticles that carry entanglement, and the dynamics differs qualitatively from the integrable case; for instance, entanglement revivals in finite systems are absent~\cite{modak2020entanglement}. The quasiparticle picture has been extended in several directions, which we now briefly review.

\paragraph{R\'enyi entropies.} In free models, the R\'enyi entropies are described by the quasiparticle picture with the Yang--Yang entropy replaced by its R\'enyi counterpart (see Section~\ref{sec:qp-content}). In Section~\ref{sec:ped} we derive this result exactly for the tight-binding chain. In interacting models the R\'enyi entropies are subtler. Their stationary values are not determined by the GGE macrostate itself, but by a different, R\'enyi-index-dependent macrostate~\cite{alba2017quench}, and their growth is not captured by the quasiparticle picture in its simplest form~\cite{alba2019towards,bertini2022growth}.

\paragraph{Mutual information and multipartite quantities.} The counting argument of Section~\ref{sec:qp-kinematics} extends to any geometry. For two disjoint intervals, the mutual information receives contributions from the pairs whose members lie in the two intervals. It is obtained by replacing the kinematic factor with the function \(\Theta(k,t)\) of Eq.~\eqref{eq:theta-def}, and it exhibits a ``rise and fall'' dynamics, as the pairs created between the intervals first enter and then leave them~\cite{alba2019quantum}. The same reasoning applies to multipartite information measures~\cite{alba2019quantum}.

\paragraph{Logarithmic negativity.} For unitary dynamics, the logarithmic negativity between two intervals equals one half of the R\'enyi-\(1/2\) mutual information in the hydrodynamic limit~\cite{alba2019quantum} (cf. Eq.~\eqref{eq:e-mi}), so that its quasiparticle description follows from that of the R\'enyi-\(1/2\) entropies. The negativity after a global quench was first studied in conformal field theory~\cite{coser2014entanglement}, and the relation with the mutual information has been established exactly in quantum circuits using space-time duality~\cite{bertini2022entanglement}. The quasiparticle picture also describes the R\'enyi negativities~\cite{murciano2021quench} and the negativity between disjoint blocks in the XY chain~\cite{parez2022dynamics}, whereas it breaks down after local quenches~\cite{kudler2021the}. As we show in Section~\ref{sec:transport}, the relation between negativity and mutual information does not survive dissipation.

\paragraph{Inhomogeneous quenches.} For inhomogeneous initial states, such as the junction of two different states, the root densities and the velocities depend on position and time, and their evolution is described by generalized hydrodynamics (GHD)~\cite{castroalvaredo2016emergent,bertini2016transport,doyon2020lecture}. Combining GHD with the quasiparticle picture, the entanglement content of a pair depends on where it was created, and the quasiparticles move along curved trajectories~\cite{bertini2018entanglementevolution,alba2019entanglement,alba2021generalized}. In interacting models, the resulting formulas can be evaluated efficiently by simulating the quasiparticle dynamics directly~\cite{mestyan2020molecular}.

\paragraph{Symmetry-resolved entanglement and entanglement asymmetry.} When the dynamics conserves a charge, such as the particle number, the entanglement can be resolved in the charge sectors of the subsystem. Its dynamics after a quench admits a quasiparticle description, first developed for conformal field theories and free fermions~\cite{parez2021quasiparticle,parez2021exact}, and extended to the charge-imbalance-resolved negativity~\cite{parez2022imbalance}. In interacting integrable models, the stationary symmetry-resolved entropies are given by thermodynamic formulas~\cite{piroli2022thermodynamic}, while space-time duality gives access to the nonequilibrium full counting statistics of the charge and to the symmetry-resolved entanglement~\cite{bertini2023nonequilibrium,horvath2024full}. The quasiparticle description has also been extended to free fermions with dissipation~\cite{murciano2023symmetry}. A closely related quantity is the entanglement asymmetry, which measures how much a symmetry is broken in a subsystem. Its dynamics led to the discovery of a quantum version of the Mpemba effect, in which a more asymmetric initial state restores the symmetry faster~\cite{ares2023entanglement}. The microscopic origin of the effect in integrable systems has been explained within the quasiparticle picture~\cite{rylands2024microscopic}, and the conditions under which a broken symmetry is dynamically restored, or fails to be, have been investigated in free and interacting spin chains~\cite{ares2023lack,rylands2024dynamical}. Dissipative versions of these phenomena have been studied in Ref.~\cite{caceffo2024entangled}.

\paragraph{Open quantum systems.} Finally, the quasiparticle picture can be generalized to open quantum systems with quadratic Liouvillians~\cite{alba2021spreading,carollo2022dissipative,alba2022hydrodynamics}, which is the subject of the rest of this review.

In summary, the quasiparticle formula is built from three physical ingredients: (i) the thermodynamic root densities of the GGE, (ii) the entanglement content of a pair, fixed by the Yang--Yang entropy, and (iii) the kinematic counting of shared pairs, controlled by the quasiparticle velocities and by the geometry of the subsystems. This structure persists in the dissipative generalizations discussed in the following sections, with the important modification that the entanglement content of a pair becomes time-dependent due to the coupling to the environment.

\section{Lindblad equations for quadratic systems}
\label{sec:lindblad-equation}

In this section we review the dynamics of open quantum systems described by Markovian master equations, specifically the 
Lindblad master equation~\cite{petruccione2002the} (see also~\cite{torrontegui2026open}). We focus on quadratic (free) systems, both fermionic and bosonic, with dissipation that is linear in the field operators. This framework preserves the Gaussianity of the initial state, allowing for an efficient description in terms of two-point correlation functions.

\subsection{General formalism}
\label{sec:lin-gen}

The time evolution of the system's density matrix $\rho(t)$ is governed by the Lindblad master equation
\begin{equation}
\label{eq:lin-main}
\frac{d\rho(t)}{dt} = \mathcal{L}\rho(t)
= -i[H,\rho(t)] + \sum_\alpha \left(
L_\alpha \rho(t) L_\alpha^\dagger - \frac{1}{2}\{L_\alpha^\dagger L_\alpha, \rho(t)\}
\right),
\end{equation}
where $H$ is the Hamiltonian of the system and the operators $L_\alpha$ encode the different dissipation channels. The right-hand side defines the Lindblad superoperator $\mathcal{L}$, which generates the completely positive, trace-preserving dynamics.

It is often convenient to work in the Heisenberg picture. For an observable $\mathcal{O}$, its expectation value evolves as
\begin{equation}
\label{eq:lin-obs}
\boxed{
\frac{d\langle \mathcal{O}(t)\rangle}{dt}
= \langle \mathcal{L}^\dagger \mathcal{O} \rangle
= \left\langle i[H,\mathcal{O}(t)] + \sum_\alpha \left(
L_\alpha^\dagger \mathcal{O}(t) L_\alpha - \frac{1}{2}\{L_\alpha^\dagger L_\alpha, \mathcal{O}(t)\}
\right) \right\rangle},
\end{equation}
where $\langle \mathcal{O}\rangle := \mathrm{Tr}(\rho \mathcal{O})$, and $\mathcal{L}^\dagger$ is the adjoint Lindblad superoperator.

In this review, we restrict to quadratic Hamiltonians $H$ (either bosonic or fermionic) and dissipators $L_\alpha$ that are linear in the fundamental operators $r_n$, where for fermions $r_n$ are the Majorana operators (cf.~\eqref{eq:r-ferm}) and for bosons $r_n$ are the quadrature operators (cf.~\eqref{eq:r-vect}). Under these assumptions, Eq.~\eqref{eq:lin-obs} can be recast in the compact form
\begin{equation}
\label{eq:lin-obs-1}
\mathcal{L}^\dagger \mathcal{O}
= i[H,\mathcal{O}] + \sum_{j,j'} K_{jj'} \left(
r_j \mathcal{O} r_{j'} - \frac{1}{2}\{r_j r_{j'}, \mathcal{O}\}
\right),
\end{equation}
where the indices $j,j'$ run over the $2L$ degrees of freedom. The matrix $K$ is the so-called Kossakowski matrix, which encodes all dissipative processes. It is positive semidefinite and can be decomposed into its real symmetric and imaginary antisymmetric parts~\cite{lindblad1976on}:
\begin{equation}
\label{eq:K-dec}
K = A + iB,
\end{equation}
with $A = A^T$ and $B = -B^T$ real matrices. The symmetric part $A$ is related to decoherence and diffusion, while the antisymmetric part $B$ gives rise to coherent effects and damping.

For quadratic systems, the Hamiltonian can be written as
\begin{equation}
\label{eq:ham-1}
H = \sum_{j,j'=1}^{2L} h_{jj'} r_j r_{j'},
\end{equation}
where $h$ is a $2L\times 2L$ matrix. For bosonic systems, $h$ is symmetric ($h = h^T$), while for fermionic systems $h$ is antisymmetric ($h = -h^T$), reflecting the different commutation relations.

\subsection{Dynamics of correlation functions}
\label{sec:lin-corr}

We now derive the equation of motion for the covariance matrix. We first consider bosons, for which
\begin{equation}
	\Gamma_{jj'} = \langle \{r_j, r_{j'}\}\rangle .
\end{equation}
Using Eq.~\eqref{eq:lin-obs-1}, one can show that the adjoint Lindblad superoperator satisfies~\cite{carollo2022dissipative}
\begin{equation}
\label{eq:id-1}
\mathcal{L}^\dagger(X) = i[H,X] + \sum_{j,j'=1}^{2L} \frac{K_{jj'}}{2}\left(
[r_j, X] r_{j'} + r_j [X, r_{j'}]
\right),
\end{equation}
and, for a product $XY$,
\begin{equation}
\label{eq:id-2}
\mathcal{L}^\dagger(XY) = X\mathcal{L}^\dagger(Y) + \mathcal{L}^\dagger(X)Y
+ \sum_{j,j'} K_{jj'} [r_j, X][Y, r_{j'}].
\end{equation}
These identities hold for arbitrary operators $X$ and $Y$. For bosons, the commutators $[r_j,r_k]=i\Omega_{jk}$ are c-numbers, and Eq.~\eqref{eq:id-1} gives a linear evolution for the quadrature operators,
\begin{equation}
\mathcal{L}^\dagger(r_i) = \sum_{j=1}^{2L} \Lambda_{ij}\, r_j,\qquad \Lambda=\Omega(2h+B),
\end{equation}
where $\Omega$ is the symplectic matrix defined in \eqref{eq:comm}, $B$ is the antisymmetric part of the Kossakowski matrix, and $h$ is the Hamiltonian matrix in \eqref{eq:ham-1}. For $X=r_i$ and $Y=r_k$, the last term in Eq.~\eqref{eq:id-2} is also a c-number,
\begin{equation}
\sum_{j,j'} K_{jj'} [r_j, r_i][r_k, r_{j'}] = [\Omega K \Omega^T]_{ik}.
\end{equation}
Applying Eq.~\eqref{eq:id-2} to $r_ir_k$, we thus obtain a closed linear equation for the matrix of two-point functions $M_{ik}=\langle r_i r_k\rangle$,
\begin{equation}
\label{eq:rr}
\frac{dM}{dt}
= \Lambda M + M\Lambda^T + \Omega K \Omega^T .
\end{equation}
Since $\Gamma=M+M^T$, this gives
\begin{equation}
\label{eq:gamma-eom}
\frac{d\Gamma}{dt}=\Lambda\Gamma+\Gamma\Lambda^T+D,\qquad D=2\Omega A\Omega^T,
\end{equation}
where $A = (K+K^T)/2$ is the symmetric part of the Kossakowski matrix and $B = (K-K^T)/(2i)$ its antisymmetric part. The solution of Eq.~\eqref{eq:gamma-eom} reads
\begin{equation}
	\boxed{
\label{eq:gamma-evol-pre}
\Gamma(t) = U(t) \Gamma(0) U^T(t)
+ \int_0^t du\, U(u) DU^T(u)},\qquad U(t) = e^{t\Lambda}.
\end{equation}

For fermions, the $r_j$ are Majorana operators, with $\{r_j,r_k\}=2\delta_{jk}$, and the covariance matrix is $\Gamma_{jj'}=\langle[r_j,r_{j'}]\rangle/2$. In this case the commutators $[r_j,r_k]$ are not c-numbers, and the derivation above does not apply as it stands. Moreover, the Majorana operators are odd under fermion parity, and their expectation values vanish in the parity-even states that we consider. One therefore applies the adjoint Lindbladian directly to the quadratic operators $r_ir_k$, using the anticommutation relations. The Hamiltonian part gives $i[H,r_i]=-4i\sum_j h_{ij}r_j$, while the dissipative part produces a damping controlled by $A$ and a source term controlled by $B$. The result is again Eq.~\eqref{eq:gamma-eom}, and hence Eq.~\eqref{eq:gamma-evol-pre}, with the drift and source matrices
\begin{equation}
\Lambda=-4ih-2A,\qquad D=4iB,
\end{equation}
as summarized in Table~\ref{tab:lambda-D}.

\begin{table}[t]
\centering
\renewcommand{\arraystretch}{1.4}
\begin{tabular}{lccc}
\hline
Particle type & $\Gamma$ & $\Lambda$ & $D$ \\
\hline
Bosons
& $\Gamma=\langle\{r_i,r_j\}\rangle$ & $\Omega(2h+B)$
  & $2\Omega A\Omega^T$ \\
Fermions
&  $\Gamma=\langle[r_i,r_j]\rangle/2$ & $-4\mathrm{i}h-2A$
  & $4\mathrm{i}B$ \\
\hline
\end{tabular}
\caption{Drift $\Lambda$ and source $D$  matrices entering the covariance
evolution equation~\eqref{eq:gamma-evol-pre}. 
Here $K=A+\mathrm{i}B$, with $A=\operatorname{Re}K$
and $B=\operatorname{Im}K$, using the convention
$K_{ab}=\sum_\alpha l_{\alpha a}^{*}l_{\alpha b}$
for the jump operators
$L_\alpha=\sum_a l_{\alpha a}r_a$.}
\label{tab:lambda-D}
\end{table}

\subsection{Translation-invariant dissipation}
\label{sec:lin-trans}

Equation~\eqref{eq:gamma-evol-pre} simplifies considerably when the Hamiltonian, the dissipation, and the initial state are all invariant under translations by one site, which we assume in this section. Then the $2\times2$ blocks $\Gamma_{j,j'}$ of the covariance matrix, associated with the sites $j$ and $j'$, depend only on the difference $j-j'$, and the same holds for the blocks of $\Lambda$ and $D$. Such block-circulant matrices are diagonalized by a Fourier transform. We define the symbol $\hat X_k$ of a translation-invariant matrix $X$ as
\begin{equation}
\label{eq:symbol-def}
\hat X_k=\sum_{r}e^{ikr}X_{j+r,j},\qquad
X_{j,j'} = \int_{-\pi}^{\pi} \frac{dk}{2\pi}\, e^{-ik(j-j')}\, \hat X_k ,
\end{equation}
and we use the same convention for $\Gamma$, $\Lambda$ and $D$. In particular,
\begin{equation}
\label{eq:gamma-k-inv}
\Gamma_{j,j'}(t) = \int_{-\pi}^{\pi} \frac{dk}{2\pi}\, e^{-ik(j-j')}\, \hat \Gamma_k(t).
\end{equation}
The product of two translation-invariant matrices has symbol $\hat X_k\hat Y_k$, whereas transposition maps the symbol at $k$ into the transposed symbol at $-k$, i.e., $X^T$ has symbol $\hat X_{-k}^T$. Hence $\Lambda\Gamma+\Gamma\Lambda^T$ has symbol $\hat\Lambda_k\hat\Gamma_k+\hat\Gamma_k\hat\Lambda_{-k}^T$, and Eq.~\eqref{eq:gamma-evol-pre} decouples into independent $2\times2$ problems for each $k$,
\begin{equation}
\label{eq:gamma-symb}
\hat \Gamma_k(t) = \hat U_k(t)\, \hat \Gamma_k(0)\, \hat U_{-k}^T(t)
+ \int_0^t du\, \hat U_k(u)\, \hat D_k\, \hat U_{-k}^T(u),
\qquad \hat U_k(t) = e^{t \hat \Lambda_k}.
\end{equation}
Here $\hat\Lambda_k$ and $\hat D_k$ are the symbols of the drift and source matrices, given in Table~\ref{tab:lambda-D} for bosons and fermions. Note that $\Lambda=\Omega(2h+B)$ only for bosons, whereas for fermions $\Lambda=-4ih-2A$.

When all the eigenvalues of $\hat\Lambda_k$ have negative real part, the first term in Eq.~\eqref{eq:gamma-symb} decays, and the memory of the initial state is lost. The steady state $\hat\Gamma_k^\infty=\lim_{t\to\infty}\hat\Gamma_k(t)$ is the solution of the Lyapunov equation
\begin{equation}
\label{eq:lyapunov}
\hat\Lambda_k\hat\Gamma_k^\infty+\hat\Gamma_k^\infty\hat\Lambda_{-k}^T+\hat D_k=0 .
\end{equation}

\paragraph{Gain and loss.} An important special case is that of gain and loss processes acting independently on each site, with rates $\gamma_+$ and $\gamma_-$. For fermions, with jump operators $\sqrt{\gamma_+}c_j^\dagger$ and $\sqrt{\gamma_-}c_j$, one finds $A=\frac{\gamma_++\gamma_-}{4}\mathds{1}$, so that the dissipative part of the drift is proportional to the identity. The same holds for bosons, with jump operators $\sqrt{\gamma_+}b_j^\dagger$ and $\sqrt{\gamma_-}b_j$. In both cases
\begin{equation}
\hat\Lambda_k=\hat\Lambda_k^{(0)}-\frac{\kappa}{2}\mathds{1},\qquad
\kappa=\begin{cases}\gamma_++\gamma_- & \text{fermions},\\ \gamma_--\gamma_+ & \text{bosons},\end{cases}
\end{equation}
where $\hat\Lambda^{(0)}_k$ generates the unitary dynamics (for bosons we assume $\gamma_->\gamma_+$, so that a steady state exists). Since the identity commutes with everything, $\hat U_k(t)=e^{-\kappa t/2}\hat U_k^{(0)}(t)$, and Eq.~\eqref{eq:gamma-symb} becomes
\begin{equation}
\label{eq:gamma-gl}
\hat \Gamma_k(t) = e^{-\kappa t}\,\hat\Gamma_k^{(0)}(t)
+ \int_0^t du\, e^{-\kappa u}\,\hat U_k^{(0)}(u)\, \hat D_k\, \hat U_{-k}^{(0)T}(u),
\end{equation}
where $\hat\Gamma_k^{(0)}(t)$ is the covariance matrix evolved with the unitary dynamics alone. If $\hat D_k$ is left invariant by the unitary dynamics, as happens for fermionic chains that conserve the particle number, the integral is elementary, and
\begin{equation}
\hat \Gamma_k(t) = e^{-\kappa t}\,\hat\Gamma_k^{(0)}(t)+\left(1-e^{-\kappa t}\right)\hat\Gamma_k^\infty,\qquad \hat\Gamma_k^\infty=\hat D_k/\kappa .
\end{equation}
For fermions this is the uncorrelated state with filling $n_\infty=\gamma_+/(\gamma_++\gamma_-)$, cf. Eq.~\eqref{eq:corrl-diss} and Section~\ref{sec:two-qubit}. Otherwise, as for the Kitaev chain or the harmonic chain, the integrand oscillates in time. In the weakly-dissipative limit $\gamma_\pm\to0$, $t\to\infty$ with $\gamma_\pm t$ fixed, which is the regime of interest in this review, the oscillating terms average out, and only the time average $\overline{D}_k$ of $\hat U_k^{(0)}(u)\hat D_k\hat U_{-k}^{(0)T}(u)$ survives. This gives $\hat\Gamma_k(t)\simeq e^{-\kappa t}\hat\Gamma_k^{(0)}(t)+(1-e^{-\kappa t})\overline{D}_k/\kappa$, which is the structure of the correlators used in Section~\ref{sec:models}.

\paragraph{Larger unit cells.} If the initial state is invariant only under translations by $n$ sites, as for the N\'eel and dimer states of Section~\ref{sec:tight-b} ($n=2$), the same construction applies with $j$ labeling the unit cells. The symbols are then $2n\times2n$ matrices, and $k$ runs over the reduced Brillouin zone. Equivalently, one can work with the modes at quasimomenta $k$ and $k+\pi$, which are coupled by the initial state, as done in Section~\ref{sec:tight-b}.

\paragraph{Relation to third quantization.} For quadratic Liouvillians, not only the dynamics of the two-point functions but the full spectrum of $\mathcal{L}$ can be obtained exactly, with the method of third quantization~\cite{prosen2008third,prosen2010spectral}. The Liouvillian acts on the space of operators, which for $L$ fermionic modes is itself a Fock space of dimension $4^L$. On this space one introduces $4L$ adjoint fermionic creation and annihilation maps, which act on operators by left and right multiplication with the Majorana operators. A quadratic Liouvillian is a quadratic form in these maps, and a linear transformation to normal master modes brings it to diagonal form. The eigenvalues of $\mathcal{L}$ are then sums of the so-called rapidities, which are fixed by the eigenvalues of the same drift matrix $\Lambda$ that governs the evolution of the covariance matrix in Eq.~\eqref{eq:gamma-eom}. In particular, the relaxation rates and the Liouvillian gap are set by the real parts of the eigenvalues of $\Lambda$ (of $\hat\Lambda_k$ in the translation-invariant case), and the covariance matrix of the steady state solves the Lyapunov equation~\eqref{eq:lyapunov}. The method was extended to bosonic systems in Ref.~\cite{prosen2010quantization}, and a unified treatment of quadratic Lindblad equations for fermions and bosons is given in Ref.~\cite{barthel2022solving}. In this review we work directly with the equations of motion for the covariance matrix, which contain all the information needed to compute the entanglement of Gaussian states.

In the following sections we apply this framework to specific models, and discuss the resulting dynamics of entanglement in the hydrodynamic limit.

\section{Models, quenches, and dissipations}
\label{sec:models}

In this section we introduce the microscopic models—both fermionic and bosonic—and the out‑of‑equilibrium protocols that we employ throughout the review. We discuss the general properties of each model, the initial states, and the quench protocols, and we summarize the resulting correlation functions that will be used later to compute entanglement measures. For each model, we also specify the dissipative terms (mostly gain and loss) that we add to the dynamics.

\subsection{Ising (Kitaev) chain}
\label{sec:ising}

We consider the quadratic fermionic chain defined by the Hamiltonian
\begin{equation}
\label{eq:ham-is}
H = -J \sum_{j=1}^L \left(
c_j^\dagger c_{j+1} + c_{j+1}^\dagger c_j - \delta\, c_j c_{j+1} - \delta\, c_{j+1}^\dagger c_j^\dagger - 2h\, c_j^\dagger c_j
\right) - J h L,
\end{equation}
where $c_j$ are standard fermionic operators on site $j$, with periodic boundary conditions $c_{j+L}=c_j$. In the following we set $J=1$. The parameter $\delta$ is the anisotropy; unless stated otherwise, explicit formulas are given for $\delta=1$ (the benchmark in Fig.~\ref{fig0:panel}(b) uses $\delta=0.73$). The parameter $h$ is the transverse magnetic field. The Hamiltonian~\eqref{eq:ham-is} is obtained from the transverse-field Ising chain by a Jordan–Wigner transformation~\cite{lieb1961two,pfeuty1970one,sachdev2011quantum}. It does not conserve the total fermion number $\hat N = \sum_j c_j^\dagger c_j$ when $\delta \neq 0$, but the fermion parity $e^{i\pi \hat N}$ is conserved.

It is convenient to rewrite the Hamiltonian in terms of Majorana operators. We define two species of Majorana fermions
\begin{equation}
w_{1,j} = c_j^\dagger + c_j, \qquad w_{2,j} = i(c_j - c_j^\dagger),
\end{equation}
which satisfy $\{w_{s,j}, w_{s',j'}\} = 2\delta_{s,s'}\delta_{j,j'}$. In this basis, the Hamiltonian takes the block form
\begin{equation}
H = \sum_{j,m=1}^L (w_{1,j},\, w_{2,j}) \, h_{j,m} \begin{pmatrix} w_{1,m} \\ w_{2,m} \end{pmatrix},
\end{equation}
where the Hamiltonian matrix $h_{j,m}$ is antisymmetric and reads
\begin{equation}
\label{eq:hjm-is}
h_{j,m} = \frac{i}{2}
\begin{pmatrix}
0 & \delta_{j,m+1} - h\,\delta_{j,m} \\
-\delta_{j,m-1} + h\,\delta_{j,m} & 0
\end{pmatrix}.
\end{equation}
Exploiting translation invariance, we go to Fourier space. The symbol of the Hamiltonian is
\begin{equation}
\label{eq:ham-symb}
\hat h_k = \frac{i}{2}
\begin{pmatrix}
0 & e^{ik} - h \\
-e^{-ik} + h & 0
\end{pmatrix},
\end{equation}
with $k\in[-\pi,\pi]$. The Hamiltonian is diagonalized by a Bogoliubov transformation,
\begin{equation}
H = \sum_k \varepsilon_h(k) \alpha_k^\dagger \alpha_k,
\end{equation}
where $\alpha_k$ are fermionic Bogoliubov modes and the single-particle dispersion is
\begin{equation}
\label{eq:vareps}
\varepsilon_h(k) = 2J\sqrt{1+h^2 - 2h\cos k}.
\end{equation}
For generic anisotropy one has $\varepsilon_h(k)=2J\sqrt{(h-\cos k)^2+\delta^2\sin^2k}$.
The Bogoliubov transformation relates the original fermions $c_k$ (Fourier transform of $c_j$) to the modes $\alpha_k$ via
\begin{equation}
\label{eq:rotation}
\begin{pmatrix}
\alpha_k \\ \alpha_{-k}^\dagger
\end{pmatrix}
=
\begin{pmatrix}
\cos(\theta_k/2) & i\sin(\theta_k/2) \\
i\sin(\theta_k/2) & \cos(\theta_k/2)
\end{pmatrix}
\begin{pmatrix}
c_k \\ c_{-k}^\dagger
\end{pmatrix},
\end{equation}
where the Bogoliubov angle $\theta_k$ satisfies
\begin{equation}
\label{eq:theta}
e^{i\theta_k} = \frac{h - e^{ik}}{\varepsilon_h(k)/(2J)}.
\end{equation}
The ground state $|0,h\rangle$ of the Kitaev chain is defined by $\alpha_k |0,h\rangle = 0$ for all $k$.

\subsection{Magnetic field quench}
\label{sec:quench}

The magnetic field quench protocol is as follows. At time $t=0$, the chain is prepared in the ground state $|0,h_0\rangle$ of the Hamiltonian~\eqref{eq:ham-is} with magnetic field $h_0$. At $t=0^+$, the field is suddenly changed to its final value $h$ (so the post‑quench Hamiltonian is $H(h)$). Since the initial state is not an eigenstate of the final Hamiltonian, the system undergoes nontrivial unitary dynamics. This protocol is a paradigm of quench dynamics in integrable systems. It goes back to the early work of Barouch, McCoy, and collaborators~\cite{barouch1970statistical,mccoy1971statistical}, and has been studied extensively since then; see, e.g., Refs.~\cite{igloi2000long,sengupta2004quench,fagotti2008evolution,rossini2009effective,calabrese2011quantum,calabrese2012quantumI,calabrese2012quantumII} and the review~\cite{essler2016quench}.

The quench is fully characterized by the Bogoliubov angle difference $\Delta_k = \theta_k - \theta_k^0$, where $\theta_k$ is defined in~\eqref{eq:theta} with field $h$, and $\theta_k^0$ is the same expression with $h_0$ instead of $h$. Explicitly,
\begin{align}
\label{eq:cD}
\cos \Delta_k &= 4J^2 \frac{1 + h_0 h - (h+h_0)\cos k}{\varepsilon_{h_0}(k)\varepsilon_h(k)},\\
\label{eq:sD}
\sin \Delta_k &= 4J^2\frac{(h - h_0)\sin k}{\varepsilon_{h_0}(k)\varepsilon_h(k)},
\end{align}
where $\varepsilon_h(k)$ is the dispersion~\eqref{eq:vareps}. The angle $\Delta_k$ enters the transformation between the initial and final Bogoliubov modes.

The dynamics of the Majorana correlation matrix $\Gamma_{j,j'}(t) = \langle [w_{s,j}, w_{s',j'}]\rangle/2$ is essential for computing entanglement. For a translation-invariant system, we work with its Fourier symbol $\hat \Gamma_k(t)$, defined by
\begin{equation}
\Gamma_{j,j'}(t) = \int_{-\pi}^{\pi} \frac{dk}{2\pi} e^{-ik(j-j')} \hat \Gamma_k(t).
\end{equation}
For the magnetic field quench without dissipation, the symbol evolves as
\begin{equation}
\label{eq:gamma-ev}
\hat \Gamma_k(t) = \hat U_k \hat \Gamma_k(0) \hat U_{-k}^T,
\end{equation}
where $\hat U_k = e^{-4i\hat h_k t}$ is the unitary evolution operator in Fourier space, and $\hat h_k$ is given in~\eqref{eq:ham-symb}. The initial symbol $\hat \Gamma_k(0)$ is obtained from the ground state at $h_0$:
\begin{equation}
\label{eq:g0-sy}
\hat \Gamma_k(0) = i
\begin{pmatrix}
0 & -e^{i\theta_k - i\Delta_k} \\
e^{-i\theta_k + i\Delta_k} & 0
\end{pmatrix}.
\end{equation}
Carrying out the matrix multiplication, one obtains the compact result
\begin{equation}
\label{eq:symb-no-diss}
\hat \Gamma_k(t) = \cos(\Delta_k)\sigma_y^{(k)} - \sin(\Delta_k)\sigma_x^{(k)} e^{2i\varepsilon_h(k)t\sigma_y^{(k)}},
\end{equation}
where $\sigma_\alpha^{(k)}$ are the rotated Pauli matrices
\begin{equation}
\sigma_\alpha^{(k)} = e^{i\theta_k \sigma_z/2} \sigma_\alpha e^{-i\theta_k \sigma_z/2}, \qquad \alpha=x,y,z.
\end{equation}
The inverse Fourier transform of~\eqref{eq:symb-no-diss} gives the real-space Majorana correlators (see, e.g., Refs.~\cite{fagotti2008evolution,calabrese2012quantumI}):
\begin{equation}
\Gamma_{j,j'} = -i
\begin{pmatrix}
f_{j-j'}(t) & -g_{-(j-j')}(t) \\
g_{j-j'}(t) & -f_{j-j'}(t)
\end{pmatrix},
\end{equation}
with
\begin{align}
f_l(t) &= i\int_{-\pi}^{\pi} \frac{dk}{2\pi} e^{-ikl} \sin(\Delta_k)\sin(2\varepsilon_h(k)t),\\
g_l(t) &= -\int_{-\pi}^{\pi} \frac{dk}{2\pi} e^{-ikl} e^{-i\theta_k} \left[\cos(\Delta_k) + i\sin(\Delta_k)\cos(2\varepsilon_h(k)t)\right].
\end{align}
In the absence of dissipation, the time-dependent expectation values of local observables equilibrate to a Generalized Gibbs Ensemble (GGE)~\cite{calabrese2011quantum,calabrese2012quantumII,fagotti2013reduced,essler2016quench}. The GGE is characterized by the occupation numbers
\begin{equation}
\rho_k = \langle 0,h_0 | \alpha_k^\dagger \alpha_k | 0,h_0 \rangle = \frac{1-\cos(\Delta_k)}{2},
\end{equation}
which are time-independent under unitary dynamics. As we will see, this is no longer true in the presence of dissipation.

\subsection{Solution of the Lindblad dynamics for correlation functions}
\label{sec:lin-kit}

We now include dissipation that is linear in the Majorana operators and one‑site translation invariant. As discussed in Section~\ref{sec:lindblad-equation}, the Kossakowski matrix $K$ (in the Majorana basis) has Fourier symbol $\hat K_k$, which can be written as
\begin{equation}
\label{eq:K-symb}
\hat K_k = \gamma
\begin{pmatrix}
a(k) & c(k) \\
c^*(k) & b(k)
\end{pmatrix},
\end{equation}
with $\gamma$ the dissipation strength, $a(k),b(k)$ real, and $c(k)$ complex. The real and imaginary parts of $K$ are given by
\begin{align}
\hat K_k^{\mathrm{Re}} &= \gamma
\begin{pmatrix}
a_{\mathrm{e}} & c_{\mathrm{e}}^{\mathrm{Re}} + i c_{\mathrm{o}}^{\mathrm{Im}} \\
c_{\mathrm{e}}^{\mathrm{Re}} - i c_{\mathrm{o}}^{\mathrm{Im}} & b_{\mathrm{e}}
\end{pmatrix},\\
\hat K_k^{\mathrm{Im}} &= \gamma
\begin{pmatrix}
-i a_{\mathrm{o}} & -i c_{\mathrm{o}}^{\mathrm{Re}} + c_{\mathrm{e}}^{\mathrm{Im}} \\
-i c_{\mathrm{o}}^{\mathrm{Re}} - c_{\mathrm{e}}^{\mathrm{Im}} & -i b_{\mathrm{o}}
\end{pmatrix},
\end{align}
where we decomposed each function into even ($\mathrm{e}$) and odd ($\mathrm{o}$) parts, e.g. $a_{\mathrm{e}}(k) = [a(k)+a(-k)]/2$, etc.

A paradigmatic case is gain/loss dissipation, with Lindblad operators $L_m^+ = 2\sqrt{\gamma g^+} c_m^\dagger$ and $L_m^- = 2\sqrt{\gamma g^-} c_m$. In this case the Kossakowski symbol becomes $k$-independent:
\begin{equation}
\label{eq:K-gl}
\hat K_k = \gamma
\begin{pmatrix}
g^+ + g^- & -i(g^- - g^+) \\
+i(g^- - g^+) & g^+ + g^-
\end{pmatrix}.
\end{equation}
Thus $\hat K_k^{\mathrm{Re}} = \gamma(g^+ + g^-)\mathds{1}_2$, and the evolution operator acquires an overall damping factor $e^{-2\gamma(g^+ + g^-)t}$.

The Fourier symbol of the Majorana correlator in the presence of arbitrary translation‑invariant linear dissipation evolves as
\begin{equation}
\label{eq:gamma-symb-gen}
\hat \Gamma_k(t) = \widetilde U_k(t) \hat \Gamma_k(0) \widetilde U_{-k}^T(t)
+ 4i \int_0^t du\, \widetilde U_k(t-u) \hat K_k^{\mathrm{Im}} \widetilde U_{-k}^T(t-u),
\end{equation}
where $\widetilde U_k(t) = e^{t \hat \Lambda_k}$ and $\hat \Lambda_k = -4i\hat h_k - 2\hat K_k^{\mathrm{Re}}$. This equation is the momentum‑space version of the general solution~\eqref{eq:gamma-evol-pre}. In the weakly‑dissipative hydrodynamic limit $\gamma\to 0$, $t\to\infty$ with $\gamma t$ fixed, the symbol simplifies to a form that we will use in Section~\ref{sec:qp-neg-computation} to derive the entanglement dynamics.

\subsection{Tight-binding chain}
\label{sec:tight-b}

By setting $\delta=0$ in the Kitaev Hamiltonian~\eqref{eq:ham-is}, we obtain the tight‑binding (or free fermion) chain
\begin{equation}
\label{eq:ham-tb}
H = -\frac{1}{2}\sum_{j=1}^L \left(c_j^\dagger c_{j+1} + c_{j+1}^\dagger c_j\right) + h \sum_{j=1}^L c_j^\dagger c_j.
\end{equation}
Upon Fourier transformation $c_k = \frac{1}{\sqrt{L}}\sum_j e^{-ikj} c_j$, the Hamiltonian becomes
\begin{equation}
H = \sum_k \varepsilon_k c_k^\dagger c_k, \qquad \varepsilon_k = -\cos k + h.
\end{equation}
This corresponds to $\delta=0$ in Eq.~\eqref{eq:ham-is}, up to the normalization of the hopping and of the chemical potential; correspondingly, for $\delta=0$ the general Kitaev dispersion reduces to $2J|h-\cos k|$, i.e., to $|\varepsilon_k|$ up to the same factors. The model conserves particle number and can be studied with the fermionic correlation matrix $C_{jl} = \langle c_j^\dagger c_l\rangle$.

We consider two low‑entangled initial states: the N\'eel state and the dimer state, defined as
\begin{align}
|N\rangle &= \prod_{j=1}^{L/2} c_{2j-1}^\dagger |0\rangle,\\
|D\rangle &= \prod_{j=1}^{L/2} \frac{1}{\sqrt{2}}(c_{2j-1}^\dagger + c_{2j}^\dagger) |0\rangle.
\end{align}
Both states are translation invariant by two sites, and they couple the modes $c_k$ and $c_{k-\pi}$. It is convenient to collect the four modes $c_{q}$ with $q\in(k,-k,k-\pi,-k+\pi)$ and to define the $4\times4$ correlation matrix
\begin{equation}
\label{eq:Ck-def}
[\mathcal C_{x,k}(t)]_{ab}=\langle c^\dagger_{q_a}(t)\,c_{q_b}(t)\rangle,\qquad (q_1,q_2,q_3,q_4)=(k,-k,k-\pi,-k+\pi).
\end{equation}
The index $x$ labels the hydrodynamic cell (see Section~\ref{sec:transport}) and is irrelevant here, since the initial states are homogeneous. After the quench with the Hamiltonian~\eqref{eq:ham-tb}, the matrix splits into two $2\times2$ blocks, which couple $c_k$ with $c_{k-\pi}$ and $c_{-k}$ with $c_{-k+\pi}$. For the N\'eel state one finds
\begin{equation}
\label{eq:diss-neel}
\mathcal C^{\rm N}_{x,k}(t)
=
\frac{1}{2}
\begin{pmatrix}
1 & 0 & -e^{-2it\cos k} & 0 \\
0 & 1 & 0 & -e^{-2it\cos k} \\
-e^{2it\cos k} & 0 & 1 & 0 \\
0 & -e^{2it\cos k} & 0 & 1
\end{pmatrix},
\end{equation}
while for the dimer state
\begin{equation}
\label{eq:diss-dimer}
\setlength{\arraycolsep}{2.5pt}
\mathcal C^{\rm D}_{x,k}(t)
=
\frac{1}{2}
\begin{pmatrix}
1+\cos k & 0 & -i\sin k\, e^{-2it\cos k} & 0 \\
0 & 1+\cos k & 0 & i\sin k\, e^{-2it\cos k} \\
i\sin k\, e^{2it\cos k} & 0 & 1-\cos k & 0 \\
0 & -i\sin k\, e^{2it\cos k} & 0 & 1-\cos k
\end{pmatrix}.
\end{equation}
The time dependence enters only through the relative phase $e^{i(\varepsilon_k-\varepsilon_{k-\pi})t}=e^{-2it\cos k}$, which does not depend on $h$; for $h=0$ it equals $e^{2i\varepsilon_k t}$. The correlators for the N\'eel and dimer quenches were derived in Refs.~\cite{parez2021quasiparticle,parez2021exact,parez2022imbalance}. Together with their dissipative counterparts below, they have been used to study the entanglement dynamics of the tight-binding chain with gain and loss in Refs.~\cite{alba2021spreading,carollo2022dissipative,murciano2023symmetry}.

In the presence of gain and loss dissipation with rates $\gamma_+$ and $\gamma_-$, the correlator evolves as
\begin{equation}
\label{eq:corrl-diss}
\widetilde{\mathcal C}_{x,k}(t) = \mathcal C_{x,k}(t) e^{-(\gamma_+ + \gamma_-)t}
+ \left(1 - e^{-(\gamma_+ + \gamma_-)t}\right) n_\infty \mathds{1}_4,
\end{equation}
where $n_\infty = \gamma_+/(\gamma_+ + \gamma_-)$. This result will be used in the pedagogical example of Section~\ref{sec:ped} to derive the entanglement dynamics.

\subsection{Harmonic chain}
\label{sec:harm-c}

We now consider the paradigmatic bosonic model: the harmonic chain. The Hamiltonian reads
\begin{equation}
\label{eq:harmonic_app}
H = \frac{1}{2}\sum_{j=1}^L \left(
\frac{\hat p_j^2}{m} + m w^2 \hat x_j^2 + \mathcal K (\hat x_{j+1} - \hat x_j)^2
\right),
\end{equation}
where we employ periodic boundary conditions, and $\hat x_j, \hat p_j$ are the quadrature operators introduced in Section~\ref{sec:boso-neg}. The parameters $m$, $w$, and $\mathcal K$ are the oscillator mass, frequency, and spring constant. In the basis $\hat r = (\hat x_1,\hat p_1,\hat x_2,\hat p_2,\dots)^T$, the commutation relations are $[\hat r_m,\hat r_n] = i\Omega_{mn}$ with $\Omega$ as in~\eqref{eq:comm}.

The Hamiltonian is diagonalized by a symplectic transformation. Introducing the ladder operators $b_j = (\hat x_j + i\hat p_j)/\sqrt{2}$ and their Fourier transform $b_k = \frac{1}{\sqrt{L}}\sum_j e^{-ikj} b_j$, one obtains
\begin{equation}
\label{eq:harm_diag}
H = \int_{-\pi}^{\pi} \frac{dk}{2\pi} \omega(k) \left(\eta_k^\dagger \eta_k + \frac{1}{2}\right),
\end{equation}
with the dispersion
\begin{equation}
\omega(k) = \sqrt{ w^2 + \frac{4\mathcal K}{m} \sin^2(k/2) }.
\end{equation}
The bosonic eigenmodes $\eta_k$ are related to $b_k$ by a Bogoliubov transformation,
\begin{equation}
\label{eq:bogo_bos}
\begin{pmatrix}
\eta_k \\ \eta_{-k}^\dagger
\end{pmatrix}
=
\frac{1}{2}
\begin{pmatrix}
z(k) + \frac{1}{z(k)} & z(k) - \frac{1}{z(k)} \\
z(k) - \frac{1}{z(k)} & z(k) + \frac{1}{z(k)}
\end{pmatrix}
\begin{pmatrix}
b_k \\ b_{-k}^\dagger
\end{pmatrix},
\end{equation}
where
\begin{equation}
\label{eq:z-bos}
z(k) = \sqrt[4]{ m^2 w^2 + 4 m \mathcal K \sin^2(k/2) }.
\end{equation}
The transformation is symplectic and preserves the canonical commutation relations.

\subsection{Dynamics after the mass quench in the presence of gain and loss dissipation}
\label{sec:mass-quench}

We study the so‑called mass quench. The system is initially prepared in the ground state of~\eqref{eq:harmonic_app} for a mass $m=m_0$. At time $t=0$, the mass is suddenly changed to $m=m_1$. The initial state is the vacuum of the pre‑quench eigenmodes $\eta_k^{(0)}$. The post‑quench eigenmodes $\eta_k$ are related to $\eta_k^{(0)}$ by a symplectic transformation as in~\eqref{eq:bogo_bos} with $z(k)$ replaced by $z_0(k) = z_{m_0}(k)$ and $z(k) = z_{m_1}(k)$. The two families of entangled quasiparticles are $\eta_1^\dagger(k) = \eta_k^\dagger$ and $\eta_2^\dagger(k) = \eta_{-k}^\dagger$, with velocities $v_1(k) = -v_2(k) = \omega'(k)$.

As in the fermionic case, all relevant information is contained in the covariance matrix $\Gamma_{m,n} = \langle \{\hat r_m, \hat r_n\}\rangle$. 
The time evolution of $\Gamma$ in the presence of linear dissipation is given by Eq.~\eqref{eq:gamma-evol-pre}. For translation‑invariant systems, the symbol $\hat g_k$ of the covariance matrix (defined as in~\eqref{eq:comm}--\eqref{eq:gamma-bos}) evolves as
\begin{equation}
\label{eq:corrt_k_bos}
\hat g_k(t) = \hat W_k(t) \hat g_k(0) \hat W_k^\dagger(t)
+ 2 \int_0^t du\, \hat W_k(t-u) \sigma_y \hat A_k \sigma_y \hat W_k^\dagger(t-u),
\end{equation}
where $\hat W_k(t) = e^{i\sigma_y(2\hat h_k + \hat B_k)t}$, with $\hat h_k$ the Fourier symbol of the Hamiltonian matrix, $\hat A_k$ and $\hat B_k$ the symmetric and antisymmetric parts of the Kossakowski symbol.

For the harmonic chain, the Hamiltonian symbol is
\begin{equation}
\label{eq:harm_hk}
\hat h_k =
\begin{pmatrix}
2a(k) & 0 \\
0 & 2b
\end{pmatrix},
\qquad a(k) = \frac{m_1 w^2}{4} + \mathcal K \sin^2(k/2), \quad b = \frac{1}{4m_1}.
\end{equation}
The gain/loss dissipation is defined by the Lindblad operators $L_{+,j} = \sqrt{\gamma_+} b_j^\dagger$ and $L_{-,j} = \sqrt{\gamma_-} b_j$. In this case
\begin{equation}
\hat A_k = \frac{\gamma_+ + \gamma_-}{2}\mathds{1}_2, \qquad \hat B_k = i\frac{\gamma_- - \gamma_+}{2}\sigma_y.
\end{equation}
Solving~\eqref{eq:corrt_k_bos} with the mass‑quench initial condition yields the time‑dependent covariance symbol. In the weakly‑dissipative hydrodynamic limit $\gamma_\pm\to0$, $t\to\infty$ with $\gamma_\pm t$ fixed, the result simplifies considerably. In the basis of the propagating modes $\eta_1,\eta_2$, the correlator reads
\begin{equation}
\label{eq:harm_corrt_diss}
\widetilde{\mathcal C}_{x,k}(t) = \mathcal C_{x,k}(t) \delta_t
+ (1-\delta_t)
\begin{pmatrix}
N_k-\frac{1}{2} & 0 & 0 & 0 \\
0 & N_k+\frac{1}{2} & 0 & 0 \\
0 & 0 & N_k-\frac{1}{2} & 0 \\
0 & 0 & 0 & N_k+\frac{1}{2}
\end{pmatrix},
\qquad N_k=\frac{z^4+1}{4gz^2},
\end{equation}
where $\delta_t = e^{-(\gamma_- - \gamma_+)t}$, $g = (\gamma_- - \gamma_+)/(\gamma_- + \gamma_+)$ (we assume $\gamma_->\gamma_+$, so that a steady state exists; at long times $\langle\eta^\dagger\eta\rangle\to N_k-1/2\ge0$), and $\mathcal C_{x,k}(t)$ is the correlator in the absence of dissipation (obtained from~\eqref{eq:bogo_bos}--\eqref{eq:z-bos} with the post‑quench mass $m_1$). This expression is the starting point for the bosonic negativity computation in Section~\ref{sec:qp-neg-computation}.

We stress that the hydrodynamic limit considered here—$t,\ell\to\infty$, $\gamma\to0$ with $t/\ell$ and $\gamma\ell$ fixed—is the appropriate regime for describing the ballistic propagation of correlations, while the dissipation acts on the slow scale set by $\gamma t$. This separation of scales is the key to the quasiparticle picture developed in the following sections.

\section{A minimal example: two fermionic sites with gain and loss}
\label{sec:two-qubit}

Before developing the hydrodynamic framework, it is instructive to consider the simplest open system in which the entanglement dynamics can be solved exactly: two fermionic sites with hopping, subject to gain and loss. This toy model already displays the competition between entanglement generation by the Hamiltonian and its degradation by dissipation, the difference between the fermionic and the standard negativity for mixed states, and the breakdown of the relation between negativity and R\'enyi-\(1/2\) mutual information.

\subsection{Setup and exact solution}
\label{sec:two-qubit-setup}

We consider the Hamiltonian
\begin{equation}
H = -J\left(c_1^\dagger c_2 + c_2^\dagger c_1\right),
\label{eq:two-site-H}
\end{equation}
which, after a Jordan--Wigner transformation, is the XX interaction \(-\frac{J}{2}(\sigma_1^x\sigma_2^x+\sigma_1^y\sigma_2^y)\). Both sites are subject to gain and loss, with jump operators \(L_j^+=\sqrt{\gamma_+}\,c_j^\dagger\) and \(L_j^-=\sqrt{\gamma_-}\,c_j\), \(j=1,2\). We focus on the balanced case \(\gamma_+=\gamma_-=\gamma/2\), whose steady state is the infinite-temperature state \(\mathds{1}/4\), and we start from the product state \(|10\rangle=c_1^\dagger|0\rangle\), with one fermion on site \(1\).

The state remains Gaussian, and it is fully characterized by the correlation matrix \(C_{jl}=\langle c_j^\dagger c_l\rangle\). Its equation of motion, \(dC/dt=i[h,C]-(\gamma_++\gamma_-)C+\gamma_+\mathds{1}\) with \(h_{12}=h_{21}=-J\), gives
\begin{equation}
\label{eq:C11}
C_{11}(t)=1-C_{22}(t)=\frac{1}{2}+\frac{1}{2}e^{-\gamma t}\cos(2Jt),\qquad
C_{12}(t)=C_{21}^*(t)=\frac{i}{2}e^{-\gamma t}\sin(2Jt).
\end{equation}
The eigenvalues of \(C\), \(\lambda_\pm=(1\pm e^{-\gamma t})/2\), do not depend on \(J\): as for any uniform gain and loss (see Section~\ref{sec:lin-trans}), the Hamiltonian affects only the eigenvectors. The entropies of the full system are therefore fixed by dissipation alone; for instance,
\begin{equation}
\label{eq:two-site-S2}
S^{(2)}(t)=-2\ln\left(\frac{1+e^{-2\gamma t}}{2}\right).
\end{equation}
The two sites have occupations \(n(t)=C_{11}(t)\) and \(1-n(t)\), hence equal R\'enyi entropies, and their R\'enyi mutual information is
\begin{equation}
\label{eq:two-site-mi}
I^{(\alpha)}(t)=\frac{2}{1-\alpha}\ln\left[n^\alpha+(1-n)^\alpha\right]-\frac{2}{1-\alpha}\ln\left[\lambda_+^\alpha+(1-\lambda_+)^\alpha\right].
\end{equation}
For unbalanced rates, \(C\) relaxes to \(n_\infty\mathds{1}\) with \(n_\infty=\gamma_+/(\gamma_++\gamma_-)\), the uncorrelated state at filling \(n_\infty\), and the coherence decays with rate \(\gamma_++\gamma_-\). The qualitative behavior discussed below is unchanged.

\subsection{Fermionic negativity}
\label{sec:two-qubit-negativity}

Applying Eq.~\eqref{eq:neg-comput} to the two sites gives
\begin{equation}
\mathcal E(t) = 2\ln\left[\left(\frac{1+\xi}{2}\right)^{1/2} + \left(\frac{1-\xi}{2}\right)^{1/2}\right]
+\ln\left(\frac{1+e^{-2\gamma t}}{2}\right),
\label{eq:two-site-negativity}
\end{equation}
with \(\xi(t)=2e^{-\gamma t}\cos(2Jt)/(1+e^{-2\gamma t})\). Here \((1-\xi)/2\) is the doubly degenerate eigenvalue of the matrix \(G^\times\) in Eq.~\eqref{eq:gammaT-dirac}, and the second term is \(-S^{(2)}/2\). For \(\gamma=0\) one has \(\xi=\cos(2Jt)\) and \(\mathcal E(t)=\ln(1+|\sin(2Jt)|)\), which oscillates between \(0\) and \(\ln2\); at \(Jt=\pi/4\) the state is the Bell state \((|10\rangle+i|01\rangle)/\sqrt2\). At short times, \(\mathcal E(t)\simeq(\sqrt{4J^2+\gamma^2}-\gamma)\,t\): dissipation reduces the initial slope, but never makes it vanish. At long times,
\begin{equation}
\label{eq:two-site-neg-late}
\mathcal E(t) \simeq e^{-2\gamma t}\sin^2(2Jt),
\end{equation}
so that the negativity decays exponentially, and vanishes only at the isolated times where \(\sin(2Jt)=0\). The full time evolution is shown in Fig.~\ref{fig:two-qubit-comparison}(a).

\subsection{Standard negativity}
\label{sec:two-qubit-standard-neg}

\begin{figure}[t]
\begin{center}
\includegraphics[width=\textwidth]{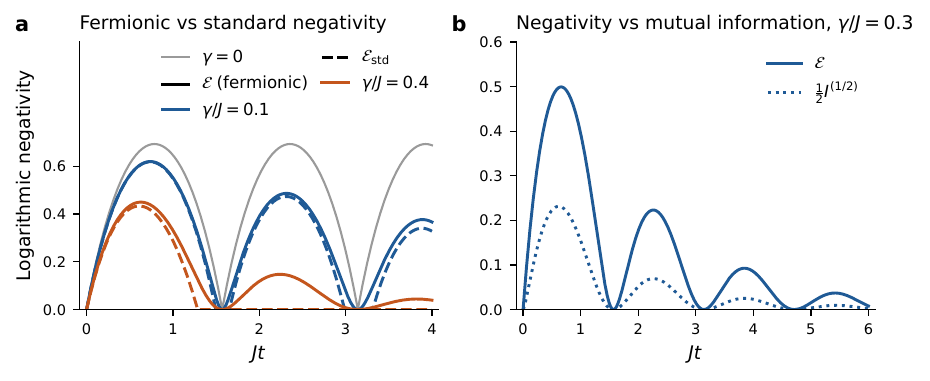}
\caption{Two fermionic sites with hopping \(J\) and balanced gain and loss with rate \(\gamma\), starting from \(|10\rangle\). (a) Fermionic negativity \(\mathcal E\) (full lines, Eq.~\eqref{eq:two-site-negativity}) and standard negativity \(\mathcal E_{\rm std}\) (dashed lines, Eq.~\eqref{eq:two-qubit-std-neg}) versus \(Jt\). For \(\gamma=0\) the two coincide (grey line). With dissipation, \(\mathcal E_{\rm std}\) exhibits sudden death, whereas \(\mathcal E\) decays exponentially. (b) Fermionic negativity and one half of the R\'enyi-\(1/2\) mutual information between the two sites, Eq.~\eqref{eq:two-site-mi}, for \(\gamma/J=0.3\). The two coincide only for \(\gamma=0\); at long times their ratio approaches \(4\).}
\label{fig:two-qubit-comparison}
\end{center}
\end{figure}

For comparison, we consider the standard negativity, defined by the partial transpose with respect to site \(2\) in the Jordan--Wigner (spin) basis \(\{|00\rangle,|01\rangle,|10\rangle,|11\rangle\}\). Since the Lindbladian commutes with \(\rho\mapsto e^{i\phi N}\rho\,e^{-i\phi N}\), with \(N=n_1+n_2\), the only off-diagonal element of \(\rho(t)\) is the coherence \(\rho_{01,10}=C_{12}\). The partial transpose moves it to the block spanned by \(|00\rangle\) and \(|11\rangle\), where \(\rho_{00,00}=\rho_{11,11}=(1-e^{-2\gamma t})/4\). The eigenvalues of this block are \((1-e^{-2\gamma t})/4\pm\frac{1}{2}e^{-\gamma t}|\sin(2Jt)|\), while the remaining eigenvalues of \(\rho^{T_2}\) are positive and sum to \((1+e^{-2\gamma t})/2\). Hence
\begin{equation}
\boxed{
\mathcal E_{\mathrm{std}}(t) =
\begin{cases}
0, & |\sin(2Jt)| \le \sinh(\gamma t), \\[6pt]
\ln\!\left(\dfrac{1+e^{-2\gamma t}}{2} + e^{-\gamma t}|\sin(2Jt)|\right), & |\sin(2Jt)| > \sinh(\gamma t).
\end{cases}
}
\label{eq:two-qubit-std-neg}
\end{equation}
For \(\gamma=0\), \(\mathcal E_{\mathrm{std}}=\mathcal E=\ln(1+|\sin(2Jt)|)\), as it must be for a pure state. With dissipation, the two measures differ. At short times \(\mathcal E_{\mathrm{std}}\simeq(2J-\gamma)t\), which agrees with \(\mathcal E\) only to first order in \(\gamma/J\). More strikingly, \(\mathcal E_{\mathrm{std}}\) exhibits entanglement sudden death: it vanishes identically for \(\gamma t\ge\operatorname{arcsinh}(1)\simeq0.88\), and at all times for \(\gamma\ge2J\), whereas \(\mathcal E\) decays only exponentially (see Fig.~\ref{fig:two-qubit-comparison}(a)). The difference originates from the fermionic parity superselection rule. The fermionic negativity vanishes for states that are separable in the fermionic sense, i.e., mixtures of products of parity-even local states~\cite{shapourian2019entanglement}. Where \(\mathcal E>0\) but \(\mathcal E_{\mathrm{std}}=0\), the state is separable as a two-qubit state, but it cannot be written as such a mixture.

\subsection{Negativity and mutual information}
\label{sec:two-qubit-mi}

For unitary dynamics, the fermionic negativity coincides with one half of the R\'enyi-\(1/2\) mutual information. Indeed, for \(\gamma=0\) one has \(n=\cos^2(Jt)\) and \(\lambda_+=1\) in Eq.~\eqref{eq:two-site-mi}, so that \(\frac{1}{2}I^{(1/2)}=2\ln(|\cos(Jt)|+|\sin(Jt)|)=\mathcal E\). This is the two-site version of Eq.~\eqref{eq:e-mi}. Dissipation breaks this relation. At long times, expanding Eq.~\eqref{eq:two-site-mi} gives
\begin{equation}
\frac{1}{2}I^{(1/2)}(t)\simeq\frac{1}{4}e^{-2\gamma t}\sin^2(2Jt),
\end{equation}
four times smaller than the negativity, Eq.~\eqref{eq:two-site-neg-late}, and the two quantities differ at intermediate times as well (see Fig.~\ref{fig:two-qubit-comparison}(b)).

\subsection{Lessons for the many-body case}
\label{sec:two-qubit-qp}

The two-site model has no notion of propagation, so the kinematic ingredient of the quasiparticle picture, the counting of shared pairs, is absent. The two sites rather play the role of the two members of a single pair: the fermion initially on site \(1\) is coherently delocalized over both sites, \(e^{-iHt}|10\rangle=\cos(Jt)|10\rangle+i\sin(Jt)|01\rangle\), and the entanglement of this ``pair'' is degraded by dissipation. As Eq.~\eqref{eq:two-site-negativity} shows, the negativity is the sum of a term set by the coherence \(\xi(t)\) between the two members and of \(-S^{(2)}/2\), which depends only on the mixedness produced by the environment. The same two ingredients determine the pair negativity \(e_2(k,t)\) in the hydrodynamic limit (Section~\ref{sec:qp-neg-computation}), where the difference between negativity and mutual information found here reappears.

\section{Exact results for the tight-binding chain with gain and loss}
\label{sec:ped}

In this section we provide a detailed \emph{ab initio} derivation of the quasiparticle picture for the tight-binding chain with gain and loss dissipation, following Ref.~\cite{alba2021spreading}. The goal is to show how the hydrodynamic behavior of the entanglement entropies emerges from the moments of the fermionic correlation matrix. This example provides a transparent connection between the microscopic dynamics and the quasiparticle picture; the technical details of the stationary-phase analysis are reported in \ref{app:moments}.

\subsection{Moments of the correlators $\mathrm{Tr}(C_A^n)$}
\label{sec:moments}

We consider the tight-binding chain defined in Section~\ref{sec:tight-b}, with Hamiltonian
\begin{equation}
H = -\frac{1}{2}\sum_{j=1}^L (c_j^\dagger c_{j+1} + c_{j+1}^\dagger c_j),
\end{equation}
and we study the dynamics starting from the fermionic N\'eel state
\begin{equation}
|N\rangle = \prod_{j=1}^{L/2} c_{2j-1}^\dagger |0\rangle.
\end{equation}
The dynamics is generated by the Lindblad master equation with gain and loss dissipation, as described in Section~\ref{sec:lindblad-equation}. Our goal is to compute the moments of the fermionic correlation matrix $C_A$ restricted to a subsystem $A$ of length $\ell$, defined as
\begin{equation}
M_n = \mathrm{Tr}(C_A^n),
\end{equation}
in the hydrodynamic limit $t,\ell\to\infty$ with the ratio $t/\ell$ fixed.

The two-point correlator in real space is obtained from the Fourier-space correlator (cf.~\eqref{eq:corrl-diss}). Since both the N\'eel state and the dissipation are invariant under two-site translations, the correlator has a block structure. We write
\begin{equation}
\begin{pmatrix}
C_{2j-1,2l-1} & C_{2j-1,2l} \\
C_{2j,2l-1} & C_{2j,2l}
\end{pmatrix}
= \int_{-\pi}^{\pi} \frac{dk}{2\pi} e^{2ik(j-l)} \hat t(k),
\end{equation}
where the symbol $\hat t(k)$ is given by~\cite{murciano2023symmetry}
\begin{equation}
\hat t(k) =
\frac{1}{2}\begin{pmatrix}
1 + e^{2it\varepsilon_k} & e^{2it\varepsilon_k + ik} \\
-e^{2it\varepsilon_k - ik} & 1 - e^{2it\varepsilon_k}
\end{pmatrix}.
\end{equation}
In the presence of gain and loss dissipation with rates $\gamma_\pm$, the symbol is modified to
\begin{equation}
\label{eq:tp}
\hat t'(k) = n_\infty (1-b)\mathds{1}_2 + b\,\hat t(k)
= \frac{1}{2}\left[a \mathds{1}_2 + b\,\sigma^{(k)} e^{2it\varepsilon_k}\right],
\end{equation}
where we defined
\begin{equation}
b = e^{-(\gamma_+ + \gamma_-)t}, \qquad n_\infty = \frac{\gamma_+}{\gamma_+ + \gamma_-}, \qquad a = 2n_\infty(1-b) + b,
\end{equation}
and
\begin{equation}
\label{eq:sigmak}
\sigma^{(k)}=e^{ik\sigma_z/2}(\sigma_z+i\sigma_y)e^{-ik\sigma_z/2}=\begin{pmatrix}1&e^{ik}\\-e^{-ik}&-1\end{pmatrix}.
\end{equation}

The moments involve the correlator restricted to a finite interval, which breaks translation invariance. They can nevertheless be computed exactly in the hydrodynamic limit by a multidimensional stationary-phase analysis, which we report in \ref{app:moments}. The idea is to write $\mathrm{Tr}(C_A^n)$ as a $2n$-dimensional integral over momenta and auxiliary variables, and to observe that, for large $\ell$, the integral is dominated by the configurations in which all the momenta are equal modulo $\pi$. The result is
\begin{equation}
\label{eq:final-0}
\mathrm{Tr}(C_A^n) = \frac{a^n}{2^n} \ell
+ \frac{(a-b)^n + (a+b)^n - 2a^n}{2^{n+1}}
\int_{-\pi}^{\pi} \frac{dk}{2\pi} \max(0, \ell - 2t|v(k)|),
\end{equation}
or equivalently,
\begin{multline}
\label{eq:final-1}
\mathrm{Tr}(C_A^n) = \ell \int_{-\pi}^{\pi} \frac{dk}{2\pi}
\left[\left(\frac{a}{2}\right)^n - \frac{(a+b)^n + (a-b)^n}{2^{n+1}}\right] \min(1, 2|v(k)|t/\ell)
\\
+ \ell \int_{-\pi}^{\pi} \frac{dk}{2\pi} \frac{(a+b)^n + (a-b)^n}{2^{n+1}}.
\end{multline}

This result admits a clear quasiparticle interpretation: $\ell\min(1, 2|v(k)|t/\ell)$ counts the entangled quasiparticle pairs with quasimomentum $k$ that are shared between $A$ and its complement at time $t$. The second term is proportional to the volume of $A$. For the moments themselves, it is present also without dissipation, since $\mathrm{Tr}(C_A^n)$ is extensive even for a pure state. Its physical meaning becomes transparent for the entropies, discussed in the next section, where it vanishes for $\gamma_\pm=0$ and accounts for the mixedness produced by the environment.

\subsection{R\'enyi entropies and von Neumann entropy}
\label{sec:renyi-ped}

The result \eqref{eq:final-1} allows us to compute the hydrodynamic behavior of $\mathrm{Tr}[\mathcal F(C_A)]$ for any function $\mathcal F(z)$ that admits a Taylor expansion around $z=0$. Indeed, expanding $\mathcal F(C_A)$ and using \eqref{eq:final-1} term by term, we obtain
\begin{multline}
\label{eq:F-final-1}
\mathrm{Tr}[\mathcal F(C_A)] = \ell \int_{-\pi}^{\pi} \frac{dk}{2\pi}
\left[\mathcal F(a/2) - \frac{\mathcal F((a+b)/2) + \mathcal F((a-b)/2)}{2}\right] \min(1, 2|v(k)|t/\ell)
\\
+ \ell \int_{-\pi}^{\pi} \frac{dk}{2\pi} \frac{\mathcal F((a+b)/2) + \mathcal F((a-b)/2)}{2}.
\end{multline}

For the R\'enyi entropies $S_A^{(n)}$, we choose
\begin{equation}
\mathcal F_n(z) = \frac{1}{1-n} \ln\left[z^n + (1-z)^n\right],
\end{equation}
and for the von Neumann entropy $S_A$,
\begin{equation}
\mathcal F_1(z) = -z\ln z - (1-z)\ln(1-z).
\end{equation}
Substituting these into \eqref{eq:F-final-1} reproduces the results of Ref.~\cite{alba2021spreading}.

In the nondissipative limit $\gamma_\pm \to 0$, we have $a,b \to 1$, and \eqref{eq:F-final-1} simplifies to
\begin{equation}
\label{eq:s-nodiss}
\mathrm{Tr}[\mathcal F_n(C_A)] = \int_{-\pi}^{\pi} \frac{dk}{2\pi}
\left[\mathcal F_n(1/2) - \frac{\mathcal F_n(0) + \mathcal F_n(1)}{2}\right] \min(\ell, 2|v(k)|t).
\end{equation}
Since $\mathcal F_n(0) = \mathcal F_n(1) = 0$ for $n>0$, only the first term survives. Moreover, $\mathcal F_n(1/2) = \ln 2$ for all $n$, so all R\'enyi entropies are equal for the N\'eel quench. This is a special feature of this particular initial state.

In the presence of dissipation, the entropies acquire a nontrivial time dependence through $a(t)$ and $b(t)$. In the limit $t\to\infty$, the moments converge to 
$M_n \to \ell n_\infty^n$. However, to observe a nontrivial dynamics, we take the weakly-dissipative hydrodynamic limit: $t,\ell\to\infty$, $\gamma_\pm\to0$ with $t/\ell$ and $\gamma_\pm\ell$ fixed~\cite{alba2021spreading,carollo2022dissipative,alba2022hydrodynamics}. In this limit, the dissipation acts on the slow scale set by $\gamma t$, while the ballistic propagation of quasiparticles occurs on the fast scale set by $t/\ell$. Since Eq.~\eqref{eq:F-final-1} holds for arbitrary $\gamma_\pm$, it remains valid in this limit, with $a$ and $b$ depending only on the scaling variable $(\gamma_++\gamma_-)t$. Its structure is that of the quasiparticle picture: the first term is the contribution of the shared pairs, whose content $\mathcal F(a/2)-[\mathcal F((a+b)/2)+\mathcal F((a-b)/2)]/2$ now depends on time, while the second term is extensive in $\ell$ and accounts for the mixedness generated by the environment. This is the structure that we generalize in Section~\ref{sec:transport}.

\section{Transport of correlations}
\label{sec:transport}

\begin{figure}[t] \begin{center}
		\includegraphics[width=.9\textwidth]{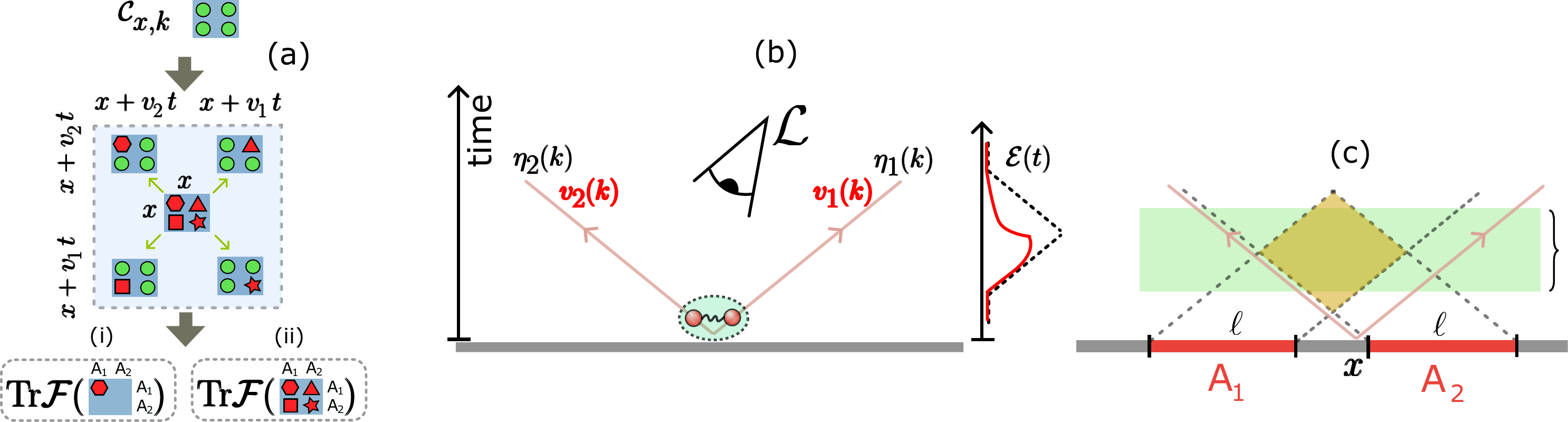}
		\caption{Quasiparticle picture of the transport of correlations in dissipative quadratic systems. (a) The correlations between the quasiparticles created in the cell at $x$ with quasimomentum $k$ are encoded in the matrix $\mathcal C_{x,k}$, Eq.~\eqref{eq:corr}, whose blocks are represented by different symbols. At time $t$ the quasiparticles are in the cells at $x+v_1t$ and $x+v_2t$: the diagonal blocks are carried to these cells, while the off-diagonal blocks connect them. The contribution of the pair to a quantity of $A=A_1\cup A_2$ is obtained by applying $\mathcal F$ to the blocks of the quasiparticles inside $A$, cf. Eq.~\eqref{eq:trace-hydro}: (i) if only one member of the pair is in $A$, only its diagonal block enters, and the pair does not contribute to the entanglement between $A_1$ and $A_2$; (ii) if the two members are in $A_1$ and $A_2$, the full matrix, including the off-diagonal correlations, enters. (b) Two entangled quasiparticles $\eta_1(k)$ and $\eta_2(k)$ produced by the quench propagate with velocities $v_1(k)$ and $v_2(k)$, while the environment, described by the Lindbladian $\mathcal L$, modifies their correlations. Right: negativity between two intervals as a function of time, without (dashed) and with (full line) dissipation. (c) Space-time picture for two intervals $A_1$ and $A_2$ of length $\ell$. The pair created at $x$ is shared between $A_1$ and $A_2$ only during the time window marked on the right. The number of shared pairs at a given time is the horizontal width of the shaded diamond, cf. Eq.~\eqref{eq:theta-gen}.}
\label{fig0:cartoon} \end{center} \end{figure}

In this section we present the central physical picture of this review: the quasiparticle description of entanglement dynamics in open quadratic systems. We show that, in the hydrodynamic limit, the spreading of correlations can be understood in terms of ballistically propagating quasiparticles, even in the presence of dissipation. The dissipation modifies the correlation content of each quasiparticle pair, but the kinematic structure—the velocities and the counting of pairs—remains unchanged.

\subsection{General framework}
\label{sec:qp-framework}

Consider a generic free-fermion or free-boson Hamiltonian $H$ that is diagonalized in terms of $N_s$ species of quasiparticles $\eta_j(k)$, with $j=1,\dots,N_s$, satisfying standard (anti)commutation relations. The quasimomentum $k$ lives in a reduced Brillouin zone $\mathcal B$. In the spirit of hydrodynamics, we divide the system into mesoscopic cells of size much larger than the lattice spacing but much smaller than the system size. Each cell can be viewed as a source of the same excitations $\eta_j(k)$ of the full chain.

The correlations generated initially in a cell at position $x$ are encoded in the $2N_s\times 2N_s$ matrix
\begin{equation}
\label{eq:corr}
\boxed{
\mathcal C_{x,k} =
\left\langle
\begin{pmatrix}
\eta_r^\dagger(k)\eta_s(k) & \eta_r^\dagger(k)\eta_s^\dagger(k) \\
\eta_r(k)\eta_s(k) & \eta_r(k)\eta_s^\dagger(k)
\end{pmatrix}
\right\rangle,
\qquad r,s=1,\dots,N_s,}
\end{equation}
where the expectation value is taken with respect to the initial state. For translation-invariant systems, $\mathcal C_{x,k}$ is independent of $x$ (all cells are identical), but we keep the index $x$ for clarity. The matrix $\mathcal C_{x,k}$ is generally not diagonal as a $2N_s\times 2N_s$ matrix, reflecting the fact that the $N_s$ quasiparticles form an entangled multiplet.

The dynamics is assumed to preserve Gaussianity, so we can associate to $\mathcal C_{x,k}$ a Gaussian density matrix $\rho_{x,k}$. The full-system correlation matrix is the direct sum over cells and momenta,
\begin{equation}
\mathcal C = \bigoplus_{x,k} \mathcal C_{x,k},
\end{equation}
and the full density matrix factorizes as $\rho = \bigotimes_{x,k} \rho_{x,k}$. Here the modes $\eta_j(k)$ of a cell are defined by a Fourier transform restricted to the cell, i.e., a windowed Fourier transform (see Section~\ref{sec:neg-impurity-derivation} for an explicit example). Since the initial state has a finite correlation length, modes belonging to different cells are uncorrelated, up to contributions from the cell boundaries. The factorization is therefore not exact, but it captures the leading behavior in the hydrodynamic limit.

\subsection{Transport of correlations}
\label{sec:qp-transport}

After the quench, quasiparticles of each multiplet spread ballistically with group velocities $v_j(k) = \partial \varepsilon_j(k)/\partial k$, where $\varepsilon_j(k)$ is the single-particle dispersion of the $j$-th species. Correlations spread accordingly. At time $t$, the $j$-th quasiparticle of the multiplet created in the cell at $x$ is located at position $x + v_j(k) t$.

We can associate to each multiplet a transported correlation matrix $\mathcal C_{x,k,t}$ obtained by moving the entries of $\mathcal C_{x,k}$ to the cells where the quasiparticles are at time $t$. This matrix describes correlations between the cells at positions $x + v_j(k)t$, $j=1,\dots,N_s$. The entries of $\mathcal C_{x,k,t}$ are simply those of $\mathcal C_{x,k}$, but now they are assigned to the corresponding transported cells. In the case $N_s=2$ (entangled pairs), the matrix $\mathcal C_{x,k,t}$ consists of:
\begin{itemize}
\item the $2\times 2$ block between $\eta_1$ in the cell at $x+v_1t$ and $\eta_2$ in the cell at $x+v_2t$ (the correlations that can produce entanglement between different regions);
\item the diagonal blocks $\langle \eta_j^\dagger \eta_j\rangle$ and $\langle \eta_j \eta_j^\dagger\rangle$ inside the same cell at $x+v_jt$. These do not create entanglement between different regions by themselves, but they determine the mixedness of the pair, and therefore affect the value of the negativity (see Section~\ref{sec:qp-neg-computation}).
\end{itemize}

It is important to stress that in free models the \emph{whole} matrix $\mathcal C_{x,k}$ is transported, including the off-diagonal correlations between different species, $\langle\eta_r^\dagger\eta_s\rangle$ and $\langle\eta_r\eta_s\rangle$ with $r\ne s$, which are the ones that the negativity depends on. The reason is that each normal mode evolves trivially, $\eta_r(k,t)=e^{-i\varepsilon_r(k)t}\eta_r(k)$, so that a wave packet of the mode $(r,k)$ built in a cell moves rigidly with velocity $v_r(k)$, carrying all its correlations with it. Under the unitary dynamics the correlations only acquire phases, such as $e^{i[\varepsilon_r(k)-\varepsilon_s(k)]t}$. These phases are irrelevant for entanglement: a phase on $\eta_r$ is a local unitary transformation acting on the cell in which that quasiparticle is located, and it cannot change the entanglement between different regions. This is why the oscillating phases can be dropped when computing the pair negativity in Section~\ref{sec:qp-neg-computation}. The situation is different in interacting integrable systems, where generalized hydrodynamics provides the transport of the thermodynamic data only, namely the root densities and the dressed velocities. This is sufficient for the von Neumann entropy after quenches that produce entangled pairs, through the Yang--Yang entanglement content (Section~\ref{sec:qp-content}), but not for quantities that depend on the off-diagonal correlations, such as the negativity, nor when dissipation turns the state of a pair into a mixed one. This is the main reason why the framework of this section is, at present, restricted to free models.

The full transported correlation matrix is
\begin{equation}
\mathcal C_t = \bigoplus_{x,k} \mathcal C_{x,k,t},
\end{equation}
and the corresponding Gaussian state is $\rho_t = \bigotimes_{x,k} \rho_{x,k,t}$.

For a subsystem $A$ (or a union of intervals $A_1\cup A_2$), the reduced density matrix is obtained by tracing out all cells outside $A$. Since the transported state is a product over cells and momenta, any quantity that is additive over independent degrees of freedom, such as the von Neumann and R\'enyi entropies, the mutual information, or the logarithmic negativity (the logarithm of a product of traces), becomes a sum of contributions of the individual multiplets. Schematically, we write
\begin{equation}
\label{eq:trace-hydro}
\boxed{
\mathrm{Tr}_A f(\rho_A(t))
\stackrel{\mathrm{hydr}}{=}
\sum_{x,k} \mathrm{Tr}_{\mathcal A} \mathcal F\left(\mathcal C_{x,k,t}^{(\mathcal A)}\right),}
\end{equation}
where $\mathcal C_{x,k,t}^{(\mathcal A)}$ is the restriction of $\mathcal C_{x,k,t}$ to the quasiparticles that, at time $t$, are located inside $A$, and $\mathcal A$ denotes the set of their labels. The function $\mathcal F$ computes the chosen quantity from the correlation matrix of a Gaussian state: for instance, Eq.~\eqref{eq:renyi-ferm} for the R\'enyi entropies, and Eq.~\eqref{eq:neg-comput} or Eq.~\eqref{eq:neg-bos-q} for the fermionic or bosonic negativity, in which case $\mathcal A=\mathcal A_1\cup\mathcal A_2$ and the partial transposition acts on the labels in $\mathcal A_2$.

The sum over $x$ in \eqref{eq:trace-hydro} can be evaluated explicitly. For entangled pairs ($N_s=2$), a pair created at $x$ is shared between $A_1$ and $A_2$ if $x+v_1(k)t\in A_1$ and $x+v_2(k)t\in A_2$, or vice versa. The number of shared pairs, in units of $\ell$, is therefore the length of the overlap of two shifted intervals,
\begin{equation}
\label{eq:theta-gen}
\Theta(k,t)=\frac{1}{\ell}\Big|\big(A_1-v_1(k)t\big)\cap\big(A_2-v_2(k)t\big)\Big|+(1\leftrightarrow2),
\end{equation}
which holds for arbitrary velocities. In the most common situation, $v_1(k) = -v_2(k)$, only one of the two terms is nonzero, and for two intervals of length $\ell$ at distance $d$ one obtains
\begin{equation}
\label{eq:theta-def}
\Theta(k,t) = \max(2|v(k)|t/\ell,\, 2 + d/\ell)
+ \max(2|v(k)|t/\ell,\, d/\ell)
- 2\max(2|v(k)|t/\ell,\, 1 + d/\ell),
\end{equation}
where $v(k) = v_1(k) = -v_2(k)$ and we assumed $v(k)>0$. This function gives the typical ``rise and fall'' dynamics: it is zero for $t < d/(2|v(k)|)$, grows linearly for $d/(2|v(k)|) \le t < (d+\ell)/(2|v(k)|)$, then decreases linearly, and vanishes for $t > (d+2\ell)/(2|v(k)|)$. As in Section~\ref{sec:qp-kinematics}, when the momentum integral includes both $k$ and $-k$, each pair is counted twice, since the pair labeled by $k$ is the same as the one labeled by $-k$ with the two species exchanged; this is the origin of the factor $1/2$ in Eq.~\eqref{eq:neg-final-qp} below.

\subsection{Unitary dynamics}
\label{sec:unitary}

In the absence of dissipation, the state of each multiplet remains pure, and the transported correlator differs from the initial one only by phases. For entangled pairs, the negativity carried by a shared pair is then fixed by the reduced state $\rho_1(k)$ of either member: for a pure bipartite state, the logarithmic negativity equals the R\'enyi-$1/2$ entropy of either party, so that
\begin{equation}
\label{eq:e2-unitary}
e_2(k)=s^{(1/2)}(k)=2\ln\mathrm{Tr}\,\rho_1(k)^{1/2}.
\end{equation}
This quantity does not depend on time. For fermions, each member of the pair is a single mode, and $e_2(k)\le\ln 2$, with equality for a maximally entangled pair, as for the quench from the N\'eel state; for the magnetic field quench in the Kitaev chain one finds $e_2(k)=\ln(1+|\sin\Delta_k|)$ (Section~\ref{sec:qp-neg-computation}). For bosons, $e_2(k)$ is not bounded. Inserting Eq.~\eqref{eq:e2-unitary} in the general formula~\eqref{eq:neg-final-qp} gives
\begin{equation}
\label{eq:neg-unitary-qp}
\mathcal E(t)=\frac{\ell}{2}\int_{\mathcal B}\frac{dk}{2\pi}\,s^{(1/2)}(k)\,\Theta(k,t).
\end{equation}
For a pure pair, the R\'enyi-$1/2$ mutual information between its two members is $2s^{(1/2)}(k)$, and the same counting of shared pairs gives $I^{(1/2)}_{A_1:A_2}$ as twice the right-hand side of Eq.~\eqref{eq:neg-unitary-qp}. This is the quasiparticle derivation of the relation $\mathcal E=I^{(1/2)}_{A_1:A_2}/2$, Eq.~\eqref{eq:e-mi}, proposed in Ref.~\cite{alba2019quantum} and verified numerically for free-fermion and free-boson chains. For local quantum circuits, the relation has been proven exactly using space-time duality, for adjacent regions and at times shorter than the sizes of the subsystems~\cite{bertini2022entanglement}. As we discuss in Section~\ref{sec:qp-dissipative}, it does not survive dissipation, because the pairs become mixed.

\subsection{Modification by dissipation}
\label{sec:qp-dissipative}

When dissipation is present, the state of the quasiparticle multiplet is no longer pure. The dissipation acts on the correlation matrix $\mathcal C_{x,k}(t)$ through the Lindblad master equation. In the weakly-dissipative hydrodynamic limit—$t,\ell\to\infty$, $\gamma\to0$ with $t/\ell$ and $\gamma\ell$ fixed—the dissipation changes the entries of $\mathcal C_{x,k}$ on the slow time scale $\gamma t$, while the ballistic propagation remains governed by the unmodified velocities $v_j(k)$. This separation of scales is the key to our approach.

Specifically, we first evolve $\mathcal C_{x,k}(t)$ under the Lindblad dynamics for a time $t$, obtaining the time-dependent matrix $\widetilde{\mathcal C}_{x,k}(t)$. Then, we transport this matrix ballistically as in the unitary case, to obtain $\widetilde{\mathcal C}_{x,k,t}(t)$. The crucial point is that the transported matrix now depends explicitly on $t$ through the dissipation, unlike in the unitary case.

The hydrodynamic formula \eqref{eq:trace-hydro} then generalizes to
\begin{equation}
\label{eq:trace-hydro-diss}
\boxed{
\mathrm{Tr}_A f(\rho_A(t))
\stackrel{\mathrm{w.d.\,hydr}}{=}
\sum_{x,k} \mathrm{Tr}_{\mathcal A} \mathcal F\left(\widetilde{\mathcal C}_{x,k,t}^{(\mathcal A)}(t)\right).}
\end{equation}
This is the central conjecture of Refs.~\cite{alba2021spreading,carollo2022dissipative,alba2022hydrodynamics}, which has been verified for several fermionic and bosonic models, with both homogeneous and localized dissipation. Dissipation therefore changes the entanglement content of each pair, which is encoded in the time-dependent pair negativity $e_2(k,t)$, obtained by applying the negativity formula to the restricted transported correlator of a shared pair. Its explicit computation for fermionic and bosonic chains is discussed in Section~\ref{sec:qp-neg-computation}.

For instance, for the magnetic field quench in the Kitaev chain with gain and loss, the negativity carried by a shared pair takes the form
\begin{equation}
\label{eq:pair-neg-diss}
e_2(k,t) = \ln\left(
\frac{1}{2}\left(1 + A_{k,t}^2 + B_{k,t}^2\right)
+ \sqrt{\frac{1}{4}\left(1 + A_{k,t}^2 + B_{k,t}^2\right)^2 - A_{k,t}^2}
\right),
\end{equation}
where $A_{k,t}$ and $B_{k,t}$ parametrize the diagonal and the off-diagonal correlations of the pair, respectively (see Section~\ref{sec:qp-neg-computation} for the Kitaev chain). In the nondissipative limit, $A_{k,t}^2+B_{k,t}^2= 1$ and $e_2(k,t)= \ln(1+|B_{k,t}|)$, which is the unitary result~\eqref{eq:e2-unitary}. Equation~\eqref{eq:pair-neg-diss} makes the role of the two types of correlations explicit: $e_2(k,t)$ vanishes if and only if $B_{k,t}=0$, i.e., without off-diagonal correlations, whereas for fixed $B_{k,t}$ its value depends on the diagonal correlations through $A_{k,t}$.

Equation~\eqref{eq:pair-neg-diss} also shows why the relation~\eqref{eq:e-mi} between the negativity and the R\'enyi-$1/2$ mutual information breaks down in the presence of dissipation. For a pure pair ($A_{k,t}^2+B_{k,t}^2=1$) one has $e_2=\ln(1+|B_{k,t}|)$, which coincides with one half of the R\'enyi-$1/2$ mutual information of the pair. For a mixed pair the two quantities differ: for instance, for $A_{k,t}=0.3$, $B_{k,t}=0.5$ one finds $e_2\simeq0.238$, whereas one half of the R\'enyi-$1/2$ mutual information of the same Gaussian state is $\simeq0.075$. Since both quantities are sums of pair contributions weighted by the same kinematic factor, the relation~\eqref{eq:e-mi} is violated also at the level of the intervals.

The final negativity between the two intervals is then
\begin{equation}
\label{eq:neg-final-qp}
\mathcal E(t) = \frac{\ell}{2} \int_{\mathcal B} \frac{dk}{2\pi} e_2(k,t) \Theta(k,t),
\end{equation}
where $\Theta(k,t)$ is the counting function~\eqref{eq:theta-gen}, which reduces to Eq.~\eqref{eq:theta-def} for $v_1(k)=-v_2(k)$. This is the central formula of the quasiparticle picture for dissipative systems. It shows that the negativity is the sum over quasiparticle pairs of the pair negativity $e_2(k,t)$, weighted by the number of pairs shared between the intervals. The dissipation modifies $e_2(k,t)$ but leaves the kinematics (the velocities and the counting function $\Theta$) unchanged.

\subsection{Computation of the negativity from the transported correlator}
\label{sec:qp-neg-computation}

We now show explicitly how the negativity is computed from the transported correlation matrix within the quasiparticle framework. This bridges the general formalism of Section~\ref{sec:qp-framework} with explicit results for fermionic and bosonic chains.

For the case of entangled pairs ($N_s=2$), the transported correlation matrix for a pair with quasimomentum $k$ in the cell at $x$ has the block structure
\begin{equation}
\widetilde{\mathcal C}_{x,k,t}(t) =
\begin{pmatrix}
\widetilde{\mathcal C}_{11} & \widetilde{\mathcal C}_{12} \\
\widetilde{\mathcal C}_{21} & \widetilde{\mathcal C}_{22}
\end{pmatrix},
\end{equation}
where the blocks correspond to the two quasiparticles $\eta_1$ and $\eta_2$ after propagation. Each block is a $2\times 2$ matrix in the basis $\{\eta_j, \eta_j^\dagger\}$:
\begin{equation}
\widetilde{\mathcal C}_{rs} =
\begin{pmatrix}
\langle \eta_r^\dagger \eta_s \rangle & \langle \eta_r^\dagger \eta_s^\dagger \rangle \\
\langle \eta_r \eta_s \rangle & \langle \eta_r \eta_s^\dagger \rangle
\end{pmatrix},
\qquad r,s \in \{1,2\}.
\end{equation}

For a shared pair (one quasiparticle in $A_1$, the other in $A_2$), the off-diagonal blocks $\widetilde{\mathcal C}_{12}$ and $\widetilde{\mathcal C}_{21}$ contain the correlations between $A_1$ and $A_2$, while the diagonal blocks determine the mixedness of the two quasiparticles. The pair negativity $e_2(k,t)$ is obtained by applying the Gaussian negativity formulas of Sections~\ref{sec:ferm-neg} and~\ref{sec:boso-neg} to the full $4\times 4$ matrix.

\subsubsection*{Fermionic case}

For fermions, we work in the Majorana basis as in Section~\ref{sec:ferm-neg}. From the transported correlator $\widetilde{\mathcal C}_{x,k,t}(t)$, we construct the Majorana covariance matrix
\begin{equation}
\Gamma_{\mathrm{pair}}(k,t) = 
\begin{pmatrix}
\Gamma^{11} & \Gamma^{12} \\
\Gamma^{21} & \Gamma^{22}
\end{pmatrix},
\end{equation}
where the blocks are obtained by the standard transformation from Dirac to Majorana operators:
\begin{equation}
	\Gamma^{rs}_{ab} = \langle [w_{a,r}, w_{b,s}]\rangle/2,
\end{equation}
with $w_{1,j} = \eta_j^\dagger + \eta_j$ and $w_{2,j} = i(\eta_j - \eta_j^\dagger)$.

The partially transposed covariance matrix is constructed as in \eqref{eq:gammapm}:
\begin{equation}
\Gamma^\pm =
\begin{pmatrix}
\Gamma^{11} & \pm i\Gamma^{12} \\
\pm i\Gamma^{21} & -\Gamma^{22}
\end{pmatrix}.
\end{equation}
The matrix associated with the product $O_+O_-$ is then, as in Eq.~\eqref{eq:gammaT},
\begin{equation}
\Gamma^\times = \frac{1}{2}\left[\mathds{1}_4 - (\mathds{1}_4 + \Gamma^+\Gamma^-)^{-1}(\Gamma^+ + \Gamma^-)\right].
\end{equation}
Let $\nu_j$, $j=1,\dots,4$, be the eigenvalues of $\Gamma^\times$. They come in pairs $\nu$ and $1-\nu$. The negativity of the pair is
\begin{equation}
	e_2(k,t) = \frac{1}{2}\sum_{j=1}^4 \ln\left[\nu_j^{1/2} + (1-\nu_j)^{1/2}\right] - \frac{1}{2}s_2(k,t),
\end{equation}
where
\begin{equation}
	s_2(k,t) = -\frac{1}{2}\sum_{j=1}^4 \ln\left[\left(\frac{1+\mu_j}{2}\right)^{2} + \left(\frac{1-\mu_j}{2}\right)^{2}\right]
\end{equation}
is the second R\'enyi entropy of the pair, with $\mu_j$ the eigenvalues of the full (untransposed) Majorana covariance matrix of the pair. The second term subtracts the contribution from the normalization $\mathrm{Tr}(O_+O_-)$, as discussed in Section~\ref{sec:ferm-neg}.

For the specific case of gain/loss dissipation in the Kitaev chain (magnetic field quench), the transported correlator takes the form (cf.~\eqref{eq:corrl-diss})
\begin{equation}
\widetilde{\mathcal C}_{x,k,t}(t) =
\frac{1}{2}
\begin{pmatrix}
1 - A_{k,t} & 0 & 0 & -i B_{k,t} e^{2i\varepsilon(k)t} \\
0 & 1 + A_{k,t} & -i B_{k,t} e^{-2i\varepsilon(k)t} & 0 \\
0 & i B_{k,t} e^{2i\varepsilon(k)t} & 1 - A_{k,t} & 0 \\
i B_{k,t} e^{-2i\varepsilon(k)t} & 0 & 0 & 1 + A_{k,t}
\end{pmatrix},
\end{equation}
with
\begin{align}
A_{k,t} &= e^{-(\gamma_+ + \gamma_-)t} \cos(\Delta_k) + (1 - e^{-(\gamma_+ + \gamma_-)t})(1 - 2n_\infty)\cos\theta_k,\\
B_{k,t} &= e^{-(\gamma_+ + \gamma_-)t} \sin(\Delta_k),
\end{align}
where $\Delta_k$ is the Bogoliubov angle difference (cf.~\eqref{eq:cD}-\eqref{eq:sD}), $\theta_k$ is the post-quench Bogoliubov angle, and $n_\infty = \gamma_+/(\gamma_+ + \gamma_-)$.

After removing the oscillating phases, which are local unitary transformations and do not affect the negativity (Section~\ref{sec:qp-transport}), the fermionic negativity formula gives Eq.~\eqref{eq:pair-neg-diss}. In the nondissipative limit $A_{k,t}\to\cos\Delta_k$, $B_{k,t}\to\sin\Delta_k$, and Eq.~\eqref{eq:pair-neg-diss} gives $e_2(k,t)\to\ln(1+|\sin\Delta_k|)$, which coincides with one half of the R\'enyi-$1/2$ mutual information of the pair, as expected for a pure state. The maximal value $\ln 2$ is reached only for $|\sin\Delta_k|=1$.

\subsubsection*{Bosonic case}

For bosons, the computation proceeds via the symplectic eigenvalues. From the transported correlator $\widetilde{\mathcal C}_{x,k,t}(t)$, we construct the covariance matrix in the quadrature basis:
\begin{equation}
[\Gamma_{\mathrm{pair}}(k,t)]_{ab} = \langle \{\hat r_a, \hat r_b\}\rangle,
\end{equation}
with $\hat r_{2j-1} = (\eta_j + \eta_j^\dagger)/\sqrt{2}$ and $\hat r_{2j} = -i(\eta_j - \eta_j^\dagger)/\sqrt{2}$, $j=1,2$ (the first moments vanish). For a shared pair, we define the partially transposed covariance matrix
\begin{equation}
\Gamma^{T_2} = J_{A_2} \Gamma_{\mathrm{pair}} J_{A_2},
\end{equation}
where $J_{A_2} = \mathds{1}_2 \oplus \sigma_z$ flips the sign of the quadrature $\hat r_4$ of $\eta_2$, as in Section~\ref{sec:boso-neg}.

The symplectic eigenvalues $\{\mu_j\}$ of $\Gamma^{T_2}$ are the positive eigenvalues of $i\Omega \Gamma^{T_2}$, where $\Omega = i\sigma_y \oplus i\sigma_y$. The pair negativity is then
\begin{equation}
e_2(k,t) = -\sum_{j=1}^2 \ln\left[\min(1, \mu_j)\right],
\end{equation}
as in \eqref{eq:neg-bos-q}.

For the harmonic chain with mass quench and gain/loss dissipation, the covariance matrix of a shared pair takes the form (cf.~\eqref{eq:harm_corrt_diss})
\begin{equation}
J_{A_2} \Gamma_{\mathrm{pair}}(k,t) J_{A_2} =
\begin{pmatrix}
\alpha & 0 & \beta & 0 \\
0 & \alpha & 0 & \beta \\
\beta & 0 & \alpha & 0 \\
0 & \beta & 0 & \alpha
\end{pmatrix},
\end{equation}
where
\begin{align}
\alpha &= \delta_t \frac{z^4 + z_0^4}{2z^2 z_0^2} + \frac{(z^4+1)(1-\delta_t)}{2g z^2},\\
\beta &= \delta_t \frac{z^4 - z_0^4}{2z^2 z_0^2},
\end{align}
with $z = z_{m_1}(k)$, $z_0 = z_{m_0}(k)$, $\delta_t = e^{-(\gamma_- - \gamma_+)t}$, and $g = (\gamma_- - \gamma_+)/(\gamma_- + \gamma_+)$.

The symplectic eigenvalues are $\alpha\mp\beta$, i.e.,
\begin{align}
\lambda_1(k,t) &= \frac{z_0^2}{z^2}\delta_t + \frac{z^4+1}{2g z^2}(1-\delta_t),\\
\lambda_2(k,t) &= \frac{z^2}{z_0^2}\delta_t + \frac{z^4+1}{2g z^2}(1-\delta_t).
\end{align}
The pair negativity is then
\begin{equation}
\label{eq:e2-bos}
e_2(k,t) = -\ln\left[\min(1,\lambda_1(k,t))\right] - \ln\left[\min(1,\lambda_2(k,t))\right],
\end{equation}
which enters the hydrodynamic formula~\eqref{eq:neg-final-qp}.

\subsubsection*{General structure and interpretation}

In both the fermionic and the bosonic case, $e_2(k,t)$ is the entanglement between the two members of a pair, given their mixedness. Dissipation reduces it with respect to its unitary value, and $e_2(k,t)\to0$ in the steady state, in which the two quasiparticles are uncorrelated. The way in which $e_2(k,t)$ vanishes, however, is different. For fermions, Eq.~\eqref{eq:pair-neg-diss} shows that $e_2(k,t)>0$ whenever $B_{k,t}\ne0$: since $B_{k,t}$ decays exponentially but never vanishes, the pair negativity, and hence $\mathcal E(t)$, decays smoothly. For bosons, one of the two symplectic eigenvalues is smaller than one at $t=0$ (unless $z=z_0$) and increases towards the steady-state value $(z^4+1)/(2gz^2)$, which is larger than one for $\gamma_+>0$: it therefore crosses one at a finite time, after which $e_2(k,t)=0$. If this time is bounded as a function of $k$, the negativity vanishes identically after a finite time, which is the ``sudden death'' of entanglement~\cite{yu2009sudden} visible in Fig.~\ref{fig0:panel}(c).

\subsection{Numerical benchmarks}
\label{sec:qp-benchmarks}

\begin{figure}[t]
\begin{center}
\includegraphics[width=.9\textwidth]{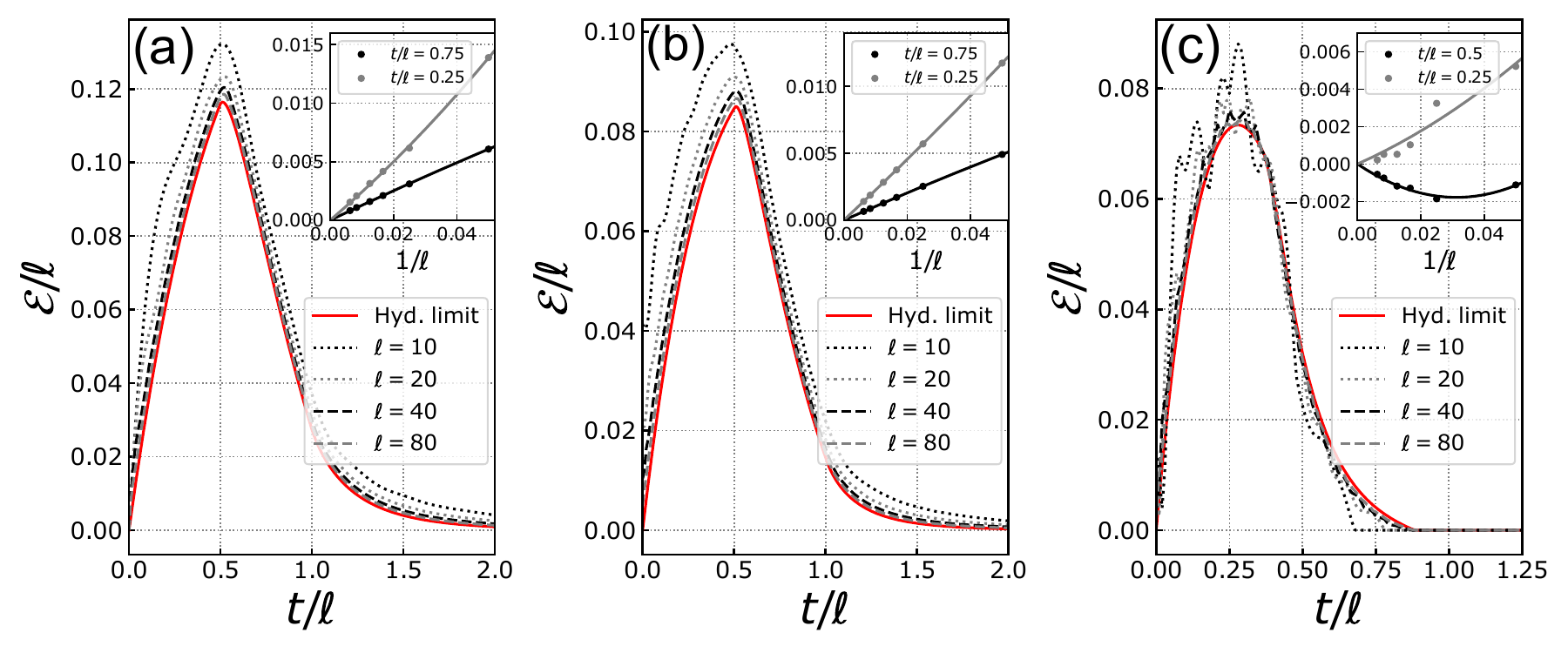}
\caption{Negativity $\mathcal E(t)$ between two intervals of length $\ell$ in the presence of gain and loss, plotted as $\mathcal E/\ell$ versus $t/\ell$ for increasing $\ell$ (black lines), compared with the hydrodynamic prediction~\eqref{eq:neg-final-qp} (red line). (a) Quench from the dimer state in the tight-binding chain. (b) Magnetic field quench in the Kitaev chain with $h_0=0.3$, $h_1=3.1$, $\delta=0.73$. (c) Mass quench in the harmonic chain with $m_0=1.3$, $m_1=0.5$, $w=1.73$, $\mathcal{K}=2.1$; the negativity vanishes at a finite time (sudden death). Insets: finite-size corrections at fixed $t/\ell$ as a function of $1/\ell$, with fits to $c_1/\ell+c_2/\ell^2$.}
\label{fig0:panel}
\end{center}
\end{figure}

The quasiparticle prediction \eqref{eq:neg-final-qp} has been benchmarked against exact numerical calculations for several models and quench protocols~\cite{alba2021spreading,carollo2022dissipative,alba2022hydrodynamics}. Figure~\ref{fig0:panel} shows three examples with gain and loss: the tight-binding chain after the quench from the dimer state, the Kitaev chain after a magnetic field quench, and the harmonic chain after a mass quench. As $\ell$ increases, the numerical data approach the analytical prediction, and the insets show that the corrections at fixed $t/\ell$ vanish as $\ell\to\infty$, consistent with $c_1/\ell+c_2/\ell^2$. Table~\ref{tab:models} summarizes the models and the corresponding pair negativities. The main features of the dynamics are the following.

\begin{table}[t]
\caption{\label{tab:models}Models discussed in this review, with the type of dissipation and the rate at which the correlations decay, the pair negativity $e_2$ entering the hydrodynamic formula~\eqref{eq:neg-final-qp} (or Eq.~\eqref{eq:neg-final-local} for the localized loss), and the behavior of the negativity at late times.}
\footnotesize
\begin{tabular*}{\textwidth}{@{}l@{\extracolsep{\fill}}llllll@{}}
\br
Model & Section & Initial state & Dissipation & Rate & $e_2$ & Late times\\
\mr
Tight-binding & \ref{sec:tight-b} & N\'eel, dimer & gain/loss & $\gamma_++\gamma_-$ & Sec.~\ref{sec:qp-neg-computation} & exponential decay\\
Kitaev & \ref{sec:ising} & field quench & gain/loss & $\gamma_++\gamma_-$ & Eq.~\eqref{eq:pair-neg-diss} & exponential decay\\
Harmonic & \ref{sec:harm-c} & mass quench & gain/loss & $\gamma_--\gamma_+$ & Eq.~\eqref{eq:e2-bos} & sudden death\\
Tight-binding & \ref{sec:loc} & Fermi sea & loss at $x=0$ & $\gamma^-$ & Eq.~\eqref{eq:e2-loc} & volume law\\
\br
\end{tabular*}
\end{table}

\begin{itemize}
\item The negativity shows the ``rise and fall'' inherited from the counting function $\Theta(k,t)$: it grows linearly while the pairs start to be shared between $A_1$ and $A_2$, reaches a maximum, and decreases as the pairs leave the intervals.
\item Dissipation enters only through the pair negativity $e_2(k,t)$, which damps both the peak and the late-time tail. The kinematic features, such as the nonanalyticities associated with the maximal velocity, are not modified by dissipation in the hydrodynamic limit; at finite $\ell$ they are rounded off.
\item For the fermionic chains the negativity decays smoothly at late times, whereas for the harmonic chain it vanishes at a finite time (sudden death), as explained in Section~\ref{sec:qp-neg-computation}.
\end{itemize}

We emphasize that the formula \eqref{eq:neg-final-qp} is not limited to the specific models studied here. It is expected to apply whenever the Lindbladian is quadratic and translation invariant and the quench produces entangled pairs; for localized dissipation the same structure emerges once the corresponding scattering problem is solved (see Section~\ref{sec:loc}). The generalization to different geometries, initial states, and dissipation profiles follows the same logic: determine the transported correlator and apply the appropriate function $\mathcal F$ for the desired entanglement measure.

\section{Localized dissipation}
\label{sec:loc}

In this section we consider a fundamentally different dissipation mechanism: a localized loss process at a single site in an otherwise unitary quadratic chain. This setting provides a complementary perspective to the homogeneous dissipation studied in previous sections. Unlike the uniform gain and loss, which acts everywhere and modifies the correlations of all the quasiparticles, a localized loss acts as a scattering center. A fermion that reaches it is reflected, transmitted, or absorbed, and, as we will see, the absorption of fermions without knowing from which side they came generates entanglement between the two halves of the chain. In the hydrodynamic limit the problem maps onto the scattering of fermions off an imaginary delta potential, which allows for an exact solution~\cite{alba2022noninteracting,caceffo2023entanglement}. Localized losses are also natural in experiments with ultracold atoms, where they can be engineered with focused electron beams~\cite{barontini2013controlling,labouvie2016bistability} or near-resonant light~\cite{corman2019quantized}, and they have been studied theoretically in connection with the quantum Zeno effect~\cite{froml2019fluctuation,froml2020ultracold}.

\subsection{Setup and covariance matrix}
\label{sec:loc-setup}

We consider the infinite free-fermion chain defined by the Hamiltonian
\begin{equation}
\label{eq:ham-local}
H = \sum_{x=-\infty}^{\infty} \left(c_x^\dagger c_{x+1} + c_{x+1}^\dagger c_x\right),
\end{equation}
where $c_x^\dagger, c_x$ are fermionic creation and annihilation operators at site $x$, satisfying standard canonical anticommutation relations. The Hamiltonian is diagonalized by Fourier transformation,
\begin{equation}
b_k := \sum_{x=-\infty}^{\infty} e^{-ikx} c_x, \qquad
c_x = \int_{-\pi}^{\pi} \frac{dk}{2\pi} e^{ikx} b_k,
\end{equation}
which gives
\begin{equation}
H = \int_{-\pi}^{\pi} \frac{dk}{2\pi} \varepsilon_k b_k^\dagger b_k, \qquad
\varepsilon_k := 2\cos k.
\end{equation}
The single-particle dispersion is $\varepsilon_k = 2\cos k$, and the group velocity is
\begin{equation}
\label{eq:vk-local}
v_k := \frac{d\varepsilon_k}{dk} = -2\sin k.
\end{equation}

We prepare the system in a Fermi sea with arbitrary filling, characterized by the Fermi momentum $k_F$. The initial fermionic density is $n_f = k_F/\pi$. The ground state of~\eqref{eq:ham-local} is obtained by filling all single-particle states with quasimomenta $k \in [-k_F, k_F]$. For intermediate filling $0 < k_F < \pi$, the ground state is critical, with power-law correlations; for $k_F = \pi$ (all states filled), the state is a product state with no correlations.

We then consider the out-of-equilibrium dynamics generated by the Hamiltonian~\eqref{eq:ham-local} in the presence of localized loss processes at the center of the chain ($x=0$). In the Lindblad master equation formalism, the loss at site $0$ is described by the Lindblad jump operator
\begin{equation}
L^- = \sqrt{\gamma^-} c_0,
\end{equation}
where $\gamma^-$ is the loss rate. The time evolution of the density matrix $\rho_t$ is governed by
\begin{equation}
\label{eq:lind-local}
\frac{d\rho_t}{dt} = -i[H,\rho_t] + L^- \rho_t (L^-)^\dagger - \frac{1}{2}\{(L^-)^\dagger L^-, \rho_t\}.
\end{equation}
This describes incoherent absorption of fermions at the origin.

Since the Lindbladian is quadratic, the state remains Gaussian, and all entanglement properties can be extracted from the fermionic two-point correlation matrix
\begin{equation}
\mathcal{G}_{x,y}(t) := \mathrm{Tr}(c_x^\dagger c_y \rho_t).
\end{equation}
The dynamics of $\mathcal{G}_{x,y}$ follows from the Lindblad equation and reads (we suppress the time dependence for brevity)
\begin{equation}
\label{eq:G-local}
\mathcal{G}(t) = e^{t\Lambda} \mathcal{G}(0) e^{t\Lambda^\dagger},
\end{equation}
where $\mathcal{G}(0)$ is the initial correlation matrix of the Fermi sea, and the matrix $\Lambda$ is defined as
\begin{equation}
\Lambda = i h - \frac{\gamma^-}{2}P_0,
\end{equation}
with $h_{x,y} = \delta_{|x-y|,1}$ the Hamiltonian contribution and $(P_0)_{x,y} = \delta_{x,0}\delta_{y,0}$ the projector on the lossy site. In component form, the equation of motion is
\begin{equation}
\label{eq:one-local}
\frac{d \mathcal{G}_{x,y}}{dt} = i(\mathcal{G}_{x+1,y} + \mathcal{G}_{x-1,y} - \mathcal{G}_{x,y+1} - \mathcal{G}_{x,y-1})
- \frac{\gamma^-}{2}(\delta_{x,0} \mathcal{G}_{x,y} + \delta_{y,0} \mathcal{G}_{x,y}).
\end{equation}

\subsection{Hydrodynamic limit of the covariance matrix}
\label{sec:cov-hydro}

We are interested in the hydrodynamic limit of large distances from the impurity and long times, i.e., $x,y,t \to \infty$ with the ratios $x/t, y/t$ fixed. In this limit, the dissipation is effectively described by an imaginary delta potential of strength $-i\gamma^-/2$. The solution of~\eqref{eq:one-local} for the initial Fermi sea is given by~\cite{alba2022noninteracting}
\begin{equation}
\label{eq:f-corr-local}
\mathcal{G}_{x,y}(t) = \int_{-k_F}^{k_F} \frac{dk}{2\pi}
\left(e^{ikx} + \chi_x(t) r(k) e^{i|kx|}\right)
\left(e^{-iky} + \chi_y(t) r(k) e^{-i|ky|}\right),
\end{equation}
where the second term in each bracket is the wave scattered by the impurity, which propagates away from it. On the side of the impurity from which the plane wave $e^{ikx}$ comes, the two terms give the incoming and the reflected wave, whereas on the other side they combine into the transmitted wave $[1+r(k)]e^{ikx}$. The time dependence is encoded in
\begin{equation}
\chi_x(t) = \begin{cases}1 & |x|<|v_k|t,\\ 0 & \text{otherwise},\end{cases}
\end{equation}
which states that the scattered wave has reached position $x$ only if the time is sufficient for a fermion with velocity $v_k$ to travel from the origin (we leave the dependence of $\chi_x(t)$ on $k$ implicit).

In~\eqref{eq:f-corr-local}, $r(k)$ is the reflection amplitude of the effective delta potential. Together with the transmission amplitude $\tau(k)$, they are given by~\cite{alba2022noninteracting}
\begin{equation}
\label{eq:delta-coeff-local}
r(k) = -\frac{\gamma^-}{2} \frac{1}{\frac{\gamma^-}{2} + |v_k|}, \qquad
\tau(k) = \frac{|v_k|}{\frac{\gamma^-}{2} + |v_k|}.
\end{equation}
Note that $\tau(k)=1+r(k)$. These coincide with the scattering amplitudes for a quantum particle scattering off a delta potential with imaginary strength $-i\gamma^-/2$~\cite{burke2020non}. Crucially, because the dynamics is nonunitary, we have
\begin{equation}
\label{eq:abs-local}
|a(k)|^2 := 1 - |r(k)|^2 - |\tau(k)|^2 = \frac{\gamma^- |v_k|}{(\frac{\gamma^-}{2} + |v_k|)^2} > 0,
\end{equation}
which is the absorption coefficient: the probability that a fermion with quasimomentum $k$ is removed at the impurity. Notice that $|a(k)|^2$ vanishes in the limits $\gamma^- \to 0$ (no dissipation) and $\gamma^- \to \infty$ (quantum Zeno effect, in which the impurity becomes a perfectly reflecting wall). It reaches its maximum value $|a(k)|^2=1/2$ for $\gamma^-=2|v_k|$.

At $t=0$,~\eqref{eq:f-corr-local} correctly recovers the initial Fermi sea correlations:
\begin{equation}
\mathcal{G}_{x,y}(0) = \frac{\sin(k_F(x-y))}{\pi(x-y)}.
\end{equation}

\begin{figure}[t]
\begin{center}
\includegraphics[width=.65\textwidth]{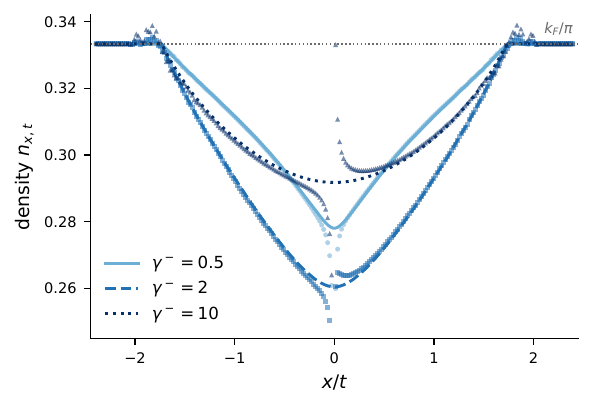}
\caption{Density profile $n_{x,t}$ around a lossy site at $x=0$ in the tight-binding chain, starting from the Fermi sea with $k_F=\pi/3$, at time $t=150$, as a function of $x/t$ for three loss rates $\gamma^-$. Symbols are exact lattice results, lines the hydrodynamic prediction~\eqref{eq:dens-local}. The density is depleted inside the light cone $|x|<v_{\max}t$, with $v_{\max}=2\sin k_F$. The depletion is largest at intermediate loss rates and decreases for large $\gamma^-$ (quantum Zeno effect). Close to the impurity, the lattice density shows Friedel-like oscillations with wavevector $2k_F$ and amplitude $r(k_F)/(2\pi|x|)$, cf. Eq.~\eqref{eq:friedel-local}, which are strong for large $\gamma^-$ and weak for small $\gamma^-$. They are not captured by the hydrodynamic description and shrink to $x/t=0$ as $t\to\infty$. The density on the lossy site and on its nearest neighbors lies below the plotted range.}
\label{fig1aa:density}
\end{center}
\end{figure}

The local fermionic density $n_{x,t} = \mathcal{G}_{x,x}(t)$ is depleted around the impurity (see Fig.~\ref{fig1aa:density}).
From Eq.~\eqref{eq:f-corr-local}, the oscillating terms average to zero and
\begin{equation}
\label{eq:dens-local}
n_{x,t}=\frac{k_F}{\pi}-\int_0^{k_F}\frac{dk}{2\pi}\,|a(k)|^2\,\chi_x(t).
\end{equation}
The density keeps its initial value outside the light cone $|x|>v_{\max}t$, where $v_{\max}=\max_{|k|<k_F}|v_k|$ is equal to $2\sin k_F$ for $k_F\le\pi/2$ and to $2$ otherwise. Inside the light cone, each fermion with velocity larger than $|x|/t$ has been absorbed with probability $|a(k)|^2$. Equation~\eqref{eq:dens-local} neglects the interference between the incident and the reflected waves, i.e., the term $2r(k)\cos(2kx)$ in $|e^{ikx}+r(k)e^{i|kx|}|^2$, which averages to zero away from the impurity. Close to the impurity this term is not negligible. On the lattice, the density is strongly suppressed on the lossy site, and it shows Friedel-like oscillations with wavevector $2k_F$. They originate from the Fermi points in the integral of $r(k)\cos(2kx)$, which give, for $|x|\gg1$,
\begin{equation}
\label{eq:friedel-local}
n_{x,t}\simeq n_{x,t}^{\rm hydro}+\frac{r(k_F)\sin(2k_F|x|)}{2\pi|x|},
\end{equation}
with $n_{x,t}^{\rm hydro}$ given by Eq.~\eqref{eq:dens-local}. The amplitude of the oscillations is set by the reflection amplitude at the Fermi momentum. For weak loss, $|r(k_F)|$ is small and the oscillations are weak; the main correction near the impurity is then a smooth additional depletion due to the slow modes, which are reflected almost perfectly for any $\gamma^-$, since $r(k)\to-1$ for $v_k\to0$. For strong loss, $r(k_F)\to-1$ and Eq.~\eqref{eq:friedel-local} reduces to the Friedel oscillations near a hard wall. This structure does not depend on time at fixed $x$, so that it shrinks to the point $x/t=0$ in the hydrodynamic limit. As a consequence, the origin is a singular point of the scaling profile~\cite{alba2022noninteracting}: the density on the lossy site tends to $n_{0}=\int_{-k_F}^{k_F}\frac{dk}{2\pi}|\tau(k)|^2$, which is different from the limit $x/t\to0$ of Eq.~\eqref{eq:dens-local}. For inhomogeneous initial states, such as two Fermi seas with different fillings, the profile is not symmetric under $x\to-x$, and it also shows a discontinuity at $x=0$~\cite{alba2022noninteracting}. In the strong dissipation limit $\gamma^- \to \infty$, $|a(k)|^2\to0$ and the density remains at its initial value, a manifestation of the quantum Zeno effect~\cite{degasperis1974does,misra1977the,facchi2002quantum}.

\subsection{Entanglement entropies}
\label{sec:ent-theo}

We now discuss the out-of-equilibrium dynamics of the entanglement entropies. Consider two bipartition geometries: %

\begin{itemize}
\item[(a)] Subsystem $A = [0,\ell]$ is an interval to the right of the impurity.
\item[(b)] Subsystem $A' = [-\ell/2, \ell/2]$ is centered around the impurity.
\end{itemize}

The key result is a general formula for $\mathrm{Tr}[\mathcal F(\mathcal{G}_X)]$, where $\mathcal{G}_X$ is the fermionic correlator restricted to subsystem $X = A$ or $A'$, and $\mathcal F(z)$ is any function that admits a Taylor expansion around $z=0$, with $\mathcal F(0)=0$. In the hydrodynamic limit $t,\ell \to \infty$ with $t/\ell$ fixed, one obtains
\begin{multline}
\label{eq:F-local}
\mathrm{Tr}[\mathcal F(\mathcal{G}_X)] =
\ell \int_{-k_F}^{k_F} \frac{dk}{2\pi}
\Bigg[
\left(1 - \frac{1}{2 z_X} \min\left(\frac{z_X |v_k| t}{\ell}, 1\right)\right) \mathcal F(1)
\\
+ \frac{1}{2 z_X} \mathcal F(1 - z_X |a(k)|^2) \min\left(\frac{z_X |v_k| t}{\ell}, 1\right)
\Bigg],
\end{multline}
where $z_A = 1$ for the interval $A$ (on one side of the impurity) and $z_{A'} = 2$ for the interval $A'$ (centered around the impurity). Equation~\eqref{eq:F-local} has a simple quasiparticle interpretation, which anticipates the structure discussed in Section~\ref{sec:neg-local}. The impurity emits pairs of correlated fermions, one on each side. In geometry (a), only one member of each pair can be in $A$; its occupation is $1-|a(k)|^2$, which gives $\mathcal F(1-|a(k)|^2)$, and the number of such fermions is proportional to $\min(|v_k|t,\ell)$. In geometry (b), the two members are both inside $A'$ as long as $|v_k|t<\ell/2$; their $2\times2$ correlation matrix has eigenvalues $1$ and $1-2|a(k)|^2$, which gives $\mathcal F(1-2|a(k)|^2)$. The factor $z_X$ thus counts the members of a pair that are in $X$, and the distance from the impurity to the edges of $X$ is $\ell/z_X$.

The formula~\eqref{eq:F-local} depends only on the absorption coefficient $|a(k)|^2$ and the initial filling $k_F$. The time dependence enters through the factor $\min(z_X |v_k| t / \ell, 1)$, reflecting the finite propagation speed of information from the impurity.

For the R\'enyi entropies $S_X^{(n)}$, we choose
\begin{equation}
\mathcal F_n(z) = \frac{1}{1-n} \ln\left[z^n + (1-z)^n\right],
\end{equation}
and for the von Neumann entropy $S_X$, we take the limit $n \to 1$:
\begin{equation}
\mathcal F_1(z) = -z\ln z - (1-z)\ln(1-z).
\end{equation}
Substituting into~\eqref{eq:F-local}, and using $\mathcal F_n(1) = 0$ for all $n$, we obtain
\begin{equation}
\label{eq:ent-hydro-local}
S_X^{(n)} = \frac{1}{2 z_X} \ell 
\int_{-k_F}^{k_F} \frac{dk}{2\pi}
\mathcal F_n(1 - z_X |a(k)|^2) \min\left(\frac{z_X |v_k| t}{\ell}, 1\right).
\end{equation}

Let us discuss the physical content of this result. For $\gamma^- = 0$ (no dissipation), we have $|a(k)|^2 = 0$, so $\mathcal F_n(1) = 0$, and the entropy vanishes. More precisely, the extensive part of the entropy vanishes: for a Fermi sea the entropy scales logarithmically with $\ell$ (CFT scaling $S^{(n)} \sim (c/6)(1+1/n)\ln \ell$), which is subleading compared to the volume law $S^{(n)} \propto \ell$ captured by~\eqref{eq:ent-hydro-local}. In the strong dissipation limit $\gamma^- \to \infty$, $|a(k)|^2 \to 0$ (Zeno effect), and the entropy again vanishes: the dynamics is frozen and no entropy is produced.

For finite $\gamma^-$, the entropy grows linearly at short times $t \le \ell/(z_X v_{\max})$, with $v_{\max}$ the maximal velocity in the Fermi sea defined below Eq.~\eqref{eq:dens-local}. At long times, the entropy approaches the volume-law value
\begin{equation}
S_X^{(n)}(\infty) = \frac{\ell}{2 z_X} 
\int_{-k_F}^{k_F} \frac{dk}{2\pi} \mathcal F_n(1 - z_X |a(k)|^2).
\end{equation}
Importantly, the entropy is nonzero for both geometries (a) and (b). However, for geometry (b) (centered interval), the entropy is not due to entanglement between the interval and its complement, since the members of each pair are both inside or both outside $A'$. It reflects the mixedness of the pair, i.e., the uncertainty on whether a fermion has been absorbed, which is a form of correlation with the environment. In geometry (a), the entropy contains both the entanglement with the partner fermion on the other side of the impurity and this mixedness. This highlights the fact that the von Neumann and R\'enyi entropies are not entanglement measures for mixed states.

\subsection{Logarithmic negativity}
\label{sec:neg-local}

We now compute the logarithmic negativity, which is sensitive only to genuine quantum entanglement. Following the general framework of Section~\ref{sec:transport}, we need to identify the propagating modes and the correlations induced by the impurity. The modes of the tight-binding chain away from the impurity are $c_k^\dagger$ and $c_{-k}^\dagger$, with velocities $v_1(k) = -v_2(k) = v_k = -2\sin k$. The impurity entangles these two species: a fermion with quasimomentum $k$ emitted on one side is correlated with the fermion with quasimomentum $-k$ emitted, at the same time, on the other side.

From the solution~\eqref{eq:f-corr-local}, we can extract the correlations between the modes. A local Fourier transform over hydrodynamic cells (see Section~\ref{sec:neg-impurity-derivation}) yields the correlation matrix of the outgoing modes:
\begin{equation}
\label{eq:block_defect-local}
\mathcal{G}(k) =
\begin{pmatrix}
1 - |a(k)|^2 & -|a(k)|^2 \\
-|a(k)|^2 & 1 - |a(k)|^2
\end{pmatrix},
\end{equation}
which encodes the correlations between the two species $\eta_1^\dagger(k) = c_k^\dagger$ in the cell at $x$ and $\eta_2^\dagger(k) = c_{-k}^\dagger$ in the cell at $-x$, with $|x|<|v_k|t$. The pair is created at the impurity, which plays the role of the cell at $x$ in Section~\ref{sec:transport}. The diagonal elements follow from $|r(k)|^2+|\tau(k)|^2=1-|a(k)|^2$, whereas the off-diagonal ones are $2\,\mathrm{Re}[r(k)\tau^*(k)]=-|a(k)|^2$. The physical meaning of Eq.~\eqref{eq:block_defect-local} is transparent in terms of its eigenvectors: the antisymmetric combination $(\eta_1-\eta_2)/\sqrt2$ is fully occupied, while the symmetric one has occupation $1-2|a(k)|^2$. Hence, with probability $2|a(k)|^2$ the loss leaves a hole delocalized between the two sides of the impurity: the environment absorbs a fermion without recording from which side it came, and this generates entanglement between the two sides.

The full correlation matrix of the two species is then
\begin{equation}
\label{eq:corr-defect-local}
\mathcal C_{0,k} =
\begin{pmatrix}
\mathcal{G}(k) & \mathbf{0}_2 \\
\mathbf{0}_2 & \mathds{1} - \mathcal{G}(k)^T
\end{pmatrix}.
\end{equation}
This matrix is not pure (as can be verified by checking that $\mathcal C_{0,k}^2 \neq \mathcal C_{0,k}$), reflecting the fact that the dissipative dynamics produces a mixed state.

The negativity carried by a shared pair is obtained by applying the fermionic negativity formula of Section~\ref{sec:ferm-neg} to the $4\times 4$ correlator~\eqref{eq:corr-defect-local}, which gives
\begin{equation}
\label{eq:e2-loc}
e_2(k) = \ln\left(2|a(k)|^2 + \sqrt{(1 - 2|a(k)|^2)^2 + 4|a(k)|^4}\right).
\end{equation}
The pair negativity is an increasing function of $|a(k)|^2$. Both for $\gamma^-\to0$ and for $\gamma^-\to\infty$ (Zeno effect) one has $|a(k)|^2\to0$ and $e_2(k)\to0$: no entanglement is produced. The maximal value $e_2(k)=\ln 2$ is reached for $|a(k)|^2=1/2$, i.e., for the modes with $|v_k|=\gamma^-/2$. In that case the symmetric mode is empty and the pair is in the maximally entangled state $(\eta_1^\dagger-\eta_2^\dagger)|0\rangle/\sqrt2$.

The total negativity between two intervals follows from the quasiparticle formula (cf. \eqref{eq:neg-final-qp}). For two intervals of length $\ell$ on opposite sides of the impurity, $A_1=[-\ell,-1]$ and $A_2=[1,\ell]$, we have
\begin{equation}
\label{eq:neg-final-local}
\mathcal E = \frac{1}{2} \int_{-k_F}^{k_F} \frac{dk}{2\pi}
\min(|v_k| t, \ell) \,
\ln\left(2|a(k)|^2 + \sqrt{(1 - 2|a(k)|^2)^2 + 4|a(k)|^4}\right).
\end{equation}
This is the central result of this section. The factor $\frac{1}{2}$ arises because, for each $|k|$, only the outgoing mode contributes in each interval. The negativity grows linearly in time for $t\le\ell/v_{\max}$ and approaches the volume law $\mathcal E \simeq (\ell/2)\int_{-k_F}^{k_F}\frac{dk}{2\pi}e_2(k)$ at long times. Since the initial Fermi sea is critical, Eq.~\eqref{eq:neg-final-local} is approached slowly: for instance, the negativity of two adjacent intervals in the Fermi sea grows logarithmically with $\ell$~\cite{calabrese2012entanglement}, which gives sizeable corrections for the system sizes accessible numerically. In the limit $\gamma^- \to 0$, $|a(k)|^2 \to 0$ and the negativity vanishes because there is no scattering. In the limit $\gamma^- \to \infty$, the negativity again vanishes due to the Zeno effect. Between these limits, the negativity reaches a maximum at an intermediate loss rate.

It is instructive to compare this with the behavior of the entropies. The two members of an entangled pair are emitted from the impurity in opposite directions, so they are never found on the same side of it. Consequently, for two intervals on the same side of the impurity the negativity vanishes identically in the hydrodynamic limit,
\begin{equation}
\mathcal E = 0 \qquad \text{for } A_1, A_2 \text{ on the same side of the impurity}.
\end{equation}
Similarly, for the centered interval $A' = [-\ell/2, \ell/2]$ (geometry (b)) the two members of a pair are either both inside $A'$ or both outside, so no pair is shared between $A'$ and its complement. Nevertheless, the entropy of $A'$ is nonzero (cf. \eqref{eq:ent-hydro-local}): it reflects the mixedness of the state rather than entanglement.

\begin{figure}[t]
\begin{center}
\includegraphics[width=.65\textwidth]{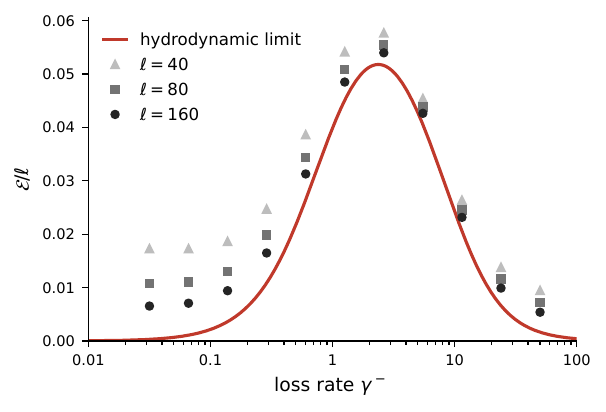}
\caption{Logarithmic negativity between the intervals $A_1=[-\ell,-1]$ and $A_2=[1,\ell]$ on the two sides of a lossy site, as a function of the loss rate $\gamma^-$, at $t/\ell=1/2$, starting from the Fermi sea with $k_F=\pi/3$. Symbols are exact results for $\ell=40,80,160$, and the line is the hydrodynamic prediction~\eqref{eq:neg-final-local}. The approach to the hydrodynamic limit is slow because the initial state is critical.}
\label{fig:negvsgamma}
\end{center}
\end{figure}

The behavior of the negativity as a function of the loss rate $\gamma^-$ is shown in Fig.~\ref{fig:negvsgamma} for fixed $t/\ell = 0.5$ and $k_F = \pi/3$. The negativity increases from zero at $\gamma^- = 0$, reaches a maximum at intermediate $\gamma^-$, and then decreases to zero as $\gamma^- \to \infty$. The position of the maximum is set by the condition $|v_k|=\gamma^-/2$ for the modes that dominate the integral. The suppression at large $\gamma^-$ is a signature of the quantum Zeno effect: strong losses act as a frequent measurement of the occupation of the lossy site, which turns the impurity into a reflecting wall and prevents the creation of entanglement.

Finally, we note that the result~\eqref{eq:neg-final-local} can be generalized to other geometries by replacing the kinematic factor $\min(|v_k| t, \ell)$ with the number of pairs emitted by the impurity whose members are in $A_1$ and $A_2$ at time $t$. Note that, unlike in Section~\ref{sec:qp-transport}, the pairs are not created everywhere at $t=0$, but are emitted continuously by the impurity. The pair negativity $e_2(k)$ remains unchanged, depending only on the absorption coefficient $|a(k)|^2$ of the impurity.

\subsection{Hydrodynamic derivation of the negativity for localized dissipation}
\label{sec:neg-impurity-derivation}

We now summarize the hydrodynamic derivation of the fermionic logarithmic negativity for the tight-binding chain with a localized dissipative impurity, leading to Eq.~\eqref{eq:neg-final-local}. The full calculation is reported in Ref.~\cite{caceffo2023entanglement}.

The two-point correlation function in the hydrodynamic limit is
\begin{equation}
\mathcal{G}_{x,y}(t) = \int_{-k_F}^{k_F} \frac{dk}{2\pi} S_{k,x} \bar{S}_{k,y},
\end{equation}
with
\begin{equation}
S_{k,x} = e^{ikx} + \chi_x(t)\, r(k) e^{i|kx|},
\end{equation}
cf. Eq.~\eqref{eq:f-corr-local}, with $r(k)$ the reflection amplitude~\eqref{eq:delta-coeff-local} and $|a(k)|^2$ the absorption coefficient~\eqref{eq:abs-local}.

To extract the correlations between the propagating modes of the fluid cells, we perform a local Fourier transform over a cell of size $\Delta\ell$ centered at position $x$:
\begin{equation}
c_{x,k}^\dagger := \sum_{j=-\Delta\ell}^{\Delta\ell} e^{ikj} c_{x+j}^\dagger.
\end{equation}
This allows us to compute the correlator between modes $k,h$ living in cells at positions $x$ and $y$ as
\begin{equation}
\langle c_{x,k}^\dagger c_{y,h}\rangle = \sum_{m,n=-\Delta\ell}^{\Delta\ell} e^{ikm} e^{-ihn}
\int_{-k_F}^{k_F} \frac{dk'}{2\pi} S_{k',x+m} \overline{S}_{k',y+n}.
\end{equation}

In the hydrodynamic limit, most terms are rapidly oscillating and vanish. Denoting by $\chi^{\rm out}_{k,x}(t)$ the function equal to one if the mode $k$ in the cell at $x$ moves away from the impurity and has been reached by the scattered wave ($|x|<|v_k|t$), and zero otherwise, the only surviving contributions are:
\begin{itemize}
\item Correlations within the same cell ($y=x$):
\begin{equation}
\langle c_{x,k}^\dagger c_{x,h}\rangle \simeq 2\pi\delta(k-h)\left(1-\chi^{\rm out}_{k,x}(t)|a(k)|^2\right).
\end{equation}
\item Correlations between cells symmetrically placed across the impurity ($y=-x$):
\begin{equation}
\langle c_{x,k}^\dagger c_{-x,h}\rangle \simeq -2\pi\delta(k+h)\,\chi^{\rm out}_{k,x}(t)|a(k)|^2.
\end{equation}
\end{itemize}

From these results one obtains the correlation matrix~\eqref{eq:block_defect-local} of the propagating modes $\eta_1^\dagger(k)=c_k^\dagger$ and $\eta_2^\dagger(k)=c_{-k}^\dagger$, and hence the pair negativity $e_2(k)$ and the total negativity~\eqref{eq:neg-final-local}, the kinematic factor counting the number of shared pairs being $\min(|v_k|t,\ell)/2$.
This derivation shows that the negativity depends on the impurity only through the absorption coefficient $|a(k)|^2$. It also explains why the negativity vanishes when both intervals are on the same side of the impurity: the only nonzero correlations between different cells are those between the cells at $x$ and $-x$, which are never both on the same side.

\section{Towards interacting integrable dissipative systems}
\label{sec:integrable-lindblad}

The results reviewed so far rely on two properties of quadratic systems. First, the state remains Gaussian, so that all quantities are determined by the two-point correlation functions. Second, as stressed in Section~\ref{sec:qp-transport}, the \emph{full} correlation matrix of the quasiparticles, including the off-diagonal correlations on which the negativity depends, is transported ballistically. Neither property survives interactions. Already for unitary dynamics, the quasiparticle picture for the von Neumann entropy of interacting integrable systems relies on the identification of the entanglement content with the Yang--Yang entropy~\cite{alba2017entanglement,alba2018entanglement} (Section~\ref{sec:qp-interacting}), whereas the R\'enyi entropies are not described by a simple quasiparticle picture~\cite{bertini2022growth}, and the relation $\mathcal E=I^{(1/2)}_{A_1:A_2}/2$ has been proven exactly only for local quantum circuits, using space-time duality~\cite{bertini2022entanglement}. Moreover, generalized hydrodynamics~\cite{castroalvaredo2016emergent,bertini2016transport} transports the root densities and the dressed velocities, but not the correlations between different quasiparticles. Extending the framework of this review to interacting dissipative systems therefore requires both solvable dissipative dynamics and new tools to describe the transport of correlations. In this section we survey what is known, and we discuss some possible directions.

\subsection{Exactly solvable Lindbladians}
\label{sec:int-solvable}

Integrable Lindblad equations beyond the quadratic case arise from a few mechanisms: (i) exact mappings onto non-Hermitian Yang--Baxter integrable models; (ii) operator-space fragmentation; (iii) triangular Liouvillians; and (iv) mappings onto non-Hermitian free or solvable models. Boundary-driven systems provide a further, well-studied class.

A landmark result was obtained by Medvedyeva, Essler, and Prosen~\cite{medvedyeva2016exact}, who mapped the tight-binding chain with dephasing noise onto the Hubbard model with \emph{imaginary} interaction strength. Although the Hamiltonian is quadratic, dephasing generates quartic terms in the vectorized Liouvillian, so that its diagonalization is a genuinely interacting problem, which can be solved by Bethe ansatz. The approach has been extended to bulk dephasing with boundary driving~\cite{alba2025free}, to integrable non-unitary open quantum circuits obtained by trotterizing the imaginary-$U$ Hubbard model~\cite{sa2021integrable}, and to the study of the interacting hydrodynamic modes of spinless fermions with dephasing~\cite{essler2026interacting}; dephasing is also related to the quantum exclusion process~\cite{eisler2011crossover}. More generally, Yang--Baxter integrable Lindblad equations have been constructed and classified systematically~\cite{ziolkowska2020yang,deleeuw2021constructing,deleeuw2022the,paletta2023thesis}, and some of them possess quasilocal conserved charges and relax to Gibbs-like ensembles~\cite{deleeuw2024hidden}. Related examples are noisy spins whose dynamics maps onto a non-Hermitian Richardson--Gaudin model~\cite{rowlands2018noisy,rubio2022from}, and open collective spin models~\cite{ribeiro2019integrable}. Integrable models with boundary Lindblad operators were solved earlier~\cite{prosen2011open,prosen2011exact,karevski2013boundary,prosenexterior,ilievski2014thesis,popkov2017solution,ilievski2017dissipation} (see~\cite{prosen2015matrix} for a review).

A different mechanism is operator-space fragmentation~\cite{EsslerPiroli2020,RobertsonEssler2021}. Here the space of operators splits into exponentially many (in the system size) subspaces that are invariant under the dissipative evolution, and the projected Lindbladian acts as an integrable Hamiltonian in each of them. In the quantum asymmetric simple exclusion process, each invariant subspace is described by a spin-$1/2$ XXZ chain with open or twisted boundary conditions~\cite{EsslerPiroli2020}, and a similar structure appears in the presence of particle creation and annihilation~\cite{RobertsonEssler2021}. For Liouvillians with a ``triangular'' structure, such as those describing particle losses, the spectrum can be computed exactly by Bethe ansatz~\cite{nakagawa2021exact,buca2020bethe}. Finally, for some dissipative spin chains the vectorized Lindbladian can be mapped onto solvable non-Hermitian models, such as a Kitaev ladder~\cite{ShibataKatsura2019} or an Ashkin--Teller model~\cite{ShibataKatsura2019b} (see also Ref.~\cite{ShibataKatsura2020}).

Most of these works focus on the Liouvillian spectrum, the relaxation rates, and the steady states. Much less is known about the dynamics of entanglement. An exception is the operator entanglement of the density matrix of the tight-binding chain with dephasing, which shows a quasiparticle-like rise and fall at short times, followed by a slow growth at late times due to the diffusive transport induced by dephasing~\cite{wellnitz2022rise}.

\subsection{Weak dissipation and time-dependent generalized Gibbs ensembles}
\label{sec:int-weak}

A complementary route, closer in spirit to the weakly-dissipative hydrodynamic limit of this review, is to treat the dissipation as a weak perturbation of an integrable Hamiltonian. If the dissipation rate is small compared with the relaxation rate of the unitary dynamics, the state remains close to a GGE at all times, but the Lagrange multipliers (equivalently, the root densities) drift slowly. Their evolution is governed by rate equations obtained by projecting the dissipator onto the conserved charges, which define a time-dependent GGE~\cite{lange2017pumping,lange2018time,lenarcic2018perturbative}. This approach has been applied to the one-dimensional Bose gas with atom losses, where the losses modify the distribution of rapidities~\cite{bouchoule2020the,bouchoule2021breakdown,hutsalyuk2021integrability}, to lattice gases with one- and two-body losses~\cite{rossini2021strong,rosso2022one,riggio2024effects}, and its accuracy has been tested against exact numerics~\cite{lumia2025accuracy}. For inhomogeneous systems, generalized hydrodynamics can be supplemented by collision-like terms that describe weak integrability breaking, including dephasing noise~\cite{bastianello2020generalized,friedman2020diffusive,durnin2021nonequilibrium} (see Ref.~\cite{bastianello2021hydrodynamics} for a review). In quadratic systems, similar ideas lead to kinetic equations for the Wigner function~\cite{coppola2023wigner,coppola2024conditional,coppola2025exact}, and the time-dependent GGE has been used to describe the entanglement Hamiltonian of dissipative free fermions~\cite{travaglino2026entanglement}.

\subsection{Directions towards a dissipative quasiparticle picture}
\label{sec:int-directions}

We conclude this section by listing some directions that, in our view, could lead to a quasiparticle description of entanglement in interacting integrable systems with dissipation.

\paragraph{Entropies in the weakly-dissipative limit.} For quadratic systems, the dissipative quasiparticle picture for the von Neumann and R\'enyi entropies follows from the unitary one by dressing the diagonal correlations of the quasiparticles (Section~\ref{sec:intro}). A natural conjecture for interacting systems is that, in the weakly-dissipative hydrodynamic limit, the von Neumann entropy is described by the quasiparticle picture with the root densities replaced by those of the time-dependent GGE, and the entanglement content of the pairs replaced by a suitably dressed Yang--Yang entropy. The rate equations for the root densities are available in several cases~\cite{bouchoule2020the,riggio2024effects}. What is missing is the effect of dissipation on the correlation between the members of a pair, which is not encoded in the root densities. The free models of Section~\ref{sec:transport}, for which the exact result is known, provide a benchmark for any such conjecture.

\paragraph{Exact solutions and quench problems for the Liouvillian.} For the integrable Lindbladians of Section~\ref{sec:int-solvable}, the vectorized density matrix evolves as $|\rho(t)\rangle\rangle=e^{t\mathcal L}|\rho_0\rangle\rangle$, i.e., as a quantum quench in a non-Hermitian integrable model. Quantities such as the purity $\mathrm{Tr}\rho_A^2$ or the operator entanglement are expressed in terms of $|\rho(t)\rangle\rangle$, so that the Bethe-ansatz techniques developed for quantum quenches (integrable initial states, quench action) could be used to derive their hydrodynamic description. A first step would be to identify the initial states for which the dynamics of the imaginary-$U$ Hubbard model, or of the fragmented Lindbladians, is solvable.

\paragraph{Exactly solvable circuits and space-time duality.} In unitary circuits, space-time duality has provided exact results for the growth of R\'enyi entropies~\cite{bertini2022growth} and for the relation between negativity and R\'enyi-$1/2$ mutual information~\cite{bertini2022entanglement}, and interacting integrable circuits such as Rule 54 allow for exact computations of the entanglement dynamics~\cite{klobas2021entanglement}. Integrable non-unitary circuits~\cite{sa2021integrable} and circuits of quantum channels with dual properties~\cite{kos2023circuits} are natural candidates to extend these results to dissipative dynamics, including the negativity.

\paragraph{Transport of correlations beyond free models.} The key ingredient of Section~\ref{sec:transport} is the transport of the off-diagonal correlations. In interacting systems, the large-scale correlations generated by the transport of fluctuations are described by quantum generalized hydrodynamics~\cite{ruggiero2020quantum} and by ballistic macroscopic fluctuation theory~\cite{doyon2023ballistic}. Combining these frameworks with the time-dependent GGE could provide the missing ingredient to describe the negativity and the entanglement of mixed pairs in interacting dissipative systems.

\section{Conclusions and outlook}
\label{sec:conclusions}
In this review we discussed the spreading of quantum information in quadratic fermionic and bosonic systems subject to Markovian dissipation, focusing on the weakly-dissipative hydrodynamic limit, in which the dissipation rates scale as the inverse of the subsystem size. The main messages are the following.

\begin{itemize}
\item We used the logarithmic negativity~\cite{vidal2002computable,plenio2005logarithmic} to quantify the entanglement between two subsystems in the mixed states generated by the dissipation. For fermions, we employed the fermionic negativity based on the partial time reversal~\cite{shapourian2017partial,shapourian2019entanglement}, which, unlike the standard negativity~\cite{eisler2015on}, can be computed efficiently from the correlation matrix (Section~\ref{sec:negativity}).
\item In the hydrodynamic limit, the dynamics of the entanglement entropies, the mutual information and the negativity is described by a quasiparticle picture, in which the dissipation modifies the correlations of the quasiparticles but not their kinematics (Section~\ref{sec:transport}). In free models, the full correlation matrix of the entangled multiplets, including the off-diagonal correlations that determine the negativity, is transported ballistically.
\item Dissipation turns the entangled pairs into mixed states. As a consequence, the relation $\mathcal E=I^{(1/2)}_{A_1:A_2}/2$, valid for unitary dynamics, breaks down, and the mutual information is no longer a proxy for the entanglement. The pair negativity decays smoothly in fermionic chains, whereas in bosonic chains it vanishes at a finite time (sudden death).
\item The same framework applies to localized dissipation (Section~\ref{sec:loc}). A localized loss acts as a scattering center that emits correlated pairs of fermions on the two sides of the impurity. Once the correlation matrix of these pairs is determined by solving the scattering problem, the negativity and the entropies follow from the transport of correlations, with the counting of shared pairs adapted to pairs emitted continuously by the impurity.
\end{itemize}

Several directions remain open. The most important one is the extension to interacting integrable systems, which we discussed in Section~\ref{sec:integrable-lindblad}. A second direction concerns the corrections to the hydrodynamic limit, which can be large for critical initial states, as in Section~\ref{sec:loc}, and the regime of strong dissipation, in which the separation of time scales breaks down. Further directions include dissipative processes that are not described by quadratic Lindbladians, such as dephasing, the dynamics of quantum trajectories under continuous monitoring~\cite{carollo2022entangled}, the symmetry-resolved entanglement~\cite{murciano2023symmetry} and the quantum Mpemba effect~\cite{caceffo2024entangled}, as well as the structure of the entanglement Hamiltonian~\cite{travaglino2026entanglement}. Finally, the negativity and its moments can be measured with randomized measurements~\cite{elben2020mixed}, and localized losses are routinely engineered in ultracold atoms~\cite{barontini2013controlling,corman2019quantized}, which makes some of the predictions reviewed here accessible to experiments.

\section*{Acknowledgments}
\label{sec:acknowledgments}

I am grateful to Federico Carollo and Fabio Caceffo, with whom many of the results reviewed here were obtained, for a long and enjoyable collaboration. I also thank Sara Murciano and Pasquale Calabrese for collaborations on related topics, and the many colleagues whose discussions over the years have shaped my understanding of entanglement dynamics in open quantum systems. Large parts of the preparation of this review, including the editing of the text, the checks of the analytical derivations and the numerical verifications, as well as the bibliographic research, were carried out with the assistance of Claude (Anthropic), an AI model; all the content was checked by the author, who takes full responsibility for it.
I have been supported by the project ``Artificially devised many-body quantum dynamics in low dimensions -- ManyQLowD'' funded by the MIUR Progetti di Ricerca di Rilevante Interesse Nazionale (PRIN) Bando 2022 -- grant 2022R35ZBF. This article is based upon work from COST Action ``Many-body Open Quantum Systems'' (QOpen) CA24109 supported by COST (European Cooperation in Science and Technology). I gratefully acknowledge support from the Simons Center for Geometry and Physics, Stony Brook University, at which some of the research for this review was performed during the Program ``Complexity, information, and tractable simulations of quantum many-body dynamics''.

\appendix

\section{Stationary-phase evaluation of the moments $\mathrm{Tr}(C_A^n)$}
\label{app:moments}

In this appendix we derive Eq.~\eqref{eq:final-0} for the moments of the correlation matrix of the tight-binding chain with gain and loss, starting from the symbol~\eqref{eq:tp}.

The moments $M_n = \mathrm{Tr}(C_A^n)$ involve the correlator restricted to a finite interval, which breaks translation invariance. To proceed, we use the identity
\begin{equation}
\label{eq:id}
\sum_{z=1}^{\ell/2} e^{2izk} = \frac{\ell}{4} \int_{-1}^{1} d\xi\, w([k]_\pi) e^{i(\ell\xi + \ell + 2)[k]_\pi/2}, \qquad w(k) = \frac{k}{\sin k},
\end{equation}
where $[x]_\pi\in(-\pi/2,\pi/2]$ denotes $x$ modulo $\pi$. The $\bmod \pi$ reflects the two-site translation invariance of the initial state. Using this identity, the $n$-th moment can be written as a $2n$-dimensional integral:
\begin{equation}
\label{eq:tr-0}
\mathrm{Tr}(C_A^n) = \left(\frac{\ell}{4}\right)^n
\int_{[-\pi,\pi]^n} \frac{d^n k}{(2\pi)^n}
\int_{-1}^1 d^n \xi\, D(\{k\}) F(\{k\})
e^{i\ell \sum_{j=0}^{n-1} \xi_{j+1} ([k_{j+1} - k_j]_\pi)/2},
\end{equation}
with
\begin{align}
D(\{k\}) &= \prod_{j=0}^{n-1} w([k_j - k_{j-1}]_\pi),\\
F(\{k\}) &= \mathrm{Tr}\prod_{j=0}^{n-1} \hat t'(k_j).
\end{align}

To simplify the phase factor, we change variables to $\zeta_j$ defined by
\begin{align}
\zeta_0 &= \xi_1,\\
\zeta_i &= \xi_{i+1} - \xi_i, \qquad i \in [1,n-1].
\end{align}
The integral becomes
\begin{equation}
\label{eq:tr}
\mathrm{Tr}(C_A^n) = \left(\frac{\ell}{4}\right)^n
\int_{[-\pi,\pi]^n} \frac{d^n k}{(2\pi)^n}
\int_{R_\xi} d^n \zeta\, D(\{k\}) F(\{k\})
e^{i\ell \sum_{j=0}^{n-1} \sum_{l=0}^j \zeta_l ([k_{j+1} - k_j]_\pi)/2},
\end{equation}
where the integration domain is
\begin{equation}
R_\xi: -1 \le \sum_{j=0}^{p-1} \zeta_j \le 1, \qquad p \in [1,n].
\end{equation}

In the hydrodynamic limit $\ell\to\infty$, the multidimensional integral in \eqref{eq:tr} can be evaluated by the stationary phase approximation. The phase in Eq.~\eqref{eq:tr} can be written as $\frac{\ell}{2}\sum_{l}\zeta_l\sum_{j\ge l}[k_{j+1}-k_j]_\pi$. Stationarity with respect to $\zeta_1,\dots,\zeta_{n-1}$ requires the partial sums $\sum_{j\ge l}[k_{j+1}-k_j]_\pi$ to vanish for $l=1,\dots,n-1$, and, since the differences of the cyclically ordered momenta add up to zero modulo $\pi$, this gives
\begin{equation}
\label{eq:k-stat}
[k_{j+1} - k_j]_\pi = 0, \qquad \forall j \in [0,n-1].
\end{equation}
At the stationary point, all $k_j$ are therefore equal modulo $\pi$. After integrating over $\zeta_0$, we obtain
\begin{equation}
\label{eq:tr-1}
\mathrm{Tr}(C_A^n) = \left(\frac{\ell}{4}\right)^n
\int_{[-\pi,\pi]^n} \frac{d^n k}{(2\pi)^n}
\int d^{n-1}\zeta\, D(\{k\}) F(\{k\})
e^{i\ell \sum_{j=0}^{n-1} \sum_{l=1}^j \zeta_l ([k_{j+1} - k_j]_\pi)/2} \mu(\{\zeta_j\}),
\end{equation}
where
\begin{equation}
\mu(\{\zeta_j\}) = \max\left[0, \min_{j\in[0,n-1]}\left(1 - \sum_{m=1}^j \zeta_m\right) + \min_{j\in[0,n-1]}\left(1 + \sum_{m=1}^j \zeta_m\right)\right].
\end{equation}

In the stationary phase approximation, we replace $k_j \to k_0$ in the slowly varying part of the integrand, but not in the phases. The function $D(\{k\})\to 1$, whereas $F(\{k\})$ must be treated more carefully. Expanding the product in $F$ with Eq.~\eqref{eq:tp}, we obtain
\begin{equation}
F = \frac{1}{2^n}\sum_{S} a^{n-|S|}\, b^{|S|}\, e^{2it\sum_{j\in S}\varepsilon(k_j)}\;\mathrm{Tr}\prod_{j\in S}\sigma^{(k_j)},
\end{equation}
where $S$ runs over the subsets of $\{0,\dots,n-1\}$, $|S|$ is the number of their elements, and the product is ordered. The trace of an ordered product of the matrices~\eqref{eq:sigmak} is
\begin{equation}
\label{eq:trace-sigma}
\mathrm{Tr}\prod_{j=1}^{m}\sigma^{(q_j)}=\prod_{j=1}^{m}2i\sin\frac{q_{j+1}-q_j}{2},\qquad q_{m+1}\equiv q_1,
\end{equation}
for $m\ge1$, while the empty product gives $\mathrm{Tr}\,\mathds{1}_2=2$. At the stationary points, where every $k_j$ equals $k_0$ or $k_0+\pi$, a factor in Eq.~\eqref{eq:trace-sigma} vanishes unless two consecutive momenta in $S$ differ by $\pi$; in particular, $(\sigma^{(k)})^2=0$. Hence only the subsets of even size in which $k_0$ and $k_0+\pi$ alternate contribute, each with trace $2^{|S|}$. Separating the subsets that do not contain $j=0$ from those that do, we obtain
\begin{multline}
\label{eq:inte-2-d}
F = \frac{a^n}{2^{n-1}} + \sum_{p=1}^{\lfloor (n-1)/2 \rfloor} \binom{n-1}{2p} \left(\frac{a}{2}\right)^{n-2p} b^{2p}\, e^{2it\sum_{l=1}^{2p} \varepsilon(k_l)}
\\
+ \sum_{p=0}^{\lfloor n/2 \rfloor - 1} \binom{n-1}{2p+1} \left(\frac{a}{2}\right)^{n-2p-2} b^{2p+2}\, e^{2it\sum_{l=0}^{2p+1} \varepsilon(k_l)},
\end{multline}
where in each term the momenta $k_l$ are those of the alternating subset. Each term in Eq.~\eqref{eq:inte-2-d} has a simple meaning. The first term comes from the empty subset, i.e., from the diagonal part $a\mathds{1}_2/2$ of each factor $\hat t'(k_j)$. It depends neither on time nor on the momenta, and it produces the term proportional to $\ell$ in Eq.~\eqref{eq:final-0}. The other terms contain $2p$ or $2p+2$ factors $\sigma^{(k)}$, i.e., the off-diagonal correlations between the modes $k_0$ and $k_0+\pi$, which are coupled by the N\'eel state. The binomial coefficients count the ways of choosing their positions among the $n$ factors. The two sums distinguish whether the factor $j=0$ is among them: this is necessary because $k_0$ is the reference momentum, which is not integrated by stationary phase, so that the two cases lead to different stationary-phase problems. The time dependence enters only through the phases $e^{2it\sum_l\varepsilon(k_l)}$, which, in the stationary phase analysis below, fix the $\bar\zeta_l$ in terms of the group velocity and generate the light-cone factor $\max(0,\ell-2t|v(k)|)$. The distinction is only a matter of bookkeeping: once both cases are integrated, Pascal's rule, $\binom{n-1}{2p}+\binom{n-1}{2p-1}=\binom{n}{2p}$, combines the two sums into the binomial coefficients that produce the combination $(a+b)^n+(a-b)^n$ in Eq.~\eqref{eq:final-0}, which is symmetric in all the factors, as required by the cyclicity of the trace.

Applying the stationary phase approximation to the remaining $2n-2$ integrals over $k_1,\dots,k_{n-1}$ and $\zeta_1,\dots,\zeta_{n-1}$, we obtain the stationary points. The momenta of the alternating subset take the values $k_0$ and $k_0+\pi$ in alternation, and
\begin{equation}
\bar \zeta_l = \pm \frac{4t}{\ell}(-1)^l \varepsilon'(k_0), \quad l = 1,\dots,2p,\qquad
\bar \zeta_l = 0, \quad l > 2p.
\end{equation}
The sign of $\bar\zeta_l$ does not affect the final result because $\mu(\{\zeta_j\})$ is symmetric under sign reversal. The stationary phase formula gives
\begin{equation}
\int_{\mathcal D} d^N x\, p(\vec x) e^{i\ell q(\vec x)}
\to \left(\frac{2\pi}{\ell}\right)^{N/2} p(\vec x_0) |\det H|^{-1/2} e^{i\ell q(\vec x_0) + i\pi\sigma/4},
\end{equation}
with Hessian determinant $|\det H|^{-1/2} = 2^{n-1}$ and signature $0$ in our case. Evaluating $\mu(\{\zeta_j\})$ at the stationary point gives
\begin{equation}
\mu(\{\zeta_j\}) = 2 \max\left(0, 1 - \frac{2t}{\ell}|v(k_0)|\right),
\end{equation}
where $v(k_0) = \varepsilon'(k_0)$ is the group velocity.

Putting everything together, one obtains Eq.~\eqref{eq:final-0}.

\nocite{alba2021spreading,Alba2022entdiss,alba2022noninteracting,alba2021unbounded,caceffo2024entangled,caceffo2023entanglement,caceffo2024fate,carollo2022entangled,alba2021generalized,murciano2023symmetry}

	\section*{References} \bibliographystyle{iopart-num-doi}
	\bibliography{bibliography}

	\end{document}